\documentclass[11pt,a4paper]{article}
\usepackage[margin=2cm]{geometry}
\usepackage{amsmath,amssymb,mathtools}
\usepackage{jheppub}
\usepackage{physics}
\usepackage{bm}
\usepackage{bbold}
\usepackage{braket}
\usepackage{MnSymbol}
\usepackage{subdepth}
\let\origdagger\dagger
\renewcommand{\dagger}{{\smash[b]{\origdagger}}}
\usepackage{graphicx}
\usepackage{float}
\usepackage{tensor}
\usepackage{tikz}

\graphicspath{{figures/}}
\DeclareGraphicsExtensions{.pdf,.png,.jpg}

\usepackage{xcolor}
\usepackage{float}
\usetikzlibrary{decorations.markings,arrows.meta}

\newcommand{\as}{\alpha_s}

\newcommand{\Kin}[1]{\ensuremath{\text{Kin}_{#1}}}

\newcommand{\sumprime}{\sideset{}{'}\sum}

\usepackage{amsthm}

\theoremstyle{definition}

\theoremstyle{remark}

\preprint{SI-HEP-2026-21}

\title{Perturbatively Orthogonalised Colour Flows and the Structure of Full-Colour Resummation}
\author[a]{Jürg Haag,}
\author[b]{Simon Plätzer}

\affiliation[a]{Albert Einstein Center for Fundamental Physics, Institut f\"ur Theoretische Physik, Universit\"at Bern,
  Sidlerstrasse 5, CH-3012 Bern, Switzerland}
\affiliation[b]{Theoretische Physik 1, Center for Particle Physics Siegen, and Cluster of Excellence ``Color meets Flavor,''
Universit\"at Siegen, 57068 Siegen, Germany}
      \emailAdd{juerg.haag@unibe.ch}
      \emailAdd{simon.plaetzer@uni-siegen.de}

\date{November 2026}

\abstract{We study colour evolution equations in an expansion in $1/N$,
  treating $1/N$ as small while the evolution time
  $t \sim \alpha_s N L$, with $L$ a large logarithm, is of order one or
  as large as $N^2$. We first analyse the strict $1/N$ expansion in the
  colour flow basis, a Dyson series which underlies the
  \texttt{CVolver} method, and show that it is generally accurate up to
  $t \sim N$ for non-exceptional configurations and breaks down only at
  $t \sim N^2$ through secular terms. We then reformulate the evolution
  in a perturbatively orthogonal colour basis, constructed with
  Rayleigh--Schr\"odinger perturbation theory, in which the virtual
  part is purely diagonal. This suggests new algorithms with simple Sudakov
  factors and allows us to exponentiate the virtual corrections,
  resumming the secular terms. We show that this resummation is
  limited by branch points of the spectrum in $1/N$, which arise from
  (near-)degeneracies and frequently prevent convergence at $N=3$, so
  that in the phenomenologically relevant range, $t \lesssim 0.2$, the
  Dyson expansion with its colour-diagonal $1/N^2$ term exponentiated is
  the most reliable. Finally, we exploit the
  locality of the evolution in colour flow space to construct a new
  approximation which solves the mixing of pairs of colour flows one
  transposition apart exactly and exponentiates the resulting energy
  corrections. It is robust against degeneracies and reproduces the
  full evolution to within a few per cent in the phenomenologically
  relevant range.}

\begin{document}

\maketitle

\section{Introduction}

Nearly all measurements at high-energy colliders which teach us about
the details of the underlying hard scattering are infrared sensitive:
they identify jets and measure how much an event differs from one with
more or fewer jets, or with more or less isotropic activity. Examples
are jet rates, event shapes and jet-veto cross sections. These
observables are vital for separating signals from backgrounds, for
instance by isolating particular colour flows to enhance electroweak
over pure QCD processes.

The infrared sensitivity of such cross sections invalidates a
fixed-order perturbative expansion: large logarithms overcome the
smallness of the strong coupling even at considerable momentum
transfers and must be resummed. Most of the currently available
resummations are organised around QCD coherence
\cite{Bassetto:1982ma,Bassetto:1983mvz,Catani:1983bz,Ciafaloni:1980pz,Ciafaloni:1981bp,Dokshitzer:1988bq,Marchesini:1983bm,Mueller:1981ex,Ermolaev:1981cm,Dokshitzer:1982fh},
or around the equivalent, more systematic decoupling of soft from
collinear modes in effective field theories
\cite{Bauer:2000yr,Bauer:2001yt,Bauer:2002nz,Beneke:2002ph}. Parton
showers can be seen as fully differential realisations of such
resummations, and have recently been shown to reach up to (partial)
next-to-next-to-leading logarithmic accuracy
\cite{Dasgupta:2020fwr,vanBeekveld:2024wws,vanBeekveld:2026klt}.

Coherence reduces the impact of colour correlations from soft
radiation and exchanges to a minimum, so that the simplicity of
collinear factorisation can be exploited as far as possible. This
works when the sensitivity to soft radiation is the same throughout
phase space, so that there is a single, {\it global} small expansion
parameter. {\it Non-global} observables, in contrast, are sensitive to
soft radiation differently in different regions of phase space. They
break the coherence argument, and the resummation of the resulting
non-global logarithms requires an infinite tower of coupled evolution
equations. At next-to-leading logarithmic (NLL)
accuracy\footnote{We count logarithmic accuracy in the parton-shower
convention, in which the leading non-global logarithms, $\alpha_s^n
L^n$, are an NLL effect, and the next tower, $\alpha_s^{n+1} L^n$, is
an NNLL effect.} and in the large-$N$ limit, they can be resummed with
a dipole-type parton shower \cite{Dasgupta:2001sh}, by solving the BMS
equation \cite{Banfi:2002hw}, or equivalently through the
renormalisation-group evolution of effective-field-theory
factorisation theorems
\cite{Becher:2015hka,Becher:2016mmh,Balsiger:2018ezi}. Going beyond
NLL requires higher-order corrections to soft radiation, in particular
correlated double-soft emission \cite{Catani:1999ss,Catani:2000pi}.
At large $N$, the next tower, required for next-to-next-to-leading
logarithmic (NNLL) accuracy, has by now been resummed in three
complementary frameworks, namely a generating-functional approach
\cite{Banfi:2021owj,Banfi:2021xzn}, effective-theory
renormalisation-group evolution \cite{Becher:2021urs,Becher:2023vrh,Becher:2026iim},
which has also been extended to sequential-recombination jets
\cite{Becher:2023znt,Becher:2026zon}, and logarithmically accurate
parton showers \cite{Dasgupta:2020fwr,FerrarioRavasio:2023kyg}.
Besides logarithmic accuracy, the treatment of colour is the second
axis of accuracy, since subleading-colour corrections to the NLL
evolution are often expected to be of similar size as the
leading-colour NNLL corrections. Once the full dependence on the number
of colours, $N$, is kept, there is no evident way to simplify the
resulting colour correlations, and their resummation requires
amplitude-evolution methods
\cite{Nagy:2007ty,Nagy:2014mqa,AngelesMartinez:2018cfz,Forshaw:2019ver,Caron-Huot:2015bja,Caron-Huot:2016tzz,Platzer:2022jny}.
These have also been formulated in effective field theory and share
many similarities with earlier work on small-$x$ physics
\cite{Weigert:2003mm}. Subleading colour effects in
these evolution equations also give rise to coherence-violating and
super-leading logarithms
\cite{Forshaw:2006fk,Catani:2011st,Forshaw:2012bi,Forshaw:2021fxs,Becher:2021zkk,Becher:2023mtx,Boer:2024hzh,Becher:2024kmk,Becher:2024nqc,Becher:2025igg,Banerjee:2025kkq,Banfi:2025mra,Becher:2026kbr,Schalch:2026xxk,Becher:2026uih,Dasgupta:2025cgl,Dasgupta:2026mlm}.

Because the colour space grows rapidly with every additional emission,
analytic solutions of such amplitude evolution equations at full
colour are out of reach beyond the first few orders in the soft
emissions and exchanges
\cite{Schwartz:2014wha,Khelifa-Kerfa:2015mma,Khelifa-Kerfa:2025jzl,Khelifa-Kerfa:2026qkv}. All-order solutions
generally require Monte Carlo methods, organised either as a shower \cite{Nagy:2012bt,Nagy:2015hwa,Nagy:2019pjp}
or as an ensemble average over Langevin evolutions of Wilson lines
\cite{Hatta:2013iba,Hagiwara:2015bia,Hatta:2020wre}.  Within
conventional parton showers, several approximate schemes have been
developed to estimate subleading-colour effects
\cite{Platzer:2012np,Platzer:2018pmd,Isaacson:2018zdi,Hoche:2020pxj,Hamilton:2020rcu}. Systematic
expansions around the large-$N$ limit underlie the pioneering Monte
Carlo simulations of full-colour evolution with the \texttt{CVolver}
method
\cite{Platzer:2013fha,DeAngelis:2020rvq,Forshaw:2025bmo,Forshaw:2025fif},
and remain key to its ongoing development.

In this work we analyse the $N$-structure of full-colour cross
sections, mostly analytically, by considering different ways of
expanding around the large-$N$ limit. Our goal is to find out which
expansions converge more quickly to the full-colour result, and which
approximations avoid the additional problems tied to
simulation-friendly colour bases such as the colour flow basis
\cite{tHooft:1973alw,Maltoni:2002mq}, on which many of the available
simulation algorithms and numerical results are built. We treat $1/N$
as a small parameter and distinguish parametric regimes by the size of
the evolution time $t \sim \alpha_s N L$. In the standard parton-shower
counting, $\alpha_s N L \sim 1$, the time $t$ is of order one, but we
also consider extremely large logarithms for which $t$ is as large as
$N^2$. To organise these regimes systematically, we assign $\alpha_s$,
the large logarithm $L$ and $1/N$ each a scaling in a common small
parameter $\lambda$, for example $\alpha_s \sim \lambda^2$ and
$L \sim N \sim \lambda^{-1}$ for $t \sim 1$. This yields a systematic
expansion of the solution of the evolution equations, and hence of the
cross sections, in powers of $\lambda$.

The strict $1/N$ expansion of the evolution operator in the colour
flow basis is a Dyson series and underlies the \texttt{CVolver}
method. It is accurate order by order up to evolution times $t \sim N$ for non-degenerate leading-colour eigenvalues of the anomalous dimension, remains free of singularities at (near-)degeneracies, and breaks down only at $t \sim N^2$,
through secular terms. We contrast it with a reformulation of the
evolution in a perturbatively orthonormal colour basis, constructed
with Rayleigh--Schr\"odinger perturbation theory, which diagonalises
the virtual anomalous dimension. This yields alternative evolution
equations with a purely diagonal virtual part, which suggest new algorithms,
and allows the virtual corrections to be exponentiated, resumming the
secular terms. We find, however, that the resulting expansion of the
eigenvalues and eigenprojectors is limited by branch points of the
spectrum in $1/N$, which arise from (near-)degeneracies of the
leading-colour energies and frequently lie inside $|1/N| = 1/3$. Since
realistic shower times are small, $t \lesssim 0.2$ at $N=3$, our
findings confirm that in the phenomenologically relevant regime the
\texttt{CVolver} method, with the colour-diagonal $1/N^2$ term of the
anomalous dimension exponentiated, is essentially the most reliable way of
approximating full-colour cross sections algorithmically. Exploiting
the locality of the evolution in colour flow space, we finally
construct a new approximation which solves the mixing of pairs of
colour flows one transposition apart exactly and exponentiates the
resulting energy corrections. It is robust against degeneracies and
reproduces the full evolution to within a few per cent in this range.

This paper is organised as follows. In Section~\ref{sec:recap} we briefly
recapitulate the properties of the colour flow basis and the colour
flow operators. In Section~\ref{sec:Nstructure} we give a detailed account
of the $N$-structure of the colour evolution equations, and of how a
power counting in $N$, large logarithms and $\alpha_s$ justifies
different approximations, either at the level of the anomalous
dimensions or through the structure of the resummed cross sections
they generate. We show how the established resummation of large-$N$
towers in the \texttt{CVolver} paradigm solves the evolution
equations, and argue how other ways of expanding around a diagonal
matrix of inner products of colour structures reorganise them.
Section~\ref{sec:pertbasis} is devoted to Rayleigh--Schr\"odinger
perturbation theory as one such paradigm, which could give insight
beyond the Dyson series underlying \texttt{CVolver}. We find that the
matrices relating the colour flow states to the perturbatively
organised states are built entirely from the `ring' and `string'
combinations of Ref.~\cite{Forshaw:2021mtj}. Two uses of the perturbative basis
have to be distinguished. Reformulated in this basis, the evolution
equations acquire a purely diagonal virtual part, with all colour
mixing carried by the real emissions, which can guide the design
of new algorithms for \texttt{CVolver} or related frameworks.
Exponentiating the corrected energies, on the other hand, does not
yield robust results: compared to \texttt{CVolver}, it leads to
numerical issues and to general concerns about convergence. We
quantify these by comparing both expansions order by order with the
exact evolution for several kinematic configurations, and trace them to
branch points of the spectrum in the complex $1/N$ plane, which limit
the convergence of the Rayleigh--Schr\"odinger series and which we
determine analytically for $q\bar q gg$ for all kinematics. We then
present the local approximation, which avoids these problems. In
Section~\ref{sec:conclusions} we summarise and give an outlook.
 
\section{Colour flow basis and colour flow operators}
\label{sec:recap}

Our analysis uses the colour flow basis
\cite{tHooft:1973alw,Maltoni:2002mq}. In this section we recall
several of its properties and set up our notation. In the colour flow
basis, we assign a colour index $c_i$ and an
anticolour index $\bar c_i$ to each external leg $i$
\cite{AngelesMartinez:2018cfz}. An outgoing quark carries only
colour, an outgoing antiquark only anticolour, and a gluon carries
both. Colour lines are counted from $1$, and we set $c_i=0$
($\bar c_i=0$) if leg $i$ carries only anticolour (only colour). A
state with $n = n_q+n_g = n_{\bar q}+n_g$ colour lines then carries
$n$ fundamental indices, $\alpha_1,\dots,\alpha_n$, and $n$
antifundamental indices, $\bar\alpha_1,\dots,\bar\alpha_n$, which
take values $1,\dots,N$. The colour flow states are labelled by
permutations $\sigma_n$ of the colour lines, which specify how these
indices are connected,
\begin{equation}
  \ket{\sigma_n} = \left|
  \begin{array}{ccc}
    1 & \cdots & n \\
    \sigma(1) & \cdots & \sigma(n)
  \end{array}
  \right\rangle = \ket{\sigma(1)\cdots\sigma(n)} \mathrel{\hat{=}} \delta^{\alpha_1}{}_{\bar\alpha_{\sigma(1)}}\,\cdots\,\delta^{\alpha_n}{}_{\bar\alpha_{\sigma(n)}} \ .
\end{equation}
That is, $\ket{\sigma_n}$ denotes the colour structure given by
this string of Kronecker symbols, in which the fundamental index $\alpha_k$
is connected to the antifundamental index $\bar\alpha_{\sigma(k)}\equiv \sigma(\alpha_k)$. In
the single-line notation we only list the images of the permutation,
e.g.\ $\ket{213}$ for $(\sigma(1),\sigma(2),\sigma(3)) = (2,1,3)$.
The colour
flow states span the space of colour singlets, but they are not
orthogonal, and at fixed number of colours $N$ they are in general
overcomplete. For example, for $N=2$ there is no non-vanishing totally
antisymmetric tensor with three indices. The totally antisymmetric
combination of three-line states,
\begin{equation}
  \label{eq:A3state}
  \ket{\mathcal{A}_3} = \ket{123}-\ket{132}+\ket{231}-\ket{213}+\ket{312}-\ket{321} \ ,
\end{equation}
therefore vanishes identically for $N=2$. The
scalar product of two colour flow states is obtained by contracting
their indices. It yields the scalar product matrix
\begin{equation}
  \label{eq:Sdef}
  S_{n,\tau\sigma} = \braket{\tau_n|\sigma_n} =
  \delta^{\bar\alpha_{\tau(1)}}{}_{\alpha_1}\,\cdots\,\delta^{\bar\alpha_{\tau(n)}}{}_{\alpha_n}\,
  \delta^{\alpha_1}{}_{\bar\alpha_{\sigma(1)}}\,\cdots\,\delta^{\alpha_n}{}_{\bar\alpha_{\sigma(n)}}
  = N^{n-\#(\tau_n,\sigma_n)} \ ,
\end{equation}
where $\#(\tau_n,\sigma_n)$ is the minimal number of transpositions
needed to turn $\sigma_n$ into $\tau_n$. Equivalently,
$n-\#(\tau_n,\sigma_n)$ is the number of closed colour loops formed when the Kronecker symbols of the two states are contracted, each loop contributing a factor of $N$. Eq.~\eqref{eq:Sdef} shows
that the off-diagonal entries are suppressed by at least $1/N$
relative to the diagonal ones, so that the colour flow states only
become orthogonal in the limit $N\to\infty$. For $N>n-1$, $S_n$ is positive definite. It becomes singular whenever $N$ is an integer with $|N|\leq n-1$, and it is
indefinite for non-integer $0<N<n-1$. At integer $N$, $S_n$ is the
Gram matrix of the colour tensors, and its null vectors reflect the
overcompleteness. For example, $\ket{\mathcal{A}_3}$ is a null vector
of $S_3$ for $N=2$.

Operators mapping from a colour space with $m$ lines to one with $n$ lines can be expressed as
\begin{eqnarray}
  {\mathbf O}\ket{\sigma_m} &=& \sum_{\tau} O_{\tau\sigma} \ket{\tau_n} \\\nonumber
  \bra{\sigma_m} {\mathbf O}^\dagger  &=& \sum_{\tau} O^*_{\tau\sigma} \bra{\tau_n}  \ .
\end{eqnarray}
Since the colour flow states are not orthogonal, the naive
completeness relation fails, $\sum_\sigma
\ket{\sigma_n}\bra{\sigma_n} \neq {\mathbf 1}$, and projecting
onto $\bra{\tau_n}$ does not single out the component along
$\ket{\tau_n}$. Whenever $S_n$ is invertible, i.e.\ for all $N$
except the integers $|N|\leq n-1$, we can instead define a dual basis
\cite{Platzer:2013fha}
\begin{eqnarray}
  |\sigma_n ] &=& \sum_{\lambda} (S_n^{-1})_{\lambda\sigma}\ket{\lambda_n} \\\nonumber
  [\sigma_n | &=&  \sum_{\lambda} (S_n^{-1})^*_{\sigma\lambda}\bra{\lambda_n} \ .
\end{eqnarray}
In the
large-$N$ expansion, $S_n^{-1}$ is understood as a power series in
$1/N$. By construction, the dual states satisfy
\begin{eqnarray}
  \langle\sigma_n |\tau_n ] &=& \sum_{\lambda} S_{n,\sigma \lambda} (S_n^{-1})_{\lambda\tau}  = \delta_{\tau\sigma} \ , \\\nonumber
  [\tau_n |\sigma_n \rangle &=& \sum_{\lambda} (S_n^{-1})^*_{\tau\lambda} S_{n,\lambda\sigma} = \delta_{\tau\sigma} \ .
\end{eqnarray}
The completeness relation then takes the form
\begin{equation}
  {\mathbf 1} = \sum_{\sigma,\tau} \ket{\sigma_n} \, (S_n^{-1})_{\sigma\tau} \, \bra{\tau_n} \ ,
\end{equation}
and the matrix elements of an operator follow from projecting onto the dual states,
\begin{equation}
  O_{n,\tau\sigma} = [\tau_n | {\mathbf O}\ket{\sigma_n} \ .
\end{equation}
Density matrices, on the other hand, are expanded as
\begin{equation}
  {\mathbf A}_n = \sum_{\tau,\sigma} A_{n,\tau\sigma}\ket{\tau_n}\bra{\sigma_n} \ .
\end{equation}
The trace of a density matrix ${\mathbf A}$ is obtained by contracting
all indices, which in the colour flow basis gives
\begin{equation}
  {\rm Tr}[{\mathbf A}] = \sum_{\tau\sigma} A_{n,\tau\sigma} S_{n,\sigma\tau} = {\rm Tr}[ A_n S_n ]
 .
\end{equation}

The most important operator for this work is the colour charge (or
emission) operator ${\mathbf T}_i$ of leg $i$. It maps a state with
$n$ colour lines onto a state with $n+1$ colour lines, where the
emitted gluon is assigned the colour and anticolour index $n+1$. In the colour
flow basis it decomposes as
\cite{Platzer:2013fha,AngelesMartinez:2018cfz}
\begin{equation}
  \label{eq:Tidecomp}
  {\mathbf T}_i = \lambda_i\, {\mathbf t}_{c_i} - \bar\lambda_i\, \bar{\mathbf t}_{\bar c_i}
  - \frac{1}{N}\left(\lambda_i - \bar\lambda_i\right) {\mathbf s} \ ,
\end{equation}
where $\lambda_i = \sqrt{T_R}$, $\bar\lambda_i = 0$
for a quark, $\lambda_i = 0$, $\bar\lambda_i = \sqrt{T_R}$ for an
antiquark, and $\lambda_i = \bar\lambda_i = \sqrt{T_R}$ for a gluon.
We use the standard normalisation $T_R=1/2$ throughout.
To define the colour-line operators
${\mathbf t}_\alpha$, $\bar{\mathbf t}_{\bar\alpha}$ and ${\mathbf s}$,
we label the colour line of the emitted gluon by $g \equiv n+1$ and
write $\tilde\sigma$ for the trivial embedding of a colour flow
$\sigma$ with $n$ lines into the space with $n+1$ lines, in which the
emitted gluon is a self-connected colour singlet line,
$\tilde\sigma(k) = \sigma(k)$ for $k\leq n$ and $\tilde\sigma(g) = g$.
Furthermore, $\chi_{ab}$ denotes the transposition of $a$ and $b$, with $\chi_{aa}\equiv 1$, and
permutations are composed as $(\sigma\chi)(k) = \sigma(\chi(k))$. Note that $\sigma \chi_{ab}=\chi_{\sigma(a)\sigma(b)}\sigma$. The
colour-line operators then act on the basis states as
\begin{equation}
  \label{eq:tsdef}
  {\mathbf t}_\alpha\ket{\sigma_n} = \ket{(\tilde\sigma\chi_{g\alpha})_{n+1}} \ , \qquad
  \bar{\mathbf t}_{\bar\alpha}\ket{\sigma_n} = \ket{(\chi_{g\bar\alpha}\tilde\sigma)_{n+1}} \ , \qquad
  {\mathbf s}\ket{\sigma_n} = \ket{\tilde\sigma_{n+1}} \ .
\end{equation}
The operator ${\mathbf t}_\alpha$ thus inserts the
emitted gluon into the dipole formed by the colour line $\alpha$ and its
anticolour partner $\bar\alpha_{\sigma(\alpha)}$. The line $\alpha$ is
now connected to the anticolour of the gluon, and the colour of the
gluon to $\bar\alpha_{\sigma(\alpha)}$.
The operator $\bar{\mathbf t}_{\bar\alpha}$ does the same for the dipole
whose colour line ends at $\bar\alpha$, i.e.\
$\bar{\mathbf t}_{\bar\alpha} \ket{\sigma_n} = {\mathbf t}_{\sigma^{-1}(\bar\alpha)}\ket{\sigma_n}$,
and ${\mathbf s}$ adds the emitted gluon as a self-connected colour
singlet line.

Another important operator is the projector ${\mathbf P}_i$ onto the
physical (traceless) colour space of a gluon $i$. It maps states in
which gluon $i$ is a $U(1)$ gluon, i.e.\ $\sigma(c_i)=\bar{c}_i$,
onto zero, and removes the $U(1)$ component of gluon $i$ from all
other states. In the colour flow basis, it reads
\begin{equation}
  \label{eq:U1projector}
  {\mathbf P}_i\, \ket{\sigma_n} = \begin{cases}
    0 & \sigma(c_i)=\bar c_i \ ,\\[4pt]
    \ket{\sigma_n} - \dfrac{1}{N}\,\ket{(\sigma\chi_{c_i\sigma^{-1}(\bar c_i)})_n}
    & \text{else} \ ,
  \end{cases}
\end{equation}
where the transposition $\chi_{c_i\sigma^{-1}(\bar c_i)}$ connects the
colour and anticolour of gluon $i$ with each other and joins their
former partners. The ${\mathbf P}_i$ are commuting orthogonal
projectors with respect to the colour scalar product,
${\mathbf P}_i^2 = {\mathbf P}_i = {\mathbf P}_i^\dagger$ and
$[{\mathbf P}_i,{\mathbf P}_j] = 0$. Applied to the
emitted gluon, ${\mathbf P}_g\,{\mathbf t}_\alpha = {\mathbf t}_\alpha
- \frac{1}{N}{\mathbf s}$ and ${\mathbf P}_g\,\bar{\mathbf t}_{\bar\alpha}
= \bar{\mathbf t}_{\bar\alpha} - \frac{1}{N}{\mathbf s}$, such that the
emission operator of Eq.~\eqref{eq:Tidecomp} takes the compact form
\begin{equation}
  \label{eq:TiProjected}
  {\mathbf T}_i = {\mathbf P}_g\left(\lambda_i\,{\mathbf t}_{c_i} -
  \bar\lambda_i\,\bar{\mathbf t}_{\bar c_i}\right) \ .
\end{equation}
The $1/N$ terms in
${\mathbf T}_i$ thus only ensure that the emitted gluon is a physical
$SU(N)$ gluon. Furthermore, the $SU(N)$ colour charges neither create
nor destroy unphysical $U(1)$ gluons, not even when acting on a gluon
$k$ itself. The projectors therefore commute with the emission
operators, and also with the colour correlators
${\mathbf T}_i\cdot{\mathbf T}_j$ defined below,
\begin{equation}
  \label{eq:TPcommute}
  {\mathbf T}_i\,{\mathbf P}_k = {\mathbf P}_k\,{\mathbf T}_i \ , \qquad
  \left[{\mathbf T}_i\cdot{\mathbf T}_j\,,\,{\mathbf P}_k\right] = 0 \ ,
\end{equation}
for all legs $i,j$ and all gluons $k\neq g$. In the first relation,
${\mathbf P}_k$ acts on the space with $n$ colour lines on the left-hand
side, and on the space with $n+1$ colour lines on the right-hand side.

The hermitian conjugate ${\mathbf T}_i^\dagger$ maps a state with
$n+1$ colour lines back onto a state with $n$ colour lines. To write
it down, we define for a flow $\rho$ with $n+1$ lines the flow
$\rho\backslash g$ with $n$ lines, in which $g$ is removed from its
cycle,
\begin{equation}
  \label{eq:removeg}
  (\rho\backslash g)(k) = \begin{cases}
    \rho(g) & \rho(k)=g \ ,\\
    \rho(k) & \text{else} \ .
  \end{cases}
\end{equation}
In terms of the Kronecker symbols, this corresponds to contracting
$\alpha_g$ with $\bar\alpha_g$, which closes a colour loop and yields
a factor of $N$ if $\rho(g)=g$. The hermitian conjugates of the
colour-line operators then act as
\begin{eqnarray}
  \label{eq:tsdagger}
  {\mathbf t}_\alpha^\dagger\ket{\tau_{n+1}} &=& N^{\delta_{\tau(\alpha),g}}\,\ket{((\tau\chi_{g\alpha})\backslash g)_n} \ , \\\nonumber
  \bar{\mathbf t}_{\bar\alpha}^\dagger\ket{\tau_{n+1}} &=& N^{\delta_{\tau(g),\bar\alpha}}\,\ket{((\chi_{g\bar\alpha}\tau)\backslash g)_n} \ , \\\nonumber
  {\mathbf s}^\dagger\ket{\tau_{n+1}} &=& N^{\delta_{\tau(g),g}}\,\ket{(\tau\backslash g)_n} \ .
\end{eqnarray}
The operator ${\mathbf t}_\alpha^\dagger$ contracts the colour line
$\alpha$ with the anticolour of $g$, such that the gluon is absorbed
into the line $\alpha$. A factor of $N$ arises if $g$ was attached to
the line $\alpha$, $\tau(\alpha)=g$. In particular,
${\mathbf s}^\dagger{\mathbf t}_\alpha = {\mathbf 1}$,
${\mathbf s}^\dagger{\mathbf s} = N\,{\mathbf 1}$ and
${\mathbf t}_\alpha^\dagger{\mathbf t}_\alpha = N\,{\mathbf 1}$.
Since ${\mathbf P}_g$ is an orthogonal projector, Eq.~\eqref{eq:TiProjected}
implies
\begin{equation}
  \label{eq:Tidagger}
  {\mathbf T}_i^\dagger = \left(\lambda_i\,{\mathbf t}_{c_i}^\dagger -
  \bar\lambda_i\,\bar{\mathbf t}_{\bar c_i}^\dagger\right){\mathbf P}_g \ ,
\end{equation}
such that on a physical amplitude, ${\mathbf P}_g\ket{{\cal M}_{n+1}}
= \ket{{\cal M}_{n+1}}$, all $1/N$ terms drop out,
\begin{equation*}
  {\mathbf T}_i^\dagger\ket{{\cal M}_{n+1}} = \left(\lambda_i\,{\mathbf
  t}_{c_i}^\dagger - \bar\lambda_i\,\bar{\mathbf t}_{\bar
  c_i}^\dagger\right)\ket{{\cal M}_{n+1}} \ .
\end{equation*}

We define the colour correlator as ${\mathbf T}_i\cdot{\mathbf T}_j
\equiv {\mathbf T}_i^\dagger{\mathbf T}_j$, which contracts the colour
indices of the emitted gluon. It is hermitian and symmetric,
${\mathbf T}_i\cdot{\mathbf T}_j = {\mathbf T}_j\cdot{\mathbf T}_i$.
Its building blocks follow from
Eqs.~\eqref{eq:tsdef} and \eqref{eq:tsdagger},
\begin{eqnarray}
  \label{eq:ttblocks}
  {\mathbf t}_\alpha^\dagger{\mathbf t}_\beta\ket{\sigma_n} &=&
  N^{\delta_{\alpha\beta}}\,\ket{(\sigma\chi_{\alpha\beta})_n} \ , \qquad
  \bar{\mathbf t}_{\bar\alpha}^\dagger\bar{\mathbf t}_{\bar\beta}\ket{\sigma_n} =
  N^{\delta_{\bar\alpha\bar\beta}}\,\ket{(\chi_{\bar\alpha\bar\beta}\sigma)_n} \ , \\\nonumber
  {\mathbf t}_\alpha^\dagger\bar{\mathbf t}_{\bar\beta}\ket{\sigma_n} &=&
  \bar{\mathbf t}_{\bar\beta}^\dagger{\mathbf t}_\alpha\ket{\sigma_n} =
  N^{\delta_{\sigma(\alpha)\bar\beta}}\,\ket{(\chi_{\sigma(\alpha)\bar\beta}\,\sigma)_n} \ ,
\end{eqnarray}
together with ${\mathbf t}_\alpha^\dagger{\mathbf s}
= \bar{\mathbf t}_{\bar\alpha}^\dagger{\mathbf s} = {\mathbf 1}$.
Transpositions acting from the right exchange colour lines, while
transpositions acting from the left exchange anticolour lines. For
$i\neq j$, the correlator therefore acts on an arbitrary colour flow
as
\begin{eqnarray}
  \label{eq:TiTj}
  {\mathbf T}_i\cdot{\mathbf T}_j\ket{\sigma_n} &=&
  \lambda_i\lambda_j\,\ket{(\sigma\chi_{c_ic_j})_n}
  + \bar\lambda_i\bar\lambda_j\,\ket{(\chi_{\bar c_i\bar c_j}\sigma)_n}
  - \lambda_i\bar\lambda_j\,N^{\delta_{\sigma(c_i)\bar c_j}}\,
  \ket{(\chi_{\sigma(c_i)\bar c_j}\,\sigma)_n}
  \\\nonumber
  &-& \bar\lambda_i\lambda_j\,N^{\delta_{\sigma(c_j)\bar c_i}}\,
  \ket{(\chi_{\sigma(c_j)\bar c_i}\,\sigma)_n}
  - \frac{1}{N}\left(\lambda_i-\bar\lambda_i\right)\left(\lambda_j-\bar\lambda_j\right)\ket{\sigma_n} \ .
\end{eqnarray}
Each term is either diagonal or a single colour reconnection, such
that ${\mathbf T}_i\cdot{\mathbf T}_j$ only connects colour flows
which differ by at most one transposition
\cite{AngelesMartinez:2018cfz}. The only term enhanced by $N$ is the
diagonal one, which arises if $i$ and $j$ are colour connected in
$\sigma$, i.e.\ $\sigma(c_i)=\bar c_j$ or $\sigma(c_j)=\bar c_i$.
This is the origin of the leading-$N$ dipole structure of the soft
anomalous dimension. For $i=j$, Eq.~\eqref{eq:ttblocks} gives
${\mathbf T}_i\cdot{\mathbf T}_i = T_R\,(N-1/N)\,{\mathbf 1} = C_F\,{\mathbf 1}$
for a quark or an antiquark. For a gluon, the cross terms
${\mathbf t}_{c_i}^\dagger\bar{\mathbf t}_{\bar c_i}$ and
$\bar{\mathbf t}_{\bar c_i}^\dagger{\mathbf t}_{c_i}$ reconnect the colour
and anticolour of the gluon itself, and one finds
\begin{equation}
  \label{eq:TgTg}
  {\mathbf T}_i\cdot{\mathbf T}_i = C_A\,{\mathbf P}_i \ ,
\end{equation}
rather than $C_A\,{\mathbf 1}$.

Finally, the cyclicity of the trace and the hermiticity of the
colour correlator imply
\begin{equation}
  \label{eq:traceTiTj}
  {\rm Tr}\left[{\mathbf T}_i\,{\mathbf A}_n\,{\mathbf T}_j^\dagger\right]
  = {\rm Tr}\left[({\mathbf T}_i\cdot{\mathbf T}_j)\,{\mathbf A}_n\right]
  = {\rm Tr}\left[{\mathbf A}_n\,({\mathbf T}_i\cdot{\mathbf T}_j)\right] \ .
\end{equation}
The first equality relates the colour structure of a real emission,
which acts on both the amplitude and its conjugate, to the colour
correlator of a virtual exchange. The second equality states that, at
the level of the cross section, it does not matter whether a colour
correlator acts on the amplitude or on its conjugate. Together, these
properties ensure the cancellation between real and virtual
contributions, and hence the unitarity of the evolution as
implemented in \texttt{CVolver}.

\section{The $N$-structure of resummed cross sections}
\label{sec:Nstructure}

With this notation we can now analyse the structure of the evolution
equations in the colour flow basis. On general grounds, from either
effective field theory \cite{Becher:2016mmh} or a direct QCD analysis
\cite{Platzer:2022jny}, they take the basis-independent form, here at
leading order,
\begin{equation*}
  -\frac{\partial}{\partial \ln\mu}{\mathbf A}_n = {\mathbf \Gamma}_n {\mathbf A}_n + {\mathbf A}_n {\mathbf \Gamma}_n^\dagger
  - {\mathbf D}_n^\mu{\mathbf A}_{n-1} {\mathbf D}_{n\mu}^\dagger \ .
\end{equation*}
It is natural to normalise the various objects as
\begin{equation}
  {\mathbf \Gamma}_n = \frac{\as}{4\pi} N\ \tilde{\mathbf \Gamma}_n\qquad {\mathbf D}_n^\mu = \sqrt{\frac{\as}{4\pi}}\ \tilde{\mathbf D}_n^\mu\qquad
  {\mathbf A}_n = \frac{1}{N^n}\ \tilde{\mathbf A}_n \ .
\end{equation}
In this way the evolution is uniform in the 't Hooft coupling $\as N$.
We introduce the evolution time
\begin{equation}
  t = \frac{N}{2 \beta_0} \ln \frac{\as\left(\mu\right)}{\as\left(\mu_h\right)}\qquad
  \frac{\mathrm{d}}{\mathrm{d} \ln\mu}= -N\frac{\as(\mu)}{4\pi}\frac{\mathrm{d}}{\mathrm{d} t} \ ,
\end{equation}
which starts at $t=0$ at the hard scale $\mu_h$ and increases as $\mu$
is lowered towards the infrared. Here we have used the one-loop
running of $\alpha_s$, ${\rm d}\as/{\rm d}\ln\mu = -2\beta_0\as^2/(4\pi)$\footnote{Higher
orders introduce additional terms, which are addressed by the
second-order ingredients derived in
Refs.~\cite{Platzer:2020lbr,Platzer:2022jny}.}.
The resulting evolution equation then reads
\begin{equation}
  \label{eq:Aevolution}
\frac{\partial}{\partial t}\tilde{\mathbf A}_n =  \tilde{\mathbf \Gamma}_n \tilde{\mathbf A}_n + \tilde{\mathbf A}_n \tilde{\mathbf \Gamma}_n^\dagger
  - \tilde{\mathbf D}_n^\mu\tilde{\mathbf A}_{n-1} \tilde{\mathbf D}_{n\mu}^\dagger \ .
\end{equation}

Our starting point is to use the $N$-dependence of
$\tilde{\mathbf \Gamma}_n$ and $\tilde{\mathbf D}_n^\mu$ to expose the
$N$-structure of the evolved density operator and of the resummed cross
section at different levels of approximation around the large-$N$
limit. In the colour flow basis, the density operator has the expansion
\begin{equation}
  {\mathbf A}_n = \sum_{\tau,\sigma} A_{n,\tau\sigma} \ket{\tau_n} \bra{\sigma_n}  =
  \sum_{\tau,\sigma} \tilde{A}_{n,\tau\sigma} \frac{\ket{\tau_n}}{N^{n/2}} \frac{\bra{\sigma_n}}{N^{n/2}} \ ,
\end{equation}
where $\tilde{A}_{n,\tau\sigma}$ are the corresponding matrix elements
of $\tilde{\mathbf A}_n$. The rescaled states $\ket{\tau_n}/N^{n/2}$
have unit norm and become orthonormal in the large-$N$ limit.

At one loop, the soft anomalous dimension and the emission operator
are given in terms of the colour charges of Section~\ref{sec:recap} by
\begin{equation}
  \label{eq:GammaDcharges}
  \tilde{\mathbf \Gamma}_n = \frac{4}{N}\sum_{i<j} V_{ij}\,{\mathbf T}_i\cdot{\mathbf T}_j \ ,
  \qquad
  \tilde{\mathbf D}_n^\mu = 2\sum_i {\mathbf T}_i\, J_i^\mu \ ,
  \qquad
  J_i^\mu = \frac{n_i^\mu}{n_i\cdot n_g} \ ,
\end{equation}
where the sums run over the legs of the state with $n$ and $n-1$
colour lines, respectively, $n_i$ is the light-like direction of leg
$i$, normalised to unit energy, and $n_g$ the direction of the emitted
gluon. The integrated dipole functions $V_{ij}$ follow from the emission
kernel $W_{ij} = J_i\cdot J_j = n_i\cdot n_j/(n_i\cdot n_g\, n_j\cdot n_g)$,
integrated over the direction of the emitted gluon with a collinear
regulator,
\begin{equation}
  \label{eq:Vdef}
  V_{ij} = \int\frac{{\rm d}\Omega_g}{4\pi}\, W_{ij} \ ,
\end{equation}
see Eq.~\eqref{eq:Vsmallcut} for the requirements on the regularisation. With these
normalisations, the real emission integrated over the full solid angle
of the emitted gluon and the virtual correction are related by
\begin{equation}
  \label{eq:unitarity}
  \int\frac{{\rm d}\Omega_g}{4\pi}\,\tilde{\mathbf D}_{n\mu}^\dagger\tilde{\mathbf D}_n^\mu
  = N\left(\tilde{\mathbf \Gamma}_{n-1}+\tilde{\mathbf \Gamma}_{n-1}^\dagger\right)\, ,
\end{equation}
which, together with Eq.~\eqref{eq:traceTiTj}, ensures the unitarity
of the evolution. This holds in the inclusive case, in which the
emitted gluons are not subject to any veto. Most of our discussion does not depend on the explicit
form of the $V_{ij}$. In particular, they may include imaginary
Coulomb or Glauber phases, which drop out of
$\tilde{\mathbf \Gamma}+\tilde{\mathbf \Gamma}^\dagger$, as well as
collinear contributions proportional to the Casimirs of the individual
legs, provided that these are accompanied by the corresponding
real-emission contributions such that Eq.~\eqref{eq:unitarity} remains
satisfied.
Inserting Eqs.~\eqref{eq:TiTj} and \eqref{eq:Tidecomp} into
Eq.~\eqref{eq:GammaDcharges}, the one-loop anomalous dimension acts as
\begin{equation}
  \tilde{\mathbf \Gamma}_n\ket{\sigma_n} = \sum_{\tau} \tilde{\Gamma}_{\tau\sigma} \ket{\tau_n}\qquad
  \tilde{\Gamma}_{\tau\sigma} = \gamma_{\tau}\delta_{\tau\sigma} + \frac{1}{N} \Sigma_{\tau\sigma} + \frac{1}{N^2} \rho \delta_{\tau\sigma} \ ,
\end{equation}
as well as
\begin{equation}
 \tilde{\mathbf D}_n^\mu\ket{\sigma_{n-1}} = \sum_{\tau} \tilde{D}^\mu_{\tau\sigma} \ket{\tau_{n}}\qquad
  \tilde{D}^\mu_{\tau\sigma} = T^\mu_{\tau\sigma} + \frac{1}{N} Q^\mu_{\tau\sigma} \ .
\end{equation}
The matrix elements of $\tilde{{\mathbf A}}_n$ therefore obey an
evolution equation whose coefficients are polynomials in $1/N$,
\begin{eqnarray}
  \label{eq:Atildeevolution}
  \frac{\partial}{\partial t} \tilde{A}_{n,\tau\sigma} &=&
  \left(\gamma_{\tau}+\gamma_{\sigma}\right)\tilde{A}_{n,\tau\sigma}
  - T^\mu_{\tau\tau'}\tilde{A}_{n-1,\tau'\sigma'} T^*_{\mu,\sigma\sigma'}\\\nonumber
  &+& \frac{1}{N}\left( \Sigma_{\tau\tau'}\tilde{A}_{n,\tau'\sigma}
  + \tilde{A}_{n,\tau\sigma'}\Sigma^*_{\sigma\sigma'}
  - T^\mu_{\tau\tau'}\tilde{A}_{n-1,\tau'\sigma'} Q^*_{\mu,\sigma\sigma'}
  - Q^\mu_{\tau\tau'}\tilde{A}_{n-1,\tau'\sigma'} T^*_{\mu,\sigma\sigma'}
  \right) \\\nonumber
  &+& \frac{1}{N^2} \left(
  (\rho+\rho^*) \tilde{A}_{n,\tau\sigma} - Q^\mu_{\tau\tau'}\tilde{A}_{n-1,\tau'\sigma'} Q^*_{\mu,\sigma\sigma'}
  \right) \ ,
\end{eqnarray}
where summation over repeated indices is implied. The resulting cross
section is given by the trace of the density operator,
\begin{equation}
    \label{eq:crosssection}
  {\rm Tr}{\mathbf A}_n(t) = \tilde{A}_{n,\tau\sigma}(t)\tilde{S}_{n,\sigma\tau} \ .
\end{equation}
Here $\tilde{S}_{n,\sigma\tau} = N^{-n}S_{n,\sigma\tau}$, which admits an expansion in $1/N$ as
\begin{equation}
\tilde{S}_{n,\tau\sigma} = \delta_{\tau\sigma} + \frac{1}{N} \tilde{S}^{(1)}_{n,\tau\sigma} +  \frac{1}{N^2} \tilde{S}^{(2)}_{n,\tau\sigma} + \dots \ ,
\end{equation}
where the matrix elements of $\tilde{S}^{(k)}_n$ are non-vanishing only
if the two permutations differ by $k$ transpositions. Expanding both
the evolution equation and the scalar product matrix splits the
density operator into diagonal and increasingly off-diagonal matrix
elements, which, together with the scalar product matrix, give rise to
the subleading-$N$ corrections to the cross section. Indeed,
the ingredients of Eq.~\eqref{eq:Atildeevolution} obey simple selection
rules \cite{Platzer:2013fha,AngelesMartinez:2018cfz}, which we collect
in Appendix~\ref{app:swapgrading}. Real emissions
can only preserve or increase the number of transpositions between the
colour flows of the amplitude and of its conjugate, whereas each
virtual reconnection $\Sigma$ changes this number by one, in either
direction, at the cost of an explicit factor of $1/N$. A virtual
correction can therefore reduce the swap suppression only by
introducing an explicit suppression of the same order. This motivates a counting in which matrix elements of the density
operator whose colour flows differ by $k$ transpositions
contribute to the cross section only at relative
order $1/N^k$, either directly through the scalar product matrix or
after being brought back towards the diagonal by explicitly
$1/N$-suppressed virtual reconnections. This is the
\texttt{CVolver} paradigm
\cite{Platzer:2013fha,AngelesMartinez:2018cfz,DeAngelis:2020rvq},
which solves Eq.~\eqref{eq:Atildeevolution} order by order in the
combined counting of swaps and explicit powers of $1/N$, such that the
cross section of Eq.~\eqref{eq:crosssection} is obtained order by order
in $1/N$. Formally,
we split each matrix element of $\tilde{A}_n$ according to the number
$k$ of transpositions between its two colour flows, and expand it in
explicit powers of $1/N$,
\begin{equation}
  \label{eq:Aklexpansion}
 \tilde{A}_{n,\tau\sigma} = \sum_{k,\ell}\frac{1}{N^\ell}\,\tilde{A}^{(k,\ell)}_{n,\tau\sigma} \ ,
\end{equation}
where $\tilde{A}^{(k,\ell)}_{n,\tau\sigma}$ is non-zero only if the
two permutations differ by $k$ transpositions, and carries an explicit
suppression of $1/N^\ell$. The swap suppression
$1/N^k$ then enters only through the scalar product matrix,
${\rm Tr}\,{\mathbf A}_n=\sum_{k,\ell}N^{-(k+\ell)}\sum_{\tau,\sigma}\tilde{A}^{(k,\ell)}_{n,\tau\sigma}$.
Their precise definition and the evolution equations they
obey are given in Appendix~\ref{app:swapgrading}. Through such
an analysis, or the explicit algorithmic construction of
\texttt{CVolver}, one concludes that the cross section obtained by
solving this evolution equation, or by running \texttt{CVolver}, takes
the form
\begin{equation}
  \label{eq:cnkdef}
  {\rm Tr}{\mathbf A}_n = c_{n,0}(t) + \frac{1}{N}c_{n,1}(t) +
  \frac{1}{N^2}c_{n,2}(t)+ \dots \ ,
\end{equation}
where the dependence on the 't Hooft coupling and the large logarithms
appears through the evolution variable $t\approx\alpha_s N L/(4\pi)$, with $L$ a large logarithm. For a fixed number of emissions, each emission contributes one power
of the 't Hooft coupling, such that $c_{n,k}(t)={\cal O}(t^{\,n-n_0})$
for small $t$, where $n_0$ is the number of colour lines of the hard
process. Since we have absorbed the coupling factors into the evolution
variable, this counting is manifest: the coefficients depend on $\alpha_s$
and $N$ only through $t$. Note, however, that the individual $c_{n,k}$ depend on the collinear
regulator $\lambda_c$ of the dipole functions, see
Eq.~\eqref{eq:Vsmallcut}, since real emissions and virtual corrections
at fixed multiplicity are separately collinear divergent. Only the sum
over multiplicities, $\sum_n c_{n,k}(t)$, has a finite limit for
$\lambda_c\to0$.

The evolution equation \eqref{eq:Atildeevolution} has been formulated
in the colour flow basis. Its virtual and real-emission operators have
a particularly simple, sparse structure there, but the basis is not
orthogonal, so the scalar product matrix has to be included when
forming the cross section, Eq.~\eqref{eq:crosssection}. This raises the
question of whether other basis choices are more convenient. Exactly
orthogonal bases exist, such as the multiplet bases of
Refs.~\cite{Keppeler:2012ih,Sjodahl:2015qoa,Keppeler:2023msu,Keppeler:2025aax,Bourjaily:2025hvq},
which are increasingly used for amplitudes and colour
sums~\cite{Bolinder:2025gbj,Frederix:2026cay} and have recently been
used for exact soft-gluon evolution with many
jets~\cite{Chargeishvili:2026qke}. However, they generally lose the simple
structure of the evolution operators and their explicit dependence on
$N$, and their basis vectors typically superpose colour flows several
transpositions apart with coefficients of order one, so that they
correlate colour flows non-locally. For $q\bar q gg$, for instance, one
of the two octet--octet states is proportional to $\ket{231}-\ket{312}$,
two flows two transpositions apart. A
natural compromise is a basis which is orthonormal in the perturbative
sense, i.e.\ order by order in $1/N$, and which reduces to the
colour flow basis in the large-$N$ limit. The simplest such basis is
obtained by a symmetric orthogonalisation of the colour flow states,
$\sum_\lambda (\tilde S_n^{-1/2})_{\lambda\sigma}\ket{\lambda_n}$, which is
orthonormal with respect to $\tilde S_n$. Since
$\tilde S_n = {\mathbf 1} + {\cal O}(1/N)$, its square root and inverse square root
exist as expansions in $1/N$. In this basis, the density matrix has the
coefficients
\begin{equation}
  \tilde{B}_{n,\tau\sigma} = \big(\sqrt{\tilde{S}_{n}}\big)_{\tau\tau'}\, \tilde{A}_{n,\tau'\sigma'}\, \big(\sqrt{\tilde{S}_{n}}\big)_{\sigma'\sigma} \ ,
  \qquad
  {\rm Tr}\, {\mathbf A}_n = \sum_\sigma \tilde{B}_{n,\sigma\sigma} \ ,
\end{equation}
and the cross section is simply the sum of their diagonal elements,
without any further reference to the scalar product matrix.
This allows us to formulate an evolution equation for
$\tilde{B}_n$. Since $\tilde{B}_n$ arises from a change of
basis, this equation has exactly the same structure as
Eq.~\eqref{eq:Atildeevolution}, with the matrices
$\tilde\Gamma\to\sqrt{\tilde S_n}\,\tilde\Gamma\,\sqrt{\tilde S_n}^{\,-1}$
and
$\tilde D^\mu\to\sqrt{\tilde S_n}\,\tilde D^\mu\sqrt{\tilde S_{n-1}}^{\,-1}$.
We stress that the inverse
square root of the scalar product matrix only exists as an expansion in
$1/N$. Through next-to-leading colour we find
\begin{eqnarray}
  \frac{\partial}{\partial t} \tilde{B}_{n,\tau\sigma} & = & \left(\gamma_{\tau}+\gamma_{\sigma}\right)\tilde{B}_{n,\tau\sigma}
  - T^\mu_{\tau\tau'}\tilde{B}_{n-1,\tau'\sigma'} T^*_{\mu,\sigma\sigma'}\\\nonumber
  & + & \frac{1}{N}\left(
  \Sigma_{\tau\tau'}\tilde{B}_{n,\tau'\sigma}
  + \tilde{B}_{n,\tau\sigma'}\Sigma^*_{\sigma\sigma'}
  - T^\mu_{\tau\tau'}\tilde{B}_{n-1,\tau'\sigma'} Q^*_{\mu,\sigma\sigma'}
  - Q^\mu_{\tau\tau'}\tilde{B}_{n-1,\tau'\sigma'} T^*_{\mu,\sigma\sigma'}\right)\\\nonumber
  &+& \frac{1}{2N}\Big(\big[[\tilde{S}^{(1)}_n,\gamma_n],\tilde{B}_n\big]
  - K^\mu\tilde{B}_{n-1}T^\dagger_\mu - T^\mu\tilde{B}_{n-1}K^\dagger_\mu\Big)_{\tau\sigma}
  + {\cal O}\left(\frac{1}{N^2}\right) \ ,
\end{eqnarray}
where, in matrix notation, $\gamma_n={\rm diag}(\gamma_\sigma)$ and
$K^\mu = \tilde{S}^{(1)}_n T^\mu - T^\mu \tilde{S}^{(1)}_{n-1}$. The
virtual part thus only involves the commutator
$[\tilde S^{(1)}_n,\gamma_n]_{\tau\sigma}=\tilde S^{(1)}_{n,\tau\sigma}(\gamma_\sigma-\gamma_\tau)$,
i.e.\ differences of leading-order energies, and the real part only
the failure of $\tilde S^{(1)}$ to commute with the emission.
This equation can be implemented in the \texttt{CVolver} paradigm, but
bypasses the explicit treatment of the scalar product matrix.
In a shower framework, only shower paths which
end in a diagonal state $\tilde{B}_{n,\sigma\sigma}$ then have to be
considered. Here we have naively expanded the square root of the
scalar product matrix as
\begin{equation}
  \sqrt{\tilde{S}_{n,\tau\sigma}} = \delta_{\tau\sigma} + \frac{1}{2N} \tilde{S}_{n,\tau\sigma}^{(1)} + \dots \ ,
\end{equation}
although other matrix square roots could be used as well, a freedom
which we exploit in the following sections.

\section{Perturbative orthogonal and diagonalising bases}
\label{sec:pertbasis}

Suitably normalised colour flow states are orthonormal in the
large-$N$ limit, and the evolution operators admit expansions in
$1/N$. This suggests a different way of organising the large-$N$
structure: we expand the density operator in a basis which, like the
one obtained with the square root of the scalar product matrix, is
perturbatively orthonormal, but which at the same time
\emph{diagonalises} the virtual evolution operator
${\mathbf \Gamma}_n$, order by order in $1/N$. Constructing such a
basis is precisely the task of Rayleigh--Schr\"odinger (RS)
perturbation theory, familiar from quantum mechanics.

We shall therefore expand
\begin{equation}
  \ket{\sigma_n} = \hat{R}_{\tau\sigma}\ket{e_{n,\tau}}\qquad
  \hat{R}_{\tau\sigma} = \delta_{\tau\sigma} + \frac{1}{N} \hat{R}_{\tau\sigma}^{(1)} + \frac{1}{N^2} \hat{R}_{\tau\sigma}^{(2)} + \dots \ ,
\end{equation}
such that $\tilde{\mathbf \Gamma}_n$ acts diagonally on the states
$\ket{e_{n,\sigma}}$ up to higher orders in $1/N$. We require these
states to be orthonormal with respect to the normalised scalar
product, in which the colour flow states have the scalar product
matrix $\tilde S_n$, i.e.\
$N^{-n}\braket{e_{n,\sigma}|e_{n,\tau}} = \delta_{\tau\sigma}$ in a
perturbative sense. Since $\tilde S_n = {\mathbf 1}+{\cal O}(1/N)$, the
perturbed states reduce to the colour flow states at leading order,
$\hat R^{(0)}_{\tau\sigma}=\delta_{\tau\sigma}$. The notation
anticipates that this transfer matrix is the inverse, $\hat{R} =
R^{-1}$, of the coefficient matrix $R$ of the perturbed states, which
we give explicitly in Section~\ref{sec:ptorders}. In addition, we require
that the new states diagonalise the virtual evolution operator, with
eigenvalues (energies) $E_{\sigma}$, again in a perturbative sense,
\begin{equation}
  \label{eq:eigenE}
  \tilde{\mathbf \Gamma}_{n} \ket{e_{n,\sigma}} = E_{\sigma} \ket{e_{n,\sigma}} \ .
\end{equation}
Eigenstates of $\tilde{\mathbf \Gamma}_n$ with different eigenvalues are
only guaranteed to be orthogonal if $\tilde{\mathbf \Gamma}_n$ is hermitian
with respect to the colour scalar product, which is only the case in the
absence of Glauber phases. We therefore assume throughout this section
that the anomalous dimension is free of
phases.\footnote{The perturbative diagonalisation still works in the
  presence of phases, but the eigenstates are then no longer
  orthogonal, and corrections to the scalar product have to be
  included.} Even without phases, hermiticity alone does not
guarantee an orthogonal eigenbasis at finite $N$, since the colour
scalar product loses its positive definiteness for $N\leq n-1$, see
Section~\ref{sec:recap}. The orthogonal diagonalisation is therefore
only possible in a perturbative sense, order by order in $1/N$. In
this perturbatively orthonormal and diagonalising basis, the density
operator has the coefficients
\begin{equation}
  \tilde{C}_{n,\tau\sigma} = \hat{R}_{\tau\tau'}\tilde{A}_{n,\tau'\sigma'} \hat{R}^*_{\sigma\sigma'} \qquad
  \tilde{\mathbf A}_n = \sum_{\tau\sigma} \tilde{C}_{n,\tau\sigma} \ket{e_{n,\tau}}\bra{e_{n,\sigma}} \ .
\end{equation}
Owing to the perturbative orthonormality of the states $\ket{e_{n,\sigma}}$, the cross section is
\begin{equation}
  \label{eq:traceC}
  {\rm Tr}\,{\mathbf A}_n = \sum_{\sigma} \tilde{C}_{n,\sigma\sigma} \ .
\end{equation}
 
In the perturbed basis the virtual evolution is diagonal by
construction, and the evolution equation takes the form
\begin{equation}
  \label{eq:Cevolution}
  \frac{\partial}{\partial t} \tilde{C}_{n,\tau\sigma} =
  \left(E_{\tau}+E_{\sigma}\right)\tilde{C}_{n,\tau\sigma}
  - \hat{D}_{n,\tau\tau'}\,\tilde{C}_{n-1,\tau'\sigma'}\,\hat{D}^*_{n,\sigma\sigma'} \ ,
\end{equation}
where $E_{\sigma}$ are the energies of Eq.~\eqref{eq:eigenE}, which
are real since $\tilde{\mathbf \Gamma}_n$ is hermitian, and $\hat{D}_{n,\tau\sigma}$ are the matrix elements
of the emission operator in the perturbed basis,
\begin{equation}
  \label{eq:Dhatdef}
  \tilde{\mathbf D}_n \ket{e_{n-1,\sigma}} = \sum_{\tau} \hat{D}_{n,\tau\sigma} \ket{e_{n,\tau}} \ .
\end{equation}
Both admit expansions in $1/N$,
\begin{equation}
  E_{\sigma} = E^{(0)}_{\sigma} + \frac{1}{N} E^{(1)}_{\sigma} + \frac{1}{N^2} E^{(2)}_{\sigma} + \dots\qquad
  \hat{D}_{n,\tau\sigma} = \hat{D}^{(0)}_{n,\tau\sigma} + \frac{1}{N} \hat{D}^{(1)}_{n,\tau\sigma} + \frac{1}{N^2} \hat{D}^{(2)}_{n,\tau\sigma} + \dots \ ,
\end{equation}
with $E^{(0)}_{\sigma} = \gamma_{\sigma}$. The first-order
perturbation is $\Sigma$, which has no diagonal matrix elements, so
that standard RS perturbation theory gives
$E^{(1)}_{\sigma} = \Sigma_{\sigma\sigma} = 0$. In fact, for non-degenerate leading-order energies, \emph{all
odd-order corrections to the eigenvalues vanish},
$E^{(2k+1)}_{\sigma} = 0$, as a consequence of the bipartite structure
of $\Sigma$; we prove this in Appendix~\ref{app:oddparity}, where we
also discuss the degenerate case. In a strict $1/N$ expansion (we
consider resummations in Section~\ref{sec:resumtowers}) we further
expand the density operator itself,
\begin{equation}
  \tilde{C}_{n,\tau\sigma}(t) = \tilde{C}^{(0)}_{n,\tau\sigma}(t) + \frac{1}{N} \tilde{C}^{(1)}_{n,\tau\sigma}(t)
  + \frac{1}{N^2} \tilde{C}^{(2)}_{n,\tau\sigma}(t) + \dots \ ,
\end{equation}
and collecting powers of $1/N$ in Eq.~\eqref{eq:Cevolution} yields the
tower of evolution equations
\begin{equation}
  \label{eq:Ctower}
  \frac{\partial}{\partial t} \tilde{C}^{(k)}_{n,\tau\sigma} =
  \sum_{j=0}^{k}\left(E^{(j)}_{\tau}+E^{(j)}_{\sigma}\right)\tilde{C}^{(k-j)}_{n,\tau\sigma}
  - \sum_{i+j+l=k} \hat{D}^{(i)}_{n,\tau\tau'}\,\tilde{C}^{(j)}_{n-1,\tau'\sigma'}\,\hat{D}^{(l)*}_{n,\sigma\sigma'} \ ,
\end{equation}
in which the virtual contribution is strictly diagonal at every
order. Explicitly, through second order,
\begin{eqnarray}
  \frac{\partial}{\partial t} \tilde{C}^{(0)}_{n,\tau\sigma} &=&
  \left(E^{(0)}_{\tau}+E^{(0)}_{\sigma}\right)\tilde{C}^{(0)}_{n,\tau\sigma}
  - \hat{D}^{(0)}_{n,\tau\tau'}\,\tilde{C}^{(0)}_{n-1,\tau'\sigma'}\,\hat{D}^{(0)*}_{n,\sigma\sigma'} \ , \\\nonumber
  \frac{\partial}{\partial t} \tilde{C}^{(1)}_{n,\tau\sigma} &=&
  \left(E^{(0)}_{\tau}+E^{(0)}_{\sigma}\right)\tilde{C}^{(1)}_{n,\tau\sigma}
  - \hat{D}^{(0)}_{n,\tau\tau'}\,\tilde{C}^{(1)}_{n-1,\tau'\sigma'}\,\hat{D}^{(0)*}_{n,\sigma\sigma'}\\\nonumber
  &-& \hat{D}^{(1)}_{n,\tau\tau'}\,\tilde{C}^{(0)}_{n-1,\tau'\sigma'}\,\hat{D}^{(0)*}_{n,\sigma\sigma'}
  - \hat{D}^{(0)}_{n,\tau\tau'}\,\tilde{C}^{(0)}_{n-1,\tau'\sigma'}\,\hat{D}^{(1)*}_{n,\sigma\sigma'} \ , \\\nonumber
  \frac{\partial}{\partial t} \tilde{C}^{(2)}_{n,\tau\sigma} &=&
  \left(E^{(0)}_{\tau}+E^{(0)}_{\sigma}\right)\tilde{C}^{(2)}_{n,\tau\sigma}
  + \left(E^{(2)}_{\tau}+E^{(2)}_{\sigma}\right)\tilde{C}^{(0)}_{n,\tau\sigma}
  - \sum_{i+j+l=2} \hat{D}^{(i)}_{n,\tau\tau'}\,\tilde{C}^{(j)}_{n-1,\tau'\sigma'}\,\hat{D}^{(l)*}_{n,\sigma\sigma'} \ ,
\end{eqnarray}
where the terms involving $E^{(1)}$ are absent since
$E^{(1)}_{\sigma}=0$. The corrected eigenvalues therefore enter for
the first time at second order, and, by Appendix~\ref{app:oddparity},
only at even orders, whereas the corrections to the emission matrix
elements already contribute at first order. The $1/N$ corrections to
the cross section are then obtained directly from the diagonal
elements $\tilde{C}^{(k)}_{n,\sigma\sigma}$, without any reference to
the scalar product matrix.

The tower of evolution equations \eqref{eq:Ctower} has to be
supplemented with an initial condition at $t=0$. The density matrix at
$t=0$ is typically provided in the colour flow basis, for instance by
a hard-process event generator, in the form of the matrix elements
$\tilde{A}_{n,\tau\sigma}(0)$. In general these carry their own
expansion in $1/N$. Since both the evolution equations and the trace
are linear, however, we can decompose the initial density matrix by
colour order, factor out the explicit powers of $1/N$, and evolve each
term separately as an initial condition in its own right. Without loss of generality we may therefore assume that the
initial density matrix has no subleading colour corrections,
\begin{equation}
  \tilde{A}_{n,\tau\sigma}(0) = \tilde{A}^{(0)}_{n,\tau\sigma}(0) \ .
\end{equation}
The initial condition for the perturbed-basis evolution then follows
from the change of basis introduced above,
$\tilde{C}_{n,\tau\sigma}(0) = \hat{R}_{\tau\tau'}\,
\tilde{A}_{n,\tau'\sigma'}(0)\, \hat{R}^*_{\sigma\sigma'}$. Since the
transfer matrix is itself a series in $1/N$, with
$\hat{R}^{(0)}_{\tau\sigma} = \delta_{\tau\sigma}$, the orders
nevertheless mix, and we find
\begin{equation}
  \label{eq:Cinitial}
  \tilde{C}^{(k)}_{n,\tau\sigma}(0) = \sum_{i+l=k}
  \hat{R}^{(i)}_{\tau\tau'}\, \tilde{A}^{(0)}_{n,\tau'\sigma'}(0)\, \hat{R}^{(l)*}_{\sigma\sigma'} \ .
\end{equation}
Explicitly, through second order,
\begin{eqnarray}
  \tilde{C}^{(0)}_{n,\tau\sigma}(0) &=& \tilde{A}^{(0)}_{n,\tau\sigma}(0) \ , \\\nonumber
  \tilde{C}^{(1)}_{n,\tau\sigma}(0) &=&
  \hat{R}^{(1)}_{\tau\tau'}\,\tilde{A}^{(0)}_{n,\tau'\sigma}(0)
  + \tilde{A}^{(0)}_{n,\tau\sigma'}(0)\, \hat{R}^{(1)*}_{\sigma\sigma'} \ , \\\nonumber
  \tilde{C}^{(2)}_{n,\tau\sigma}(0) &=&
  \hat{R}^{(2)}_{\tau\tau'}\,\tilde{A}^{(0)}_{n,\tau'\sigma}(0)
  + \tilde{A}^{(0)}_{n,\tau\sigma'}(0)\, \hat{R}^{(2)*}_{\sigma\sigma'}
  + \hat{R}^{(1)}_{\tau\tau'}\,\tilde{A}^{(0)}_{n,\tau'\sigma'}(0)\, \hat{R}^{(1)*}_{\sigma\sigma'} \ .
\end{eqnarray}
At leading colour the initial condition is therefore simply carried
over from the colour flow basis, and the subleading initial conditions
are generated entirely by the rotation into the perturbed basis.

\subsection{Perturbation theory through second order in $1/N$}
\label{sec:ptorders}

In this subsection we collect the explicit results of RS
perturbation theory through second order in $1/N$: the corrected eigenvalues $E_{\sigma}$ and the perturbed
states, whose coefficient matrix we denote by $R$; the transfer
matrix of Section~\ref{sec:pertbasis} is its inverse, $\hat{R} =
R^{-1}$. The formulas in this section are simpler when written as
sums over colour lines rather than over legs. In
Section~\ref{sec:recap}, Latin indices labelled legs, and the colour
and anticolour lines were referred to through the legs carrying them,
$c_a$ and $\bar c_a$. In this section we instead label the colour
lines directly by Latin indices $i,j,\dots$, and denote by
$\overline{\sigma(i)}$ the anticolour line which the flow $\sigma$
connects to the colour line $i$. We choose the labels such that the
two lines of a gluon carry the same index, so that a gluon is a
$U(1)$ gluon in the flow $\sigma$ if $\sigma(i)=i$. Legs are labelled
by $a,b,\dots$, and we denote by $\ell(i)$ and $\ell(\bar\imath)$ the
legs carrying the colour line $i$ and the anticolour line
$\bar\imath$, respectively, i.e.\ $\ell(c_a)=\ell(\bar c_a)=a$.
Kinematic functions depend
on legs only through their directions, and when we write them with
colour or anticolour lines as arguments we mean the legs carrying
them, e.g.\
\begin{equation}
  V_{i\overline{\sigma(j)}} \equiv V_{\ell(i)\,\ell(\overline{\sigma(j)})} \ ,
  \qquad n_i \equiv n_{\ell(i)} \ .
\end{equation}

In the following, we regularise the integrated dipole function
$V_{ab}$ between two legs $a$ and $b$ by a collinear regulator
$\lambda_c$. The detailed regularisation scheme will not matter in
this paper: explicit choices, such as a rapidity cut-off in the
dipole rest frame or the exclusion of collinear cones around the
emitting legs, can be found in
Refs.~\cite{AngelesMartinez:2018cfz,Balsiger:2018ezi}, and
regularisations suited to the structure of the subleading-colour
contributions are discussed in
Ref.~\cite{Forshaw:2021mtj}. Here we only require that $V_{ab}$ vanishes if $a$ and $b$ are the same
leg, $V_{aa}=0$, so that in particular $V_{i\overline{\sigma(i)}}=0$
whenever $\ell(\overline{\sigma(i)})=\ell(i)$, i.e.\ for a $U(1)$
gluon, and that its
singular behaviour in the small-cut limit is given by
\begin{equation}
  \label{eq:Vsmallcut}
  V_{ab} = \log\frac{n_a\cdot n_b}{\lambda_c^2} + \dots \ ,
\end{equation}
where $n_a$ is the light-like direction of leg $a$, normalised to
unit energy, and the dots denote terms which vanish for
$\lambda_c \to 0$.
In terms of these, the diagonal part of the anomalous dimension and the
single-swap matrix elements of $\Sigma$ are \cite{Platzer:2013fha}
\begin{equation}
  \label{eq:gammaSigmaV}
  \gamma_{\sigma} = -2\sum_{i} V_{i\overline{\sigma(i)}}\qquad
  \Sigma_{(\sigma\chi_{ij})\sigma} =
  2\left(V_{ij}+V_{\overline{\sigma(i)}\,\overline{\sigma(j)}}
  -V_{i\overline{\sigma(j)}}-V_{j\overline{\sigma(i)}}\right) \ ,
\end{equation}
where $\chi_{ij}$ denotes the transposition of $i$ and $j$, and all
other matrix elements of $\Sigma$ vanish. These matrix elements are
the virtual counterparts of the real-emission ring and string
combinations of Ref.~\cite{Forshaw:2021mtj}, which are used in
\texttt{CVolver}'s sampling of the subleading-$N$ evolution.
The matrix elements of $\Sigma$ simplify when two of the four ends
involved in a swap are carried by coincident legs. If the anticolour
end $\overline{\sigma(j)}$ sits on a leg collinear to the one
carrying $j$, then $V_{ij}\to V_{i\overline{\sigma(j)}}$ and
$V_{\overline{\sigma(i)}\,\overline{\sigma(j)}}\to
V_{j\overline{\sigma(i)}}$, and $\Sigma_{(\sigma\chi_{ij})\sigma}$
vanishes; it vanishes identically if both ends belong to the same
gluon. If instead $\overline{\sigma(j)}$ and $i$ are carried by the same
gluon, then $V_{i\overline{\sigma(j)}}=0$, and the four-term `ring'
combination \cite{Forshaw:2021mtj} reduces to a three-term `string',
\begin{equation}
  \Sigma_{(\sigma\chi_{ij})\sigma} =
  2\left(V_{ij}+V_{i\overline{\sigma(i)}}-V_{j\overline{\sigma(i)}}\right) \ .
\end{equation}
The first case corresponds to collapsing a colour-connected dipole
into a collinear configuration, or to a gluon whose colour line is
connected to its own anticolour line, as required by the trace
condition of $SU(N)$. The second case corresponds to a gluon which is
colour connected to two other legs. These \emph{coincidence limits}
play an important role for the behaviour of the perturbative
expansion in $\Sigma$, which we analyse in the following.

The RS expansion then yields the perturbed states through
second order,
\begin{eqnarray}
  \label{eq:estates2}
  \ket{e_{n,\sigma}} &=& \Biggl[
    \left(1-\frac{1}{2N^2}\sum_{(ij)}\left(2R_{\sigma;ij}+R_{\sigma;ij}^2\right)\right)\ket{\sigma_n}
    + \frac{1}{N}\sum_{(ij)} R_{\sigma;ij}\, \ket{(\sigma\chi_{ij})_n}
    \\\nonumber
    &+& \frac{1}{N^2}\Biggl(\ \sum_{(ij)(kl)}
    R_{\sigma;ij}R_{\sigma;kl}\, \ket{(\sigma\chi_{ij}\chi_{kl})_n}
    + \sum_{(ijk)} R_{\sigma;ijk}\,
    \ket{(\sigma\chi_{ijk})_n}\Biggr)\Biggr] + {\cal O}\left(\frac{1}{N^3}\right) \ ,
\end{eqnarray}
where the sums run over the cycle structures $(ij)$, $(ij)(kl)$ and
$(ijk)$, with $\chi_{ij}$ the transposition of $i$ and $j$ and
$\chi_{ijk}$ the three-cycle $i\to j\to k\to i$. All indices within a
cycle structure are distinct colour ends, and each sum runs over the
distinct cycle structures, so that every colour flow appears exactly
once. In particular, $(ij)(kl)$ and $(kl)(ij)$ count only once,
whereas $(ijk)$ and $(ikj)$ are different three-cycles. The diagonal
coefficient is fixed by our gauge choice for the perturbed states: we demand exact unit normalisation
with respect to the full scalar product, $N^{-n}\braket{e_{n,\sigma}|e_{n,\sigma}} = 1$ order by order in $1/N$, where
the norm is taken with the complete $1/N$-dependent metric
$\tilde{S}_n$ rather than its leading-order unit matrix, together
with the phase
convention that the overlap with the underlying colour flow state,
$\braket{\sigma_n|e_{n,\sigma}}$, is real, which in particular
removes any first-order diagonal piece. The two contributions to the
diagonal coefficient in Eq.~\eqref{eq:estates2} reflect exactly these
two conditions: $-\frac{1}{2}\sum R^2_{\sigma;ij}$ is the familiar
normalisation term of quantum-mechanical perturbation theory in an
orthonormal basis, while $-\sum R_{\sigma;ij}$ is the metric
cross-term generated by the ${\cal O}(1/N)$ off-diagonal entries of
the scalar product matrix acting on the first-order admixtures. The
gauge choice only affects the diagonal, since the off-diagonal
coefficients and the eigenvalues are unchanged under rescalings of the
perturbed states. It is not optional, however: the trace formula
\eqref{eq:traceC}, and with it the entire $\tilde{C}$ evolution,
presumes $N^{-n}\braket{e_{n,\sigma}|e_{n,\tau}} = \delta_{\tau\sigma}$
and hence precisely this orthonormal gauge. In matrix form, Eq.~\eqref{eq:estates2} defines the
coefficient matrix $R$ via $\ket{e_{n,\sigma}} =
\sum_\tau R_{\tau\sigma}\,\ket{\tau_n}$, i.e.\
$R^{(1)}_{(\sigma\chi_{ij})\sigma} = R_{\sigma;ij}$ and so on. The
first-order coefficient is
\begin{equation}
  \label{eq:R1ratio}
  R_{\sigma;ij} = \frac{\Sigma_{(\sigma\chi_{ij})\sigma}}{\gamma_{\sigma}-\gamma_{\sigma\chi_{ij}}}
  = -\frac{V_{ij}+V_{\overline{\sigma(i)}\,\overline{\sigma(j)}}
    -V_{i\overline{\sigma(j)}}-V_{j\overline{\sigma(i)}}}%
  {V_{i\overline{\sigma(i)}}+V_{j\overline{\sigma(j)}}
    -V_{i\overline{\sigma(j)}}-V_{j\overline{\sigma(i)}}} \ ,
\end{equation}
and the three-cycle coefficient reads
\begin{equation}
  \label{eq:R3cycle}
  R_{\sigma;ijk} = -R_{\sigma;ik}\,
  \frac{V_{ij}+V_{\overline{\sigma(j)}\,\overline{\sigma(k)}}
    -V_{i\overline{\sigma(j)}}-V_{j\overline{\sigma(k)}}}%
  {V_{i\overline{\sigma(i)}}+V_{j\overline{\sigma(j)}}+V_{k\overline{\sigma(k)}}
    -V_{i\overline{\sigma(j)}}-V_{j\overline{\sigma(k)}}-V_{k\overline{\sigma(i)}}}
  \ +\ (\text{cyclic in } i,j,k) \ ,
\end{equation}
in which the three cyclic terms correspond to the three intermediate
single-swap flows connecting $\sigma$ and $\sigma\chi_{ijk}$. The
corrected eigenvalues are
\begin{equation}
  \label{eq:E2explicit}
  E^{(0)}_{\sigma} = \gamma_{\sigma}\qquad
  E^{(2)}_{\sigma} = \rho
  + 2\sum_{(ij)} R_{\sigma;ij}
  \left(V_{ij}+V_{\overline{\sigma(i)}\,\overline{\sigma(j)}}
  -V_{i\overline{\sigma(i)}}-V_{j\overline{\sigma(j)}}\right) \ ,
\end{equation}
with all odd orders vanishing for non-degenerate leading-order
energies by the parity argument of Appendix~\ref{app:oddparity}. We have verified
Eqs.~\eqref{eq:estates2}--\eqref{eq:E2explicit} numerically against
the exact eigensystem of $\gamma + \Sigma/N$ for a
$q\bar{q}$-plus-three-gluons system with generic directions, apart from the three-cycle coefficients linking the kinematically protected degenerate flows discussed below, for which the modified treatment described there applies. Inverting
Eq.~\eqref{eq:estates2} finally gives the entries of the transfer
matrix $\hat{R} = R^{-1}$ of Section~\ref{sec:pertbasis},
\begin{eqnarray}
  \label{eq:Rentries}
  \hat{R}^{(1)}_{(\sigma\chi_{ij})\sigma} &=& -R_{\sigma;ij}\qquad
  \hat{R}^{(2)}_{\sigma\sigma} = -\frac{1}{2}\sum_{(ij)}R_{\sigma;ij}^2\qquad
  \hat{R}^{(2)}_{(\sigma\chi_{ij}\chi_{kl})\sigma} = R_{\sigma;ij}R_{\sigma;kl}\\\nonumber
  \hat{R}^{(2)}_{(\sigma\chi_{ijk})\sigma} &=& -R_{\sigma;ijk}
  + \left[R_{\sigma\chi_{ij};jk}R_{\sigma;ij}\right]_{\rm cyc} \ ,
\end{eqnarray}
where $[\ \cdot\ ]_{\rm cyc}$ sums the three cyclic permutations of
$i,j,k$.  We do not give the higher-order coefficients of $R$ and $E$, which
quickly become lengthy without adding to the discussion; they are,
however, easily generated algorithmically.

\paragraph{Dependence on the collinear regulator.}
The matrix elements of the basis change are collinearly finite, in
the sense that every numerator in
Eqs.~\eqref{eq:R1ratio}--\eqref{eq:E2explicit} is a $\Sigma$-type
combination of dipoles, and every denominator a difference of
$\gamma$'s; both contain equally many dipoles with positive and
negative sign, so by Eq.~\eqref{eq:Vsmallcut} the regulator drops out
in the small-cut limit and only ratios of angular invariants
remain. For the first-order coefficient,
\begin{equation}
  \label{eq:R1crossratio}
  R_{\sigma;ij} \ \stackrel{\lambda_c\to 0}{\longrightarrow}\
  -\frac{\log \rho_{ij\,\overline{\sigma(j)}\,\overline{\sigma(i)}}}%
  {\log \rho_{i\overline{\sigma(i)}\,\overline{\sigma(j)}j}}\qquad
  \rho_{abcd} = \frac{(n_a\cdot n_b)(n_c\cdot n_d)}{(n_a\cdot n_c)(n_b\cdot n_d)} \ ,
\end{equation}
where $\rho_{abcd}$ are conformal cross ratios of the leg
directions. The same happens at second order: the three-cycle
coefficient of Eq.~\eqref{eq:R3cycle} becomes
\begin{equation}
  \label{eq:R3crossratio}
  R_{\sigma;ijk} \ \stackrel{\lambda_c\to 0}{\longrightarrow}\
  -R_{\sigma;ik}\,
  \frac{\log \rho_{ij\,\overline{\sigma(j)}\,\overline{\sigma(k)}}}%
  {\log\left(\rho_{i\overline{\sigma(i)}\,\overline{\sigma(j)}j}\;
    \rho_{j\overline{\sigma(i)}\,\overline{\sigma(k)}k}\right)}
  \ +\ (\text{cyclic in } i,j,k) \ ,
\end{equation}
where the six-dipole energy denominator factorises into a product of
two four-point cross ratios (the splitting is not unique; any route
through an intermediate line works), and the eigenvalue correction of
Eq.~\eqref{eq:E2explicit} becomes
\begin{equation}
  \label{eq:E2crossratio}
  E^{(2)}_{\sigma} - \rho \ \stackrel{\lambda_c\to 0}{\longrightarrow}\
  2\sum_{(ij)} R_{\sigma;ij}\, \log \rho_{ij\,\overline{\sigma(i)}\,\overline{\sigma(j)}} \ ,
\end{equation}
while $\rho$ itself retains its regulator dependence. Its collinear
logarithms, whose coefficient is proportional to the number of
external quarks and antiquarks, cancel against real emissions, not
within the virtual eigenvalues.

\paragraph{Degenerate unperturbed energies.}
The denominators of Eqs.~\eqref{eq:R1ratio} and \eqref{eq:E2explicit}
are differences of unperturbed energies, so the perturbative
coefficients develop poles whenever two colour flows become
degenerate at leading order. In the small-cut limit the degeneracy
condition is again a statement about cross ratios. For two flows one
transposition apart,
\begin{equation}
  \label{eq:gapcrossratio}
  \gamma_{\sigma} - \gamma_{\sigma\chi_{ij}}
  \ \stackrel{\lambda_c\to 0}{\longrightarrow}\
  -2 \log \rho_{i\overline{\sigma(i)}\,\overline{\sigma(j)}j} \ ,
\end{equation}
so $\sigma$ and $\sigma\chi_{ij}$ are degenerate exactly at
$\rho_{i\overline{\sigma(i)}\,\overline{\sigma(j)}j} = 1$; for flows
further apart the energy difference is a sum of such logarithms along
any route of transpositions connecting them, and degeneracy requires
the corresponding product of cross ratios to equal one. The cross
ratio has a simple geometric meaning. In any frame in which the legs
carrying the lines $i$ and $j$ are back to back, the rapidity of a
leg $c$ along their common axis is, up to a common constant, $y_c =
\frac{1}{2}\log\left[(n_j \cdot n_c)/(n_i \cdot n_c)\right]$, and
\begin{equation}
  \label{eq:crossratiorapidity}
  \log \rho_{i\overline{\sigma(i)}\,\overline{\sigma(j)}j}
  = 2\left( y_{\overline{\sigma(j)}} - y_{\overline{\sigma(i)}} \right) :
\end{equation}
the cross ratio measures the rapidity difference of the two
anticolour partners relative to the axis of the two colour lines. The
flows $\sigma$ and $\sigma\chi_{ij}$ are degenerate exactly when the
legs carrying $\overline{\sigma(i)}$ and $\overline{\sigma(j)}$ sit
at equal rapidity with respect to this axis. For generic kinematics
this is a codimension-one condition, so exact degeneracies of this type are not
encountered in a Monte Carlo code, unless the starting configuration
is chosen to be exactly degenerate. Near-degeneracies, however, do
occur, and we return to their consequences in
Section~\ref{sec:resumproblems}.

A second type of degeneracy is kinematically protected: it holds for
arbitrary leg directions. The simplest example is the three-gluon
system $ggg$, in which the flows $\ket{231}$ and $\ket{312}$ have the
same leading-colour energy,
\begin{equation}
  \label{eq:gggdegenerate}
\gamma_{231} = \gamma_{312} = -2\left(V_{12}+V_{13}+V_{23}\right) \ .
\end{equation}
In cycle notation these flows are the three-cycles $(123)$ and
$(132)$, which differ only in the direction in which the cycle is
traversed. Since $\gamma_\sigma$ of Eq.~\eqref{eq:gammaSigmaV} only
records which legs are joined by a colour line, reversing any cycle
of $\sigma$ which consists of gluons only and has length three or
more leaves the leading-colour energy unchanged. A flow with $c$ such
cycles thus belongs to a group of $2^c$ degenerate flows.

For $ggg$ this degeneracy has no practical consequences. The flows
$\ket{231}$ and $\ket{312}$ are two transpositions apart, and every
flow one transposition away from either of them contains a $U(1)$
gluon. As we show below, no transition leads out of such a
configuration, so the two flows never mix. In larger systems, such as
$q\bar q ggg$, protected degenerate flows do mix, and one might expect
that degenerate perturbation theory is needed, with considerably more
involved bookkeeping in a shower. This is not the case in
practice. For generic kinematics, the degeneracy is lifted at order
$1/N^2$, before the degenerate flows couple. For $q\bar q ggg$, for
instance, the energies split through two insertions of $\Sigma$, while a
coupling between the two flows requires four, via non-degenerate
intermediate flows. The colour flows are then the correct zeroth-order
states even in degenerate perturbation theory, and the non-degenerate
formulas apply with one modification: an energy denominator which
vanishes, together with its numerator, has to be replaced by the
difference of the second-order energies, $E^{(2)}/N^2$. The numerator
then has to be computed two orders higher in $1/N$ than usual. For
$q\bar q ggg$, the degenerate flows therefore mix at order $1/N^2$, with
a leading coefficient given by the ratio of their fourth-order coupling
and second-order energy splitting.

\paragraph{$U(1)$ gluons behave trivially.}
A gluon whose colour and anticolour lines are connected to each other,
$\sigma(i)=i$, forms a colour singlet within the flow, a $U(1)$
gluon. At first order the perturbation theory treats such
configurations trivially, in both directions. First, no transition
\emph{out of} a $U(1)$ configuration occurs: if $\sigma(i)=i$ for a
gluon $i$, then, since the two lines of the gluon share one direction,
the numerator of $R_{\sigma;ij}$ in Eq.~\eqref{eq:R1ratio} vanishes
identically for every $j$, so a perturbed state built on a flow with a
$U(1)$ gluon mixes only with flows carrying the same $U(1)$
gluon. Second, transitions \emph{into} a $U(1)$ configuration are
maximally simple: for a gluon $i$ inside a non-trivial cycle of
$\sigma$, the single swap $\chi_{ij}$ with $j=\sigma^{-1}(i)$ produces
a $U(1)$ gluon at $i$, and its coefficient is exactly
\begin{equation}
  \label{eq:RU1}
  R_{\sigma;i\sigma^{-1}(i)} = -1 \ ,
\end{equation}
since numerator and denominator in Eq.~\eqref{eq:R1ratio} then
coincide term by term.

This first-order pattern has an all-orders origin. For every colour
end $i$ carried by a gluon, consider the projector
${\mathbf P}_{\ell(i)}$ of
Eq.~\eqref{eq:U1projector} onto the physical colour space of the
gluon $\ell(i)$.
Each of them commutes with the full anomalous dimension at finite $N$,
\begin{equation}
  \label{eq:GammaPcommute}
  \left[\tilde{\mathbf \Gamma}_n\,,\,{\mathbf P}_{\ell(i)}\right] = 0 \ ,
\end{equation}
as a consequence of Eq.~\eqref{eq:TPcommute}, since
$\tilde{\mathbf \Gamma}_n$ is built from the colour correlators
${\mathbf T}_a\cdot{\mathbf T}_b$, Eq.~\eqref{eq:GammaDcharges}. In the
generic non-degenerate case, this implies that the perturbed states to
all orders satisfy
\begin{equation}
  {\mathbf P}_{\ell(i)}\, \ket{e_{n,\sigma}} = \begin{cases}
    0 & \sigma(i)=i \ ,\\[2pt]
    \ket{e_{n,\sigma}} & \text{else} \ .
  \end{cases}
\end{equation}
Expanding this equation in $1/N$ yields consistency conditions on the
matrix $R$ at every order, the first-order manifestation of which are
precisely the vanishing of $R_{\sigma;ij}$ for $\sigma(i)=i$ and Eq.~\eqref{eq:RU1}.

\subsection{The real-emission operator in the perturbed basis}
\label{sec:pertD}

We now turn to the real-emission matrix elements. With $g$ and the
embedding $\tilde\sigma$ as in Section~\ref{sec:recap}, we write
$\tilde\sigma_i = \tilde\sigma\,\chi_{gi}$ for the flow in which the
emitted gluon is inserted into the colour line $i$, splitting the
dipole $(i,\overline{\sigma(i)})$. In terms of the eikonal currents
$J^\mu_a$ of Eq.~\eqref{eq:GammaDcharges}, evaluated on colour and
anticolour lines as described in Section~\ref{sec:ptorders}, we define
the dipole current
\begin{equation}
  {\cal E}^\mu_{\sigma;i} = J^\mu_i - J^\mu_{\overline{\sigma(i)}} \ .
\end{equation}
The action of the emission operator on the colour flow basis then reads
\begin{equation}
  \label{eq:Dflow}
  \tilde{\mathbf D}^\mu_{n+1}\, \ket{\sigma_n}
  = \sqrt{2} \sum_{i} {\cal E}^\mu_{\sigma;i}
  \left( \ket{(\tilde\sigma_i)_{n+1}} - \frac{1}{N}\, \ket{\tilde\sigma_{n+1}} \right) \ .
\end{equation}
The first term is the colour-line insertion, i.e.\ the leading part
$T^\mu$ of Section~\ref{sec:Nstructure}, and the $1/N$-suppressed
second term is the singlet emission $Q^\mu$, which populates the
trivial embedding. By Eq.~\eqref{eq:TiProjected}, the two combine into
$\tilde{\mathbf D}^\mu_{n+1}\ket{\sigma_n} = \sqrt{2}\sum_i{\cal
  E}^\mu_{\sigma;i}\,{\mathbf P}_g\ket{(\tilde\sigma_i)_{n+1}}$, such
that
\begin{equation}
  \label{eq:DPgQ}
  {\mathbf P}_g\, \tilde{\mathbf D}^\mu_{n+1} = \tilde{\mathbf D}^\mu_{n+1} \ ,
\end{equation}
i.e.\ the emitted gluon is never produced as a $U(1)$ gluon. For the
gluons already present, Eq.~\eqref{eq:TPcommute} implies
\begin{equation}
  \label{eq:Dintertwine}
  {\mathbf P}_{\ell(j)}\, \tilde{\mathbf D}^\mu_{n+1} = \tilde{\mathbf D}^\mu_{n+1}\, {\mathbf P}_{\ell(j)} \ ,
\end{equation}
where ${\mathbf P}_{\ell(j)}$ acts on the space with $n+1$ lines on
the left-hand side and on the space with $n$ lines on the right-hand
side. In particular, a $U(1)$ gluon does not radiate: if $\sigma(j)=j$,
both of its lines sit on the same leg, and ${\cal E}^\mu_{\sigma;j} =
J^\mu_j - J^\mu_{\bar\jmath} = 0$. Together with
Eq.~\eqref{eq:GammaPcommute}, this shows that the complete evolution,
virtual and real, neither creates nor destroys $U(1)$ gluons at finite
$N$. It therefore suffices to project the hard density matrix once at
$t=0$, after which all flows containing $U(1)$ gluons can be
discarded.

In the perturbed basis the emission matrix elements $\hat{D}_{n+1}$
of Eq.~\eqref{eq:Dhatdef} follow from the transfer matrices of the two
multiplicities,
\begin{equation}
  \hat{D}^\mu_{n+1} = \hat{R}_{n+1}\, \tilde{D}^\mu_{n+1}\, R_{n} \qquad
  \hat{D}^{\mu(k)}_{n+1} = \sum_{i+j+l=k} \hat{R}^{(i)}_{n+1}\, \tilde{D}^{\mu(j)}_{n+1}\, R^{(l)}_{n} \ ,
\end{equation}
with $\tilde{D}^{\mu(0)} = T^\mu$, $\tilde{D}^{\mu(1)} = Q^\mu$ and
$\tilde{D}^{\mu(j\geq 2)} = 0$. Carrying out the expansion through
second order, and verifying all formulas numerically against the
exact eigensystems at both multiplicities, we find the compact
decomposition
\begin{equation}
  \label{eq:Dpertdecomp}
  \tilde{\mathbf D}^\mu_{n+1}\, \ket{e_{n,\sigma}}
  = \sum_{i} D^\mu_{\sigma;i}\, \ket{e_{n+1,\tilde\sigma_i}}
  + \sumprime_{i,j} D^\mu_{\sigma;ij}\, \ket{e_{n+1,\tilde\sigma_{ij}}}
  + \sumprime_{i,j,k} D^\mu_{\sigma;ijk}\, \ket{e_{n+1,\tilde\sigma_{ijk}}}
  + {\cal O}\left(\frac{1}{N^3}\right) \ ,
\end{equation}
where the primed sums run over distinct indices,
$\tilde\sigma_{ij} = \tilde\sigma\chi_{gij}$ and $\tilde\sigma_{ijk} =
\tilde\sigma\chi_{gijk}$ with the cycles $\chi_{gij}: g\to i\to j\to
g$ etc., and
\begin{eqnarray}
  \label{eq:Dpertcoeffs}
  D^\mu_{\sigma;i} &=& \sqrt{2}\,{\cal E}^\mu_{\sigma;i} + \frac{1}{N^2}\, D^{\mu(2)}_{\sigma;i} \ , \\\nonumber
  D^\mu_{\sigma;ij} &=& \frac{\sqrt{2}}{N} \left[
    - {\cal E}^\mu_{\sigma;i}\, R_{\tilde\sigma_i;ij}
    + {\cal E}^\mu_{\sigma;j} \left( R_{\sigma;ij} - R_{\tilde\sigma_j;ig} \right)
    + \left( J^\mu_{\overline{\sigma(j)}} - J^\mu_{\overline{\sigma(i)}} \right) R_{\sigma;ij}
  \right] \ , \\\nonumber
  D^\mu_{\sigma;ijk} &=& \frac{1}{N^2}\, D^{\mu(2)}_{\sigma;ijk} \ ,
\end{eqnarray}
with the second-order coefficients $D^{\mu(2)}_{\sigma;i}$ and
$D^{\mu(2)}_{\sigma;ijk}$ collected in
Appendix~\ref{app:oneovernsquared}. Two features of
Eqs.~\eqref{eq:Dpertdecomp} and \eqref{eq:Dpertcoeffs} are worth
noting. Through ${\cal O}(1/N^2)$, only cycles through $g$ appear:
flows such as $\tilde\sigma\chi_{gi}\chi_{jk}$ are absent, although
they differ from the leading-order flow $\tilde\sigma_i$ by only one
transposition. The reason is that a reconnection of two lines $j$ and
$k$ which are not involved in the emission has the same coefficient
before and after the emission,
$R_{\sigma;jk}=R_{\tilde\sigma_i;jk}$, and cancels between $R_n$ and
$\hat{R}_{n+1}$.
Moreover, as for the eigenvalues, the coefficients $D^\mu_{\sigma;i}$
receive no first-order correction, so that at next-to-leading colour
the basis rotation affects the real emission only through the
single-swap coefficients $D^\mu_{\sigma;ij}$.

\subsection{An algorithmic organisation of the perturbation theory result}
\label{sec:showerreorg}

The perturbation theory developed in the previous subsections can be
read as a reorganisation of the colour flow evolution of
Section~\ref{sec:Nstructure}: solving the tower of evolution equations
\eqref{eq:Ctower} with the initial condition \eqref{eq:Cinitial} and
the emission matrix elements of Section~\ref{sec:pertD} produces,
order by order in $1/N$, exactly the same expansion of the
cross section as evolving the density matrix in the colour flow basis
with the \texttt{CVolver} paradigm
\cite{Platzer:2013fha,DeAngelis:2020rvq}. The two schemes differ in how
the contributions are organised into evolution kernels, not in what
they sum. We make no attempt here to judge which organisation is preferable in
practice; rather, we highlight the structural features which the
perturbed basis brings to a shower-style implementation.

First, the Sudakov part of the evolution is diagonal. Between
emissions, Eq.~\eqref{eq:Cevolution} does not couple different colour
flow pairs at all, and each matrix element is simply multiplied by an
exponential,
\begin{eqnarray}
  \label{eq:diagonalSudakov}
  \tilde{C}_{n,\tau\sigma}(t) &=&
  e^{\left(E_{\tau}+E_{\sigma}\right)(t-t')}\,
  \tilde{C}_{n,\tau\sigma}(t')
  \qquad \text{(no emission between $t'$ and $t$)}\\\nonumber
  &=& e^{\left(E^{(0)}_{\tau}+E^{(0)}_{\sigma}\right)(t-t')}
  \left[ 1 + \frac{t-t'}{N^2}\left(E^{(2)}_{\tau}+E^{(2)}_{\sigma}\right)
    + {\cal O}\left(\frac{1}{N^4}\right)\right]
  \tilde{C}_{n,\tau\sigma}(t') \ ,
\end{eqnarray}
so that the entire virtual colour reshuffling due to $\Sigma$ has
been absorbed into the eigenvalues and the transfer matrices. This
resembles the Sudakov factors of the Dyson expansion underlying
\texttt{CVolver}, except that no off-diagonal virtual transitions
remain. The second line
makes explicit that in the strict $1/N$ expansion the corrected
energies are \emph{expanded} rather than exponentiated: only the
leading-colour Sudakov factor is kept as an exponential, while the
energy corrections enter as time-weighted insertions on top of
it. Second, $U(1)$ gluons decouple naturally: after a single
projection of the hard density matrix at $t=0$, flows containing
self-connected gluons never appear again, neither through the virtual
evolution nor through the emissions (Sections~\ref{sec:ptorders} and
\ref{sec:pertD}). Third, the cross section is the plain diagonal sum
\eqref{eq:traceC}: as for $\tilde{B}_n$ in Section~\ref{sec:Nstructure}, only shower paths which \emph{end} in a diagonal
state of the density matrix contribute, and no scalar product matrix
has to be accounted for at the end of the evolution. Off-diagonal
states matter only as intermediate configurations, whenever a later
emission brings the pair back to the diagonal. Finally, as a
consequence of the first point, the entire problem of sampling new
colour flows is concentrated in a single place: the real-emission
step, through the matrix elements \eqref{eq:Dpertdecomp}, which at a
given order in $1/N$ open only the restricted set of target flows
discussed in Section~\ref{sec:pertD}.

We refrain from spelling out a complete algorithm, since it can be
read off directly from Eq.~\eqref{eq:Cevolution}: a shower path is a
sequence of diagonal Sudakov factors \eqref{eq:diagonalSudakov},
interleaved with emission vertices
$\hat{D}_{n+1,\tau'\tau}\,\hat{D}^*_{n+1,\sigma'\sigma}$, which are
the only places where the colour flow pair, the multiplicity and the
distribution of $1/N$ orders change, and terminated on the diagonal,
where the path contributes to the cross section
\eqref{eq:traceC}. The strict $1/N$ bookkeeping of
Eq.~\eqref{eq:Ctower} then simply distributes the available powers of
$1/N$ among the eigenvalue corrections $E^{(2)}_{\sigma}$, the
emission corrections $\hat{D}^{(k)}$ and the rotation of the initial
condition, Eq.~\eqref{eq:Cinitial}.
\subsection{Resumming $N$-towers}
\label{sec:resumtowers}

Given the simple diagonal form of the Sudakov evolution,
Eq.~\eqref{eq:diagonalSudakov}, it is tempting not to expand the
exponential but to keep the entire calculated energy correction in the
exponent, i.e.\ to evolve with $e^{(E_{\tau}+E_{\sigma})(t-t')}$
at the computed order in $1/N$.\footnote{Exponentiating the
  additional singularities contained in $\rho$ requires some
  adaptations also in the real emission pieces; the other
  perturbative corrections to the energies do not suffer from this
  problem. In the following we mostly concentrate on the Sudakov part
  of the evolution.} This is a different resummation from
the tower summations of Ref.~\cite{Platzer:2013fha}, on which the
\texttt{CVolver} approach \cite{DeAngelis:2020rvq} is based: there, as in the
strict expansion \eqref{eq:Ctower}, each tower collects all powers of
$t$ at a fixed order in $1/N$, and the expansion is truncated in the
number of subleading insertions. Exponentiating the corrected energies
instead picks up, from every order $(1/N^2)^k$, the maximally
$t$-enhanced contribution $\left(t\,E^{(2)}_{\sigma}/N^2\right)^k/k!$
and sums these contributions across all towers.

To understand why exponentiating the subleading colour corrections
to the energies could be useful, we study the strict expansion in
more detail, i.e.\ the Dyson series of $e^{t\tilde{\mathbf
    \Gamma}_n}$ in $1/N$ which underlies \texttt{CVolver}
\cite{Platzer:2013fha}. We will see in a moment that this expansion produces secular terms,
i.e.\ terms in which powers of $t$ multiply the leading
exponentials, $t^k e^{t\gamma_\sigma}$. The full all-order
solution contains no such terms; they are an artefact of the
expansion. At first order in the Dyson series, a single
$\Sigma$ insertion connects flows with different leading energies
and yields the off-diagonal entries
\begin{equation}
  \label{eq:firstorderdyson}
  \left[e^{t \tilde{\mathbf \Gamma}_n}\right]^{(1)}_{\tau\sigma} =
  \Sigma_{\tau\sigma}\,
  \frac{e^{t\gamma_{\tau}}-e^{t\gamma_{\sigma}}}{\gamma_{\tau}-\gamma_{\sigma}}
  = \Sigma_{\tau\sigma}\; t\!\int_0^1 \mathrm{d}u\,
  e^{t\left[(1-u)\gamma_{\sigma}+u\,\gamma_{\tau}\right]} \, ,
\end{equation}
while the first-order correction to the diagonal entries vanishes.
The fraction is the divided difference of the function
$e^{t\gamma}$ at the points $\gamma_\tau$ and $\gamma_\sigma$, which
stays finite for $\gamma_\tau\to\gamma_\sigma$ and is of the size of
the leading exponentials; no secular terms occur at this order, unless the two flows are
exactly degenerate, $\gamma_\tau = \gamma_\sigma$. For the moment we
assume that no exact degeneracies occur, and return to this point
below. At second order the
diagonal entries receive the contribution
\begin{eqnarray}
  \label{eq:firstsecular}
  \left[e^{t \tilde{\mathbf \Gamma}_n}\right]^{(2)}_{\sigma\sigma} &=&
  t\, e^{t\gamma_{\sigma}}\, E^{(2)}_{\sigma}
  \,-\, \sum_{\tau\neq\sigma} \Sigma_{\sigma\tau}\,\Sigma_{\tau\sigma}\,
  \frac{e^{t\gamma_{\sigma}}-e^{t\gamma_{\tau}}}{\left(\gamma_{\sigma}-\gamma_{\tau}\right)^2}
  \\\nonumber
  &=&
  t\, e^{t\gamma_{\sigma}}\, \rho
  \,+\, \sum_{\tau\neq\sigma} \Sigma_{\sigma\tau}\,\Sigma_{\tau\sigma}\;
  t^2\!\int_0^1 \mathrm{d}u\, \left(1-u\right)\,
  e^{t\left[(1-u)\gamma_{\sigma}+u\,\gamma_{\tau}\right]}
  \ ,
\end{eqnarray}
where the sum runs over the single-swap neighbours of $\sigma$, and
$E^{(2)}_{\sigma}$ is given in Eq.~\eqref{eq:E2explicit}. The integral representation in the second line makes it manifest
that there are no poles for degenerate leading energies, $\gamma_\tau=\gamma_\sigma$.
In the degenerate limit the matrix element becomes, to leading order,
\begin{equation}
  \label{eq:degenerateexpansion}
  \left[e^{t \tilde{\mathbf \Gamma}_n}\right]^{(2)}_{\sigma\sigma}
  \;\xrightarrow{\;\gamma_\tau\to\gamma_\sigma\;}\;
  e^{t\gamma_{\sigma}}\left[t\,\rho
  + \frac{t^2}{2}\sum_{\tau\neq\sigma}\Sigma_{\sigma\tau}\,\Sigma_{\tau\sigma}\right] \ ,
\end{equation}
so that exactly degenerate neighbours contribute a secular term
quadratic in $t$. The first term of Eq.~\eqref{eq:firstsecular}
is the secular one, linear in $t$; it is the term made explicit in the second line of
Eq.~\eqref{eq:diagonalSudakov}, and every further order in $1/N^2$
attaches another power of $t\, E^{(2)}_{\sigma}/N^2$ to it. The off-diagonal
second-order entries, as well as higher orders of the Dyson series, can be
found in Ref.~\cite{Platzer:2013fha}; the former are again divided
differences of the leading exponentials without secular terms.

The same structure governs the full shower trace. Solving the evolution
equation \eqref{eq:Atildeevolution} order by order in $1/N$, one finds
that the coefficients of Eq.~\eqref{eq:cnkdef} are exp-polynomials in
the shower time,
\begin{equation}
  \label{eq:cnkstructure}
  c_{n,k}(t) = \sum_{j} p_{j}(t)\, e^{\Omega_j\, t} \ ,
  \qquad
  \Omega_j = \gamma_{m,\tau} + \gamma_{m,\sigma} \ ,
  \qquad
  \deg p_j \le \left\lfloor k/2 \right\rfloor \ ,
\end{equation}
where $\gamma_{m,\sigma}$ are the leading-colour energies of
Eq.~\eqref{eq:gammaSigmaV} for a multiplicity $m\le n$ traversed by the
evolution. Each power of $t$ thus costs a factor $1/N^2$. The derivation
is given in Appendix~\ref{app:exppoly}. If we instead keep the corrected
energies in the exponent, as in the first line of
Eq.~\eqref{eq:diagonalSudakov}, the polynomials in $t$ disappear, and the
trace becomes a pure superposition of exponentials,
\begin{equation}
  \label{eq:cnkstructureRS}
  {\rm Tr}{\mathbf A}_n \ \longrightarrow\
  \sum_{j} r_{j}\, e^{\overline{\Omega}_j\, t} \ ,
  \qquad
  \overline{\Omega}_j = E_{m,\tau} + E_{m,\sigma} \ ,
\end{equation}
with constant coefficients $r_j$ and the \emph{corrected} pair sums in
the exponents.

Whether the secular terms in the Dyson expansion are harmful depends
on the counting of the evolution time. In the standard shower counting, the resummed logarithm
$L=\ln(\mu_h/\mu)$ is taken with either $\as N L$ or $\as L$ of order
one. Since the shower time counts one power of $\as N$ per logarithm,
$t \approx \as N L/(4\pi)$ at fixed coupling, this corresponds to $t$
of order one or of order $N$, respectively. In both cases the strict
expansion is formally accurate: for $t \sim 1$ each secular insertion
costs a factor $1/N^2$, and for $t \sim N$ it still costs a factor
$1/N$. The second case relies on the vanishing of the odd energy
corrections, which only holds in the non-degenerate case. If two flows
$\sigma$ and $\tau$ one transposition apart are exactly degenerate,
$\Sigma$ splits their energies already at first order, by
$\pm\sqrt{\Sigma_{\sigma\tau}\Sigma_{\tau\sigma}}/N$,
cf.\ Appendix~\ref{app:oddparity}. The Dyson expansion then contains
secular terms $(t/N)^k$, see Eq.~\eqref{eq:degenerateexpansion}, and
loses its formal accuracy already at
$t\sim N/\sqrt{|\Sigma_{\sigma\tau}\Sigma_{\tau\sigma}|}$. In the
following, we assume that no exact degeneracies occur.

The strict expansion then only loses its formal accuracy at
$t \sim N^2$, i.e.\ in a regime of extremely large logarithms in which
already $\as L$ counts as order $N$. Such logarithms are not relevant
for phenomenology. A hard scale of $1~\text{TeV}$ and a veto scale of
$2~\text{GeV}$, for instance, only amount to $t\approx0.2$ at $N=3$ (with one-loop running, $\alpha_s(M_Z)=0.118$ and $n_f=5$).
Since $t$ depends on the hard scale only double-logarithmically, $t
\propto \ln\ln(\mu_h/\Lambda_{\rm QCD})$ at one loop, a higher
collider energy hardly helps: even a hard scale of the order of the
Planck scale gives only $t\approx0.5$ for the same veto scale. The
regime $t\sim N^2$ could therefore only be reached for veto scales
close to the Landau pole, where perturbation theory does not apply.
The regime is nevertheless instructive on theoretical grounds.

Since the secular terms are powers of $t\,E^{(2)}_{\sigma}/N^2$, the
scale at which they become important is $t\sim
N^2/|E^{(2)}_{\sigma}|$ for some $\sigma$, where all secular terms $\left(t\, E^{(2)}_{\sigma}/N^2\right)^k$ of
this flow are of order one. A truncated Dyson series therefore loses its formal
accuracy, and its error relative to the full result grows with $t$.
Exponentiating the corrected energies removes precisely these secular
terms and accelerates the convergence towards the full exponential,
provided that we are within the radius of convergence of the
perturbative expansion, see e.g.\ Ref.~\cite{Kato:1995}.

\begin{figure}[tp]
  \centering
  \includegraphics[width=0.72\textwidth]{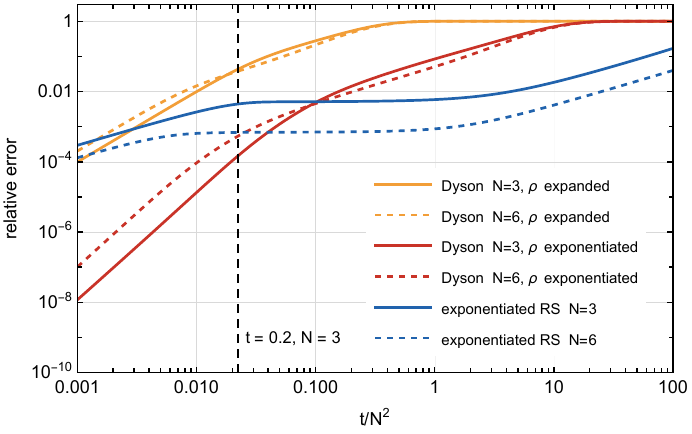}
  \caption{Relative deviation \eqref{eq:physdeviation}, projected on
    the physical colour space, of the two equal-order approximations from
    the exact evolution operator $U(t) = e^{t\tilde{\mathbf \Gamma}_n}$,
    for the $q\bar{q}$ plus two-gluon configuration \Kin{1},
    Eq.~\eqref{eq:figdirections}, with the dipole regularisation
    \eqref{eq:Vregfig} at $\lambda_c = 0.1$. Orange: the strict Dyson
    expansion through ${\cal O}(1/N^2)$ with $\rho$ expanded, which breaks down on the
    timescale $t\sim N^2/|E^{(2)}_{\rm slowest}|$, where the subscript refers to the slowest physical mode, i.e.\ the eigenmode of $\tilde{\mathbf \Gamma}_n$ on the physical colour space with the largest energy, here the one evolving from $\ket{132}$. Red: the same with $\rho$ exponentiated, which breaks down only on the timescale $t\sim N^2/|E^{(2)}_{\rm slowest}-\rho|$. Blue: the spectral approximation
    \eqref{eq:URSdef} with perturbed states and energies through
    ${\cal O}(1/N^2)$ and the corrected energies exponentiated, which
    retains its accuracy at large $t$. Both are shown for $N=3$ and
    $N=6$ against $t/N^2$, in which the Dyson curves for the two
    values of $N$ collapse at large $t$. The dashed vertical line marks $t=0.2$ at
    $N=3$, the upper end of the shower times probed by current
    measurements.}
  \label{fig:resumvsdyson}
\end{figure}

\begin{figure}[tp]
  \centering
  \includegraphics[width=0.72\textwidth]{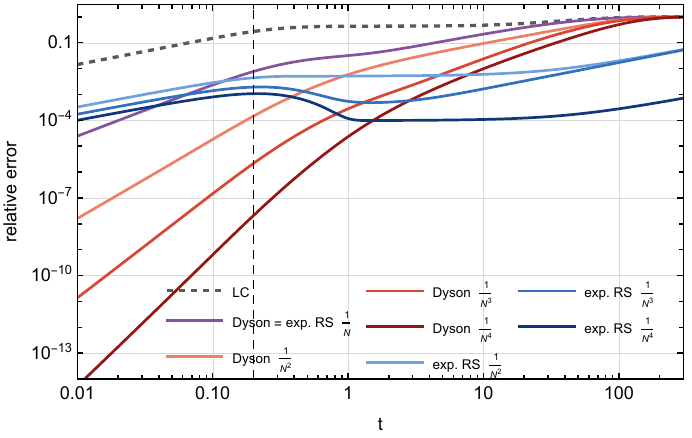}
  \caption{Order-by-order convergence of the two approximation
    families at $N=3$, for configuration \Kin{1} with the same dipole
    regularisation and collinear cut-off as in
    Figure~\ref{fig:resumvsdyson}: relative deviation from the exact
    evolution operator of the leading-colour exponential (LC, grey
    dashed), the strict Dyson expansions with $\rho$ exponentiated (red
    shades) and the exponentiated spectral approximants (blue shades)
    through order $1/N^4$. At order $1/N^0$ (LC, grey dashed) and at order $1/N$
    (violet) the two families coincide exactly, so a single curve is
    shown. Over the range $t\le300$ all Dyson orders break down, while
    the exponentiated approximants level off at plateaus that drop
    with every even order. In this and all following figures, $\rho$ is exponentiated in all
    approximations, i.e.\ set to zero. The dashed line marks $t=0.2$, as in
    Figure~\ref{fig:resumvsdyson}.}
  \label{fig:resumorders}
\end{figure}

Figure~\ref{fig:resumvsdyson} demonstrates this behaviour for the hard
process $q\bar{q}gg$ in a suitably chosen kinematic configuration. It
shows the relative error of second-order approximations to the evolution
operator $e^{t\tilde{\mathbf \Gamma}_n}$ as a function of $t/N^2$. The
strict Dyson expansion with $\rho$ expanded (orange) loses its accuracy at $t\sim N^2$. If the
second-order energy corrections are exponentiated instead (blue), the
approximation remains accurate at these times, and only deteriorates once
the missing fourth-order corrections in the exponent become relevant. The
red curves show the Dyson expansion with only $\rho$ exponentiated. This
already resums a large part of the second-order energy corrections, and
thus postpones the breakdown to considerably larger times.
Figure~\ref{fig:resumorders} shows how the Dyson expansion, now always
with $\rho$ exponentiated, and the approximation with all energy
corrections exponentiated converge when higher orders in $1/N$ are
included. For times up to $t\sim1$, which
include the phenomenologically relevant range, the Dyson expansion
converges much faster. At late times, by contrast, it breaks down at every
order, while the approximation with exponentiated energies remains accurate.

To discuss Figures~\ref{fig:resumvsdyson} and \ref{fig:resumorders} in
more detail, we have to specify three technical ingredients: the exact
definition of the exponentiated approximation, the kinematic configuration
with its dipole functions, and the measure of the relative error.

First, the exponentiated approximation is best formulated in terms of the
spectral projectors of $\tilde{\mathbf \Gamma}_n$. In the colour flow
basis, the exact evolution operator $U(t) = e^{t\tilde{\mathbf \Gamma}_n}$
reads
\begin{equation}
  \label{eq:spectraldecomp}
  \left[e^{t \tilde{\mathbf \Gamma}_n}\right]_{\tau\tau'}
  = \sum_{\sigma} e^{t E_{\sigma}}\,
  \left[\mathbb{P}_{n,\sigma}\right]_{\tau\tau'} \ ,
  \qquad
  \left[\mathbb{P}_{n,\sigma}\right]_{\tau\tau'}
  = R_{\tau\sigma}\, \hat{R}_{\sigma\tau'} \ ,
\end{equation}
where $\mathbb{P}_{n,\sigma}$ projects onto the perturbed state
$\ket{e_{n,\sigma}}$ and is built from the coefficient matrix $R$
and the transfer matrix $\hat{R} = R^{-1}$ of
Section~\ref{sec:ptorders}. The projectors obey
$\mathbb{P}_{n,\sigma}\mathbb{P}_{n,\tau} =
\delta_{\tau\sigma}\mathbb{P}_{n,\sigma}$ and $\sum_\sigma
\mathbb{P}_{n,\sigma} = {\mathbf 1}$, and they inherit a $1/N$ expansion from
$R$ and $\hat{R}$,
\begin{equation}
  \label{eq:Pexpansion}
  \mathbb{P}_{n,\sigma} = \sum_{m \ge 0} \frac{1}{N^m}\,
  \mathbb{P}^{(m)}_{n,\sigma} \ ,
  \qquad
  \left[\mathbb{P}^{(m)}_{n,\sigma}\right]_{\tau\tau'}
  = \sum_{i+j=m} R^{(i)}_{\tau\sigma}\, \hat{R}^{(j)}_{\sigma\tau'} \, .
\end{equation}
We stress that the normalisation of the eigenvectors cancels out in the projectors. In particular, the all-order projectors can still be well-defined for $N\leq n-1$, where the scalar product loses its positive definiteness and the eigenstates can no longer be orthonormal.
The exponentiated approximant at order $k$ keeps the corrected energies through order $k$ in the
exponent and truncates the projectors at the same order; we label it
RS, since all its ingredients are the RS data of
Section~\ref{sec:ptorders}:
\begin{equation}
  \label{eq:URSdef}
  \begin{gathered}
  U^{[k]}_{\rm RS}(t) = \sum_{\sigma}
  e^{t E^{[k]}_{\sigma}}
  \left[\mathbb{P}_{n,\sigma}\right]_{\le k} \ ,
  \\
  E^{[k]}_{\sigma}
  = \sum_{m=0}^{k} \frac{1}{N^m}\, E^{(m)}_{\sigma} \ ,
  \qquad
  \left[\mathbb{P}_{n,\sigma}\right]_{\le k}
  = \sum_{m=0}^{k} \frac{1}{N^m}\, \mathbb{P}^{(m)}_{n,\sigma} \ .
  \end{gathered}
\end{equation}
Since $\hat{R}$ is the order-by-order inverse of $R$, $\sum_\sigma
\mathbb{P}^{(m)}_{n,\sigma} = \delta_{m0}\, {\mathbf 1}$: the truncated
projectors sum to the unit matrix exactly at every order $k$, so that
$U^{[k]}_{\rm RS}(0) = {\mathbf 1}$ without error. At second order, the case
shown in Figure~\ref{fig:resumvsdyson}, the exponent is
$E^{[2]}_{\sigma} = \gamma_{\sigma} + E^{(2)}_{\sigma}/N^2$, and the
projectors are built from $R^{(1)}$ and $R^{(2)}$ of
Eq.~\eqref{eq:estates2} (without double swaps, which require four
colour lines) and $\hat{R}^{(1)} = -R^{(1)}$, $\hat{R}^{(2)} =
(R^{(1)})^2 - R^{(2)}$. The $\rho$ term does not affect $R$, and only enters through the energies,
Eq.~\eqref{eq:E2explicit}.

\begin{figure}[tp]
  \centering
  \includegraphics[width=\textwidth]{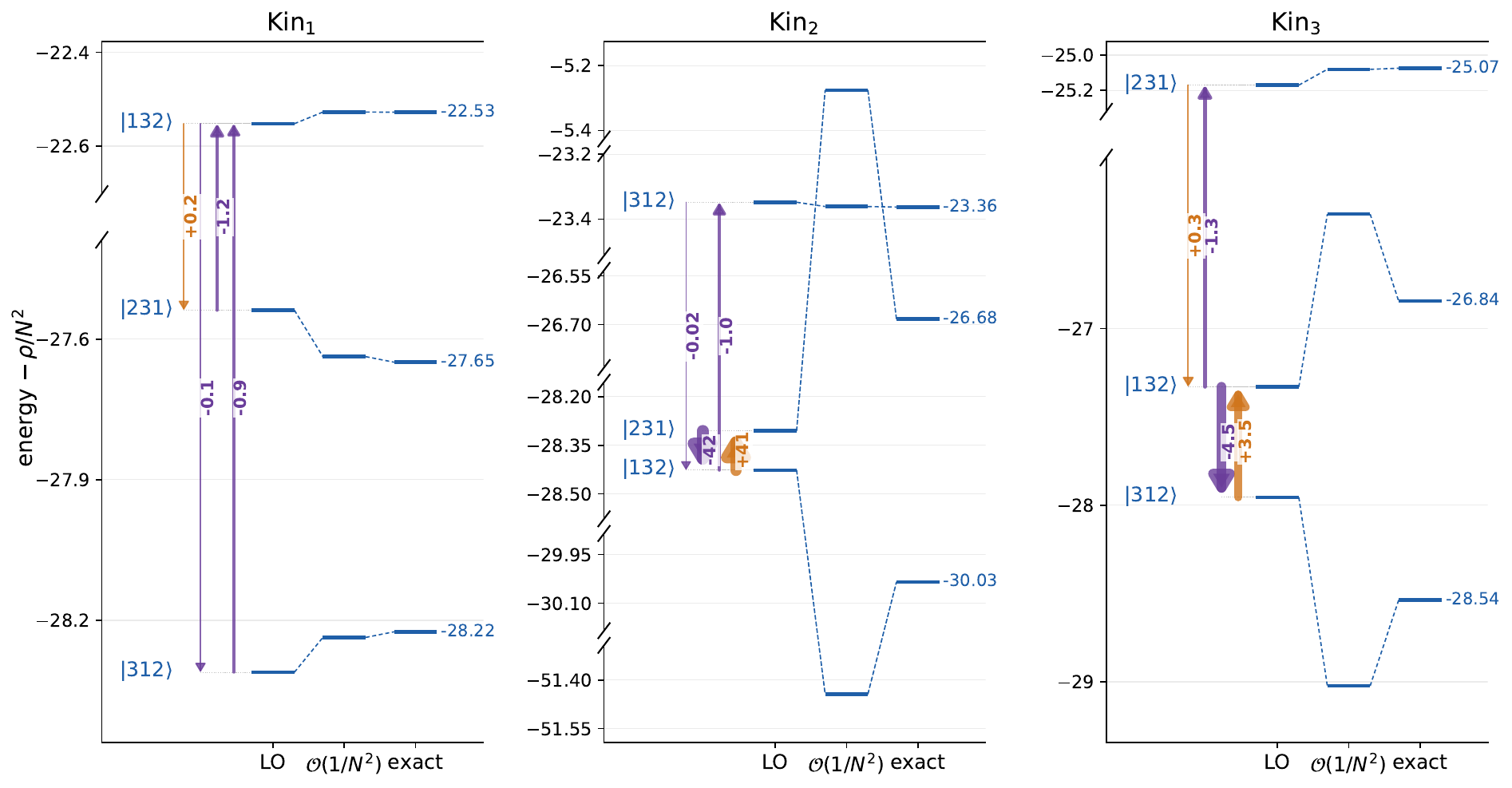}
  \caption{Energy spectrum of the physical colour flows $\ket{132}$,
    $\ket{231}$ and $\ket{312}$ for the configurations \Kin{1}
    (left), \Kin{2} (middle) and \Kin{3} (right) of
    Eqs.~\eqref{eq:figdirections}, \eqref{eq:neardegdirections} and
    \eqref{eq:strongdirections}, at $\lambda_c=0.1$. For each flow we
    show the leading-order energy $\gamma_\sigma$ (LO), the
    second-order energy $\gamma_\sigma+E^{(2)}_\sigma/N^2$
    (${\cal O}(1/N^2)$), and the exact eigenvalue of
    $\tilde{\mathbf\Gamma}_n$ at $N=3$ (exact), which is assigned to
    the flow by following its eigenvalue branch continuously from
    $N=\infty$; the dashed lines connect the three levels of each flow.
    All energies are shifted by $-\rho/N^2$, which is common to all
    flows. The energy axis is interrupted wherever there are no levels,
    and each segment has its own scale. The arrows show the first-order
    mixing of the leading-order states: an arrow from $\sigma$ to
    $\tau=\sigma\chi_{ij}$ carries the coefficient $R_{\sigma;ij}$ of
    Eq.~\eqref{eq:R1ratio}, its width grows with $|R_{\sigma;ij}|$
    (saturating at $|R_{\sigma;ij}|\approx5$), and its colour gives the
    sign (orange positive, purple negative); the two coefficients of a
    pair add up to $-1$. Flows two transpositions apart, such as
    $\ket{231}$ and $\ket{312}$, do not mix at first order. The flows
    with $U(1)$ gluons, $\ket{123}$, $\ket{213}$ and $\ket{321}$, are
    not shown. No transition involves the colour line of a $U(1)$ gluon,
    so that these flows only feed one another in a triangular pattern
    and their energies are exactly $\gamma_\sigma+\rho/N^2$ to all orders: in
    the figure they would appear as levels that do not move at all, and
    in all three configurations they lie above all leading-order and
    exact physical levels. The
    physical flows admix them with $R_{\sigma;ij}=-1$, which is removed
    by the projector ${\mathbf P}_{\rm phys}$.}
  \label{fig:levelspectrum}
\end{figure}

Second, for the dipole function we use a concrete regularisation
satisfying the requirements of Section~\ref{sec:ptorders},
\begin{equation}
  \label{eq:Vregfig}
  V_{ab} = 2\log\left(\frac{1}{2}\left[
      \frac{\sqrt{(2-\lambda_c^2)\, M_{ab}^2}}{\lambda_c}
      + \sqrt{4-M_{ab}^2}\,\right]\right) \ ,
  \qquad M_{ab}^2 = 2\, n_a \cdot n_b \ ,
\end{equation}
at collinear cut-off $\lambda_c = 0.1$, and $n_a \cdot n_b =
1-\cos\theta_{ab}$ for the unit-energy legs. This $V_{ab}$ is
non-negative, vanishes for lines on the same leg, satisfies the
triangle inequality $V_{ac} \le V_{ab} + V_{bc}$, and has the
singular behaviour \eqref{eq:Vsmallcut}. The leg directions of the
configuration \Kin{1} used in both figures are
\begin{equation}
  \label{eq:figdirections}
  \Kin{1}: \quad
  \begin{aligned}
    \vec{n}_{q_{\phantom{1}}} &= n(0.83\pi,\ \phantom{-}0.20\pi) \ , &
    \vec{n}_{\bar q_{\phantom{2}}} &= n(0.74\pi,\ \phantom{-}0.60\pi) \ , \\
    \vec{n}_{g_2} &= n(0.48\pi,\ -0.23\pi) \ , &
    \vec{n}_{g_3} &= n(0.26\pi,\ -0.40\pi) \ ,
  \end{aligned}
\end{equation}
where $n(\theta,\varphi) =
(\sin\theta\cos\varphi,\ \sin\theta\sin\varphi,\ \cos\theta)$ denotes
the unit vector with polar angle $\theta$ and azimuth $\varphi$. We label the gluons such that the quark carries colour line~1 and the antiquark anticolour line~$\bar 1$, while gluon $g_i$, $i=2,3$, carries colour line~$i$ and anticolour line~$\bar\imath$, as in Section~\ref{sec:ptorders}. A flow $\ket{\sigma(1)\sigma(2)\sigma(3)}$ connects colour line~$i$ to anticolour line~$\overline{\sigma(i)}$; in $\ket{132}$, for example, the quark is connected directly to the antiquark, while the two gluons form a closed loop.
\Kin{1} is a favourable configuration, chosen to illustrate the regime in
which the exponentiation works well. This is the case for weakly coupled
systems, by which we mean that the colour flows mixed by $\Sigma/N$ are
well separated in energy compared to the strength of this mixing, i.e.\
the first-order coefficients of Eq.~\eqref{eq:R1ratio} are small,
$|R_{\sigma;ij}|/N \ll 1$. In particular, flows that mix at first order
are then far from degenerate. For \Kin{1}, $|R_{\sigma;ij}| \le 1.15$ for
all flows and swaps. Its
closest pair of leading-order energies, $\ket{231}$ and
$\ket{312}$, is two transpositions apart and
does not mix at first order, while the slowest physical flow, i.e.\ the flow without $U(1)$ gluons which has the largest, least negative, leading-colour energy and therefore decays most slowly, the $q\bar q$-singlet flow $\ket{132}$, lies well above both. The left panel of
Figure~\ref{fig:levelspectrum} shows the energy spectrum of the
physical colour flows: the second-order energies reproduce the exact
ones at $N=3$ almost perfectly.

Third, we measure the error of an approximation $U_{\rm approx}$ by the
relative deviation
\begin{equation}
  \label{eq:physdeviation}
  \frac{\lVert {\mathbf P}_{\rm phys}\left(U_{\rm approx}(t) -
  U(t)\right){\mathbf P}_{\rm phys}\rVert}{\lVert {\mathbf P}_{\rm phys}\,
  U(t)\,{\mathbf P}_{\rm phys}\rVert} \ ,
  \qquad
  {\mathbf P}_{\rm phys} = \prod_{a\,\in\,\text{gluons}} {\mathbf P}_a \ ,
\end{equation}
in the Frobenius norm. The projector
${\mathbf P}_{\rm phys}$, built from the single-gluon projectors of
Eq.~\eqref{eq:U1projector}, removes all colour flows with $U(1)$
gluons. These decouple from the physical evolution,
Eq.~\eqref{eq:GammaPcommute}. However, by the triangle inequality
for $V_{ab}$, the flow in which every gluon is a $U(1)$ gluon always
has the largest energy, and hence the slowest decay. Without the
projection in Eq.~\eqref{eq:physdeviation}, this unphysical mode
would dominate the norm at large $t$ and mask the
deviations in the physical colour space. We use the measure
\eqref{eq:physdeviation} for all figures in this section.

With these ingredients, we can make the discussion of
Figure~\ref{fig:resumvsdyson} more precise. At large $t$, the evolution
is dominated by the slowest physical mode, here the one evolving from
$\ket{132}$, and so are the secular terms. The relevant energy correction
is therefore
$E_{\rm slowest}-\gamma_{\rm slowest}=E^{(2)}_{\rm slowest}/N^2+{\cal O}(1/N^4)$.
For many kinematic configurations, $\rho$ is the largest contribution to
$E^{(2)}_\sigma$. For \Kin{1}, $\rho=7.4$, while
$E^{(2)}_{\rm slowest}-\rho=0.2$. Since
$\rho$ multiplies the unit matrix, it commutes with the evolution and can
be exponentiated exactly on top of the Dyson expansion,
$e^{t\tilde{\mathbf\Gamma}_n}=e^{t\rho/N^2}e^{t(\tilde{\mathbf\Gamma}_n-\rho/N^2{\mathbf 1})}$.
This postpones the breakdown from
$t\sim N^2/|E^{(2)}_{\rm slowest}|$ to
$t\sim N^2/|E^{(2)}_{\rm slowest}-\rho|$, and reduces the deviation at
$t=0.2$ and $N=3$ from a few per cent to about $10^{-4}$.

The exponentiated approximation reaches a plateau once $t$ exceeds the
inverse gap between the slowest physical mode and the next one. Only the
slowest mode then contributes, and the error is set by the truncation of
its projector. The slow rise at the right end of the figure is the onset
of the breakdown at $t\sim N^4/|E^{(4)}_{\rm slowest}|$.

From now on we set $\rho=0$ everywhere, i.e.\ we exponentiate it in all
approximations, in order to isolate the secular terms which cannot easily
be resummed within the Dyson framework. Correspondingly, $E^{(2)}_\sigma$
then stands for $E^{(2)}_\sigma-\rho$. This leaves the relative deviations
of all exponentiated approximants unchanged. We stress that $\rho$ also
diverges as the collinear cut-off is removed. These divergences, however,
cancel once the real emissions are summed over all multiplicities, which
is why we can use the relatively large cut-off $\lambda_c=0.1$ in our
studies.

Figure~\ref{fig:resumorders} extends the comparison to order $1/N^4$, using
the Dyson expansion truncated after order $k$, now with $\rho$
exponentiated, and the exponentiated
approximants $U^{[k]}_{\rm RS}$ of Eq.~\eqref{eq:URSdef}. At fixed
$t\lesssim1$, each Dyson order reduces the deviation by at least a factor of
order $1/N$, but higher orders do not postpone the breakdown: all Dyson
curves reach order-one deviations on the same timescale
$t \sim N^2/|E^{(2)}_{\rm slowest}|$. For the exponentiated approximants,
the first order is special. Since the leading-order energies of \Kin{1}
are non-degenerate, the odd orders do not touch the energies,
$E^{(2k+1)}_{\sigma} = 0$. At first order there is thus nothing to
exponentiate, and the first-order rotation of the spectral projectors
reproduces exactly the first-order Dyson term, which is why the figure
shows a single curve for both. The desired resummation of the secular terms therefore only
sets in at second order, where the exponentiated energies first
enter. From there on, each additional order lowers the exponentiated
curves throughout. The additional orders of the $U_{\rm RS}$ series, however, gain less
than one might expect, for reasons which we discuss in
Section~\ref{sec:resumproblems}.

\subsection{Problems with the Rayleigh--Schr\"odinger approach}
\label{sec:resumproblems}

At this point one might conclude that the corrected energies should
simply always be exponentiated: nothing is lost at small $t$, and
much is gained at large $t$. This conclusion does not survive generic
kinematics. With the same dipole regularisation and collinear cut-off as
before, we now present two configurations, \Kin{2} and \Kin{3}, for
which the exponentiated approximants fail, in one case
catastrophically, while the strict Dyson expansion, as before with
$\rho$ exponentiated, remains well behaved.

\begin{figure}[tp]
  \centering
  \includegraphics[width=0.72\textwidth]{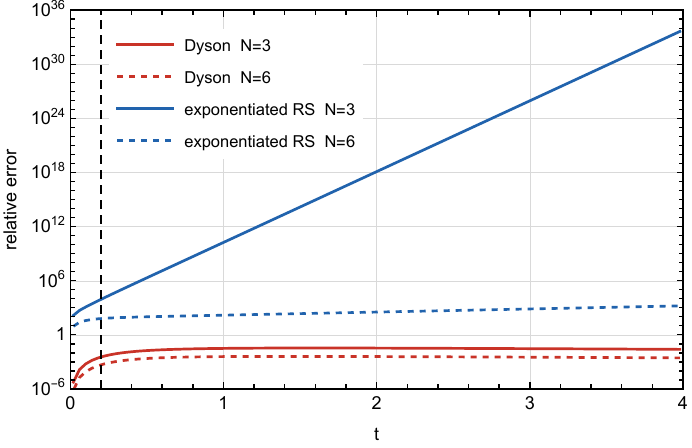}
  \caption{Same comparison as in Figure~\ref{fig:resumvsdyson}, the
    strict Dyson expansion with $\rho$ exponentiated and the exponentiated
    spectral approximation, both through ${\cal O}(1/N^2)$, at $N=3$ and
    $N=6$, here against $t$, for the near-degenerate configuration \Kin{2},
    Eq.~\eqref{eq:neardegdirections}, with the dipole regularisation
    \eqref{eq:Vregfig} at $\lambda_c = 0.1$. The exponentiated
    approximant fails at both values of $N$, and at $N=3$ its
    deviation grows exponentially with $t$; the Dyson curves are
    unaffected by the near degeneracy. The dashed line marks $t=0.2$,
    as in Figure~\ref{fig:resumvsdyson}.}
  \label{fig:resumneardeg}
\end{figure}

The first failure mode is a near degeneracy. For the leg directions
\begin{equation}
  \label{eq:neardegdirections}
  \Kin{2}: \quad
  \begin{aligned}
    \vec{n}_{q_{\phantom{1}}} &= n(0.4\pi,\ \phantom{-}0.5\pi) \ , &
    \vec{n}_{\bar q_{\phantom{2}}} &= n(0.95\pi,\ -0.95\pi) \ , \\
    \vec{n}_{g_2} &= n(0.8\pi,\ \phantom{-}0.7\pi) \ , &
    \vec{n}_{g_3} &= n(0.35\pi,\ \phantom{-}0.8\pi) \ ,
  \end{aligned}
\end{equation}
the leading-order energies of two flows one transposition apart
nearly cross: their gap is only $0.12$, while the matrix element of
$\Sigma$ connecting the pair is of its natural size. The first-order
coefficient of this pair is therefore large, $|R_{\sigma;ij}| = 42$,
and the perturbative construction of the eigensystem has clearly
broken down at $N=3$. The middle panel of
Figure~\ref{fig:levelspectrum} shows the consequence: the
second-order corrections shift the two levels far beyond their exact
splitting at $N=3$. Figure~\ref{fig:resumneardeg} repeats the
comparison of Figure~\ref{fig:resumvsdyson} for
\Kin{2}, now with $\rho$ exponentiated throughout. The Dyson expansion is insensitive to the near
crossing, since its divided differences stay finite when
leading-order energies degenerate, and its deviation stays small over the range shown. The exponentiated approximant
instead fails completely: its deviation is of order one already at
small $t$, for both values of $N$. Worse, at $N=3$ the deviation
\emph{grows} exponentially with $t$. The corrected energies
$\gamma_{\sigma} + E^{(2)}_{\sigma}/N^2$ of the nearly degenerate
pair are off by roughly $\pm \Sigma_{\tau\sigma}^2/(N^2\,
\Delta\gamma)$, which pushes one of the exponentiated
energies far above the slowest exact one, so that the approximate
evolution operator decays much more slowly than the exact one.
Exponentiating a badly determined energy is qualitatively worse than
truncating: the error itself exponentiates.

\begin{figure}[tp]
  \centering
  \includegraphics[width=0.72\textwidth]{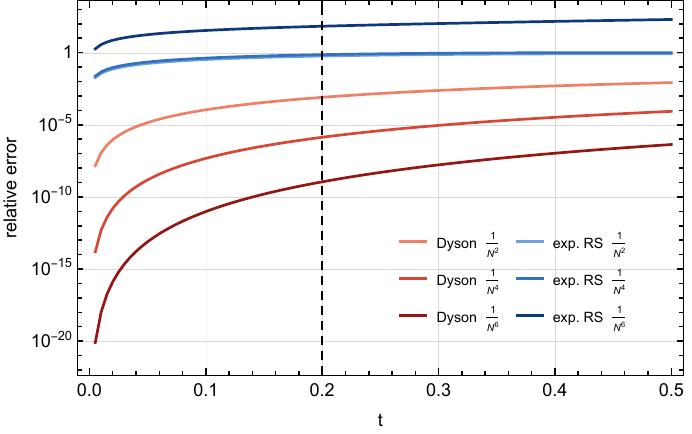}
  \caption{Order-by-order comparison as in
    Figure~\ref{fig:resumorders}, at $N=3$, for the strongly coupled
    configuration \Kin{3}, Eq.~\eqref{eq:strongdirections}: even orders $1/N^2$,
    $1/N^4$ and $1/N^6$ of the strict Dyson expansion with $\rho$
    exponentiated (red shades)
    and of the exponentiated spectral approximants (blue shades); the
    odd orders only rotate the states and are omitted. The Dyson
    expansion converges monotonically, while the exponentiated
    approximants stagnate and, at order $1/N^6$, break down. The
    dashed line marks $t=0.2$, as in Figure~\ref{fig:resumvsdyson}.}
  \label{fig:resumordersstrong}
\end{figure}

Near degeneracies by themselves are not fatal: they can be handled by
quasi-degenerate (Brillouin--Wigner) perturbation theory, or by
expanding around dressed energies, at the price of a more complicated
scheme. The second failure mode is more troubling, because it is not
tied to a near degeneracy. For the leg directions
\begin{equation}
  \label{eq:strongdirections}
  \Kin{3}: \quad
  \begin{aligned}
    \vec{n}_{q_{\phantom{1}}} &= n(0.8\pi,\ \phantom{-}0.8\pi) \ , &
    \vec{n}_{\bar q_{\phantom{2}}} &= n(0.05\pi,\ \phantom{-}0.1\pi) \ , \\
    \vec{n}_{g_2} &= n(0.95\pi,\ -0.75\pi) \ , &
    \vec{n}_{g_3} &= n(0.7\pi,\ \phantom{-}0.15\pi) \ ,
  \end{aligned}
\end{equation}
the leading-order energies are far from degenerate, and the first-order
coefficients are an order of magnitude smaller than for \Kin{2}, $\max
|R_{\sigma;ij}| = 4.5$. They are, however, not small compared to
$N=3$: the closest pair, $\ket{132}$ and $\ket{312}$, is coupled by
$\Sigma$ several times more strongly than its gap, so that the system is
far from degenerate but not weakly coupled in the sense defined above. The perturbative expansion of the eigensystem then
turns out not to converge at $N=3$. The right panel of
Figure~\ref{fig:levelspectrum} shows the effect on the energies: the
second-order corrections overshoot the exact shifts of both levels
by about a factor of two.
Figure~\ref{fig:resumordersstrong} repeats the order-by-order
comparison of Figure~\ref{fig:resumorders} for \Kin{3},
now through order $1/N^6$ and restricted to the even orders, since
the odd orders only rotate the states. Already at second order the
exponentiated approximant develops deviations of order one, and the higher orders do not converge: the
order-$1/N^4$ curve lies on top of the second-order one, and at order
$1/N^6$ the approximant has visibly broken down. The Dyson expansion
with $\rho$ exponentiated converges monotonically throughout.

The contrasting behaviour of the two expansions has a transparent
origin. The exact evolution operator $e^{t \tilde{\mathbf \Gamma}_n}$
is an \emph{entire} function of $1/N$: its Taylor series at fixed $t$,
which is precisely the strict Dyson expansion, converges for every
value of $N$, and this is why the Dyson curves improve order by order
in all our examples, benign or not. The spectral data entering the
exponentiated approximants do not share this property. The energies
$E_{\sigma}$ and the projectors $\mathbb{P}_{n,\sigma}$ of
Eq.~\eqref{eq:spectraldecomp} are \emph{algebraic} functions of $1/N$,
branches of the characteristic polynomial of $\tilde{\mathbf
  \Gamma}_n$. The perturbative series of Section~\ref{sec:ptorders}
are the Taylor series of these branches around $1/N = 0$, and they
converge only up to the distance of the nearest branch point. For the
three kinematic configurations studied above the nearest branch points
sit at $1/N \approx \pm 0.5013$ for \Kin{1}, i.e.\ on the real axis
close to $N=2$, at $1/N \approx \pm 0.012\, i$ for \Kin{2}, and at
$1/N \approx \pm 0.13\, i$ for \Kin{3}. The first lies outside $1/N =
1/3$, so the spectral series converge at $N=3$, as
Figure~\ref{fig:resumorders} shows, although slowly, since $1/3$ is
not far from $1/2$. The other two lie far inside, so
the series diverge at $N=3$ no matter how many orders are computed,
and Figures~\ref{fig:resumneardeg} and \ref{fig:resumordersstrong}
show the consequences.

The position of the \Kin{1} branch points close to $N=2$ deserves a
closer look. They correspond to $N \approx \pm 1.995$. While not
exactly at $N=2$, they are
clearly related to the fact that the scalar product loses its positive
definiteness at $N=2$. Note also that, while the closest branch points
for \Kin{2} and \Kin{3} are imaginary, those of \Kin{1} lie on the
real axis. By Rellich's theorem, for real $|1/N|<\tfrac12$, where
$\tilde{\mathbf \Gamma}_n$ is hermitian, its eigenvalues and
eigenprojectors are smooth functions of $1/N$, so branch points on
the real axis can only occur for $|1/N|\geq\tfrac12$.  Intuitively, the eigenvalue
branches that start at the flows $\ket{231}$ and $\ket{312}$ repel
each other for $|1/N|<\tfrac12$, but the repulsion fades as $N\to2$:
their coupling is proportional to $1-4/N^2$ and vanishes where the
totally antisymmetric state $\ket{\mathcal{A}_3}$ of
Eq.~\eqref{eq:A3state} becomes a null state. At $N=2$ the branch
starting at $\ket{231}$ ends exactly on this null state, and beyond it
the branch carries negative norm. A state of negative norm attracts a
state of positive norm, and since for \Kin{1} the two levels are split
by only $\approx0.05$ at $N=2$, they coalesce shortly beyond, at
$1/N\approx\pm0.5013$, and continue as a complex-conjugate pair. For
the simple $q\bar{q}gg$ example, the physical subspace is small enough
to be treated analytically: the branch points can be located exactly,
and their positions depend on a single combination of the dipole
weights. We discuss this in Appendix~\ref{app:qqggbranch}. The
analysis also shows that, for $q\bar{q}gg$ with generic kinematics,
the radius of convergence of the spectral expansion never exceeds
$|1/N|\approx0.517$, which further restricts the usefulness of the RS
resummation.

The lessons of this section also bear on the shower reorganisation
of Section~\ref{sec:showerreorg}. The reorganisation distributes the
$1/N$ corrections between the corrected energies, the transfer
matrices and the rotated emission operators, and we have just seen
that these individual ingredients blow up for certain kinematic
configurations, with coefficients like $R_{\sigma;ij}$ growing
inversely with the distance to a degeneracy. In the strict $1/N$
expansion the large contributions cancel between the ingredients,
since the fully expanded result is the finite Dyson series. In a
Monte Carlo implementation, however, in which the ingredients are
sampled separately along a shower path, the cancellation only happens
statistically and translates into large variance. To avoid this, the
contributions have to be organised such that the cancellations are
manifest. This is a non-trivial task, and we will explore it in
future work.

\subsection{New algorithmic avenues}
\label{sec:consistentresum}

We have now understood that the approximants of Eq.~\eqref{eq:URSdef}
cannot yield a useful approximation for general kinematics and
numbers of colour lines, as long as the energies and projectors are
approximated by their Taylor series in $1/N$. The obstruction lies in
the Taylor expansion, not in the spectral representation
\eqref{eq:spectraldecomp} itself. This suggests looking for
alternative approximations of the energies and projectors which do
not suffer from the same problems. In particular, such approximations will have to retain algebraic functions of $1/N$ in the energies and projectors, rather than replacing them by their Taylor expansions.

Using the exact energies and projectors of the anomalous dimension matrix is clearly not an option for a Monte Carlo implementation: the colour space grows too quickly, and the exact eigensystem correlates all colour flows, even though the physically relevant evolution is largely local in the space of colour flows for small $t$ and large $N$, as we show below. What we want instead is a way to approximate the energies and projectors systematically while preserving this locality. To be precise, the approximation at order $k$ should only correlate flows up to a transposition distance $k$.

\begin{figure}[tp]
  \centering
  \includegraphics[width=\textwidth]{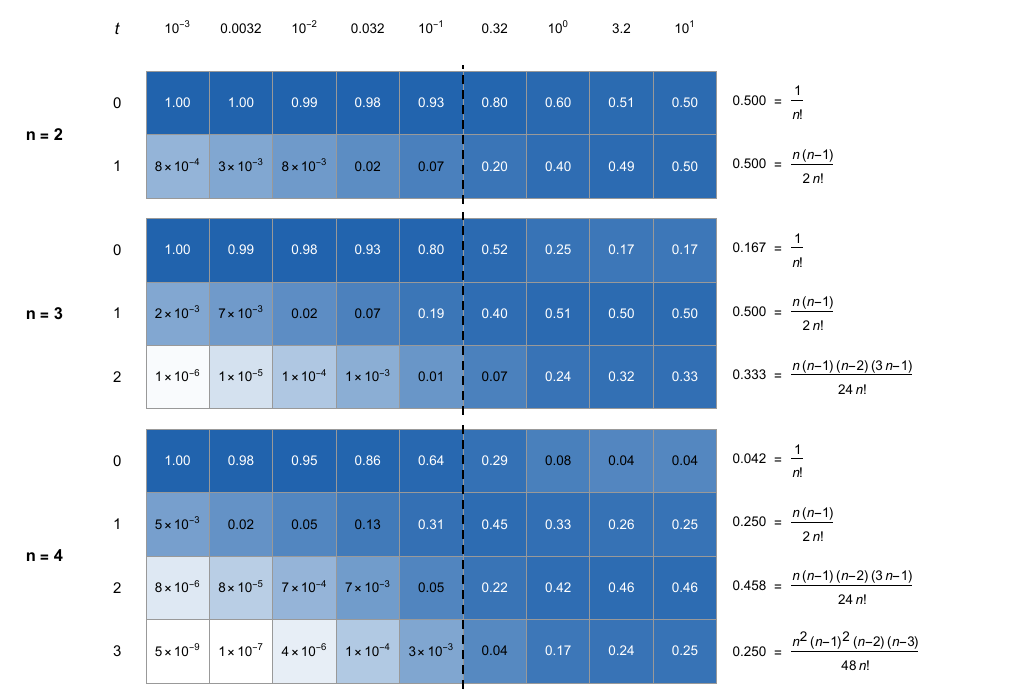}
  \caption{Average importance $w_d(t)$, Eq.~\eqref{eq:localityimportance},
    of the flows at transposition distance $d$ (rows) from the
    initial flow, under the exact evolution $e^{t\tilde{\mathbf
        \Gamma}_n}$ at $N=3$, for the times $t = 10^{-3+j/2}$
    (columns). The three panels show systems of $n = 2$, $3$ and $4$
    quark--antiquark pairs; each cell is averaged over all $n!$
    initial flows and $500$ configurations of independent,
    uniformly distributed leg directions, with the dipole
    regularisation \eqref{eq:Vregfig} at $\lambda_c = 0.1$. At small
    $t$ the evolution is local in the space of flows; at large $t$
    the importances approach the fraction of flows at each distance,
    i.e.\ complete delocalisation. The numbers to the right of each row
    give this fraction, the number of flows at distance $d$ divided by
    the total number $n!$ of flows, together with its general formula;
    they agree with the last column, $t=10$. The dashed line, between the columns
    $t=0.1$ and $t\approx0.32$, marks $t\approx0.2$, the upper end of
    the shower times probed by current measurements.}
  \label{fig:localityspread}
\end{figure}

How local such an approximation can possibly be is a property of the
exact evolution, and we can quantify it directly. We start from a
single colour flow $\ket{\sigma_n}$ at shower time $t=0$, evolve it
to time $t$, and record how strongly the evolved state populates the
flows at a given transposition distance from $\sigma$, through the
importance
\begin{equation}
  \label{eq:localityimportance}
  w_d(t) =
  \frac{\sum_{\tau:\, \#(\tau_n,\sigma_n) = d}
    \left|\left[e^{t \tilde{\mathbf \Gamma}_n}\right]_{\tau\sigma}\right|}%
  {\sum_{\tau}
    \left|\left[e^{t \tilde{\mathbf \Gamma}_n}\right]_{\tau\sigma}\right|}
  \ ,
\end{equation}
where $\#(\tau_n,\sigma_n)$ is the transposition distance introduced
below Eq.~\eqref{eq:Sdef}. Figure~\ref{fig:localityspread} shows
$w_d(t)$ at $N=3$ for systems of $n = 2$, $3$ and $4$
quark--antiquark pairs and no gluons, with the dipole regularisation
\eqref{eq:Vregfig} at $\lambda_c = 0.1$. Each cell is the average of
$w_d(t)$ over all $n!$ initial flows $\sigma$ and over an ensemble
of $500$ kinematic configurations, in which the $2n$ leg directions
are drawn independently and uniformly on the sphere; the columns are
the times $t = 10^{-3+j/2}$ with $j = 0, \dots, 8$, and the rows the
distances $d = 0, \dots, n-1$.

The pattern is the same for all three multiplicities. For $t
\lesssim 0.03$ the exact evolution is local to an excellent
approximation, each additional transposition suppressing the importance
by about an order of magnitude or more. The spread sets in around
$t \sim 0.1$. The phenomenologically relevant
shower times extend to $t \approx 0.2$, see
Section~\ref{sec:resumtowers}, marked by the dashed line in the figure,
and therefore reach into this onset of the spread. Up to $t\approx0.2$
the evolved state is still dominated by flows within a single
transposition of the initial one, but the next-to-nearest flows are no
longer negligible for the larger multiplicities. Towards $t \sim 10$ locality is lost completely:
the importances converge to the fraction of flows at each distance, so the
evolved state populates all flows with components of equal average
magnitude. The large-$t$ evolution is governed by the slowest
eigenmode, which is, on average, maximally delocalised. A local
approximation in the above sense can therefore be
faithful up to shower times of a few tenths, i.e.\ throughout the
phenomenologically relevant range, while at larger $t$
locality has to be given up, or the delocalised slowest mode has to
be encoded in a different way.

While approximations which remain faithful up to $t \sim N^2$ for
generic kinematics seem currently out of reach, the approximate
locality of the evolution at phenomenologically relevant times, where
single reconnections dominate, suggests that local approximations of the spectral decomposition can work in principle, provided they avoid the problems caused by degeneracies and by the branch points of the characteristic polynomial. We close this section with
an example at the lowest non-trivial order, which involves no
perturbation theory at all: every ingredient is obtained by solving
two-level problems exactly. For a flow $\sigma$ and a single-swap
neighbour $\tau = \sigma\chi_{ij}$, define the pair operator
\begin{equation}
  \label{eq:pairchannel}
  V^{(\sigma\tau)} =
  \gamma_{\sigma}\, \ket{\sigma_n}[\sigma_n|
  + \gamma_{\tau}\, \ket{\tau_n}[\tau_n|
  + \frac{\Sigma_{\sigma\tau}}{N}\, \ket{\sigma_n}[\tau_n|
  + \frac{\Sigma_{\tau\sigma}}{N}\, \ket{\tau_n}[\sigma_n| \ ,
\end{equation}
where here and in the following $\ket{\sigma_n}[\tau_n|$
denote matrix units in the colour flow basis. On the pair,
$V^{(\sigma\tau)}$ has the two eigenvalues
\begin{equation}
  \label{eq:pairenergies}
  E^{(\sigma\tau)}_{\pm} =
  \frac{\gamma_{\sigma}+\gamma_{\tau}}{2} \pm \frac{w_{\sigma\tau}}{2} \ ,
  \qquad
  w_{\sigma\tau} =
  \sqrt{\left(\gamma_{\sigma}-\gamma_{\tau}\right)^2
    + \frac{4}{N^2}\, \Sigma_{\sigma\tau}\, \Sigma_{\tau\sigma}} \ ,
\end{equation}
with the dressed gap $w_{\sigma\tau}$; let $E^{(\sigma\tau)}_{\sigma}$
be the eigenvalue branch which reduces to $\gamma_{\sigma}$ at $N
\to \infty$. The exact spectral projector onto this branch is
\begin{equation}
  \label{eq:pairprojector}
  \mathcal{P}^{(\sigma\tau)} =
  \frac{V^{(\sigma\tau)} - E^{(\sigma\tau)}_{\tau}\, \Pi^{(\sigma\tau)}}%
  {E^{(\sigma\tau)}_{\sigma} - E^{(\sigma\tau)}_{\tau}} \ ,
  \qquad
  \Pi^{(\sigma\tau)} =
  \ket{\sigma_n}[\sigma_n| + \ket{\tau_n}[\tau_n| \ ,
\end{equation}
supported on the two flows $\{\sigma,\tau\}$ and vanishing
elsewhere. This projector results from diagonalising the two-flow block of the
anomalous dimension exactly, and we anticipate that such a construction
could lead to further improvements by diagonalising larger blocks of
the colour evolution. From the pair energies and projectors we build
the approximation
\begin{equation}
  \label{eq:telescopescheme}
  \overline{\mathbb{P}}_{n,\sigma} =
  \ket{\sigma_n}[\sigma_n|
  + \sum_{\tau = \sigma\chi_{ij}}
  \left( \mathcal{P}^{(\sigma\tau)} - \ket{\sigma_n}[\sigma_n| \right) \ ,
  \qquad
  \overline{E}_{\sigma} = \gamma_{\sigma}
  + \sum_{\tau = \sigma\chi_{ij}}
  \left( E^{(\sigma\tau)}_{\sigma} - \gamma_{\sigma} \right)
  + \frac{\rho}{N^2} \ ,
\end{equation}
where the sums run over all single-swap
neighbours, and the approximate evolution operator is
$\overline{U}(t) = \sum_\sigma e^{t \overline{E}_{\sigma}}\,
\overline{\mathbb{P}}_{n,\sigma}$.

This construction has several favourable properties. Completeness is
exact: the two channels $(\sigma\tau)$ and $(\tau\sigma)$ share the
same pair operator, $V^{(\sigma\tau)} = V^{(\tau\sigma)}$, and single
out its two eigenvalue branches, $E^{(\tau\sigma)}_{\tau} =
E^{(\sigma\tau)}_{\mp}$ when $E^{(\sigma\tau)}_{\sigma} =
E^{(\sigma\tau)}_{\pm}$. Their projectors therefore sum to
\begin{equation}
  \mathcal{P}^{(\sigma\tau)} + \mathcal{P}^{(\tau\sigma)}
  = \frac{\left(V^{(\sigma\tau)} - E^{(\sigma\tau)}_{\tau}\,\Pi^{(\sigma\tau)}\right)
    - \left(V^{(\sigma\tau)} - E^{(\sigma\tau)}_{\sigma}\,\Pi^{(\sigma\tau)}\right)}%
  {E^{(\sigma\tau)}_{\sigma} - E^{(\sigma\tau)}_{\tau}}
  = \Pi^{(\sigma\tau)} \ ,
\end{equation}
so the channel corrections in $\sum_\sigma
\overline{\mathbb{P}}_{n,\sigma}$ cancel pairwise, and we verify
$\sum_\sigma \overline{\mathbb{P}}_{n,\sigma} = 1$ to full working
precision. Re-expanded in $1/N$, the scheme
reproduces the strict expansion of the projectors through order $1/N$, and that of the
energies even through order $1/N^3$, since the pair dressings, together with $\rho/N^2$,
reproduce the complete second-order correction \eqref{eq:E2explicit} and the
odd orders vanish for non-degenerate leading-order energies. Locality is exact: each projector connects a flow only to flows a single transposition away.
Moreover, the approximation does not suffer from degeneracies: the only
denominators are the dressed gaps $w_{\sigma\tau}$. The hermiticity of
$\tilde{\mathbf\Gamma}_n$ with respect to the colour scalar product
implies $\Sigma_{\sigma\tau}-\Sigma_{\tau\sigma}=\gamma_\sigma-\gamma_\tau$,
so that
\begin{equation}
  w_{\sigma\tau}^2 = \left(1-\frac{1}{N^2}\right)\left(\gamma_{\sigma}-\gamma_{\tau}\right)^2
  + \frac{1}{N^2}\left(\Sigma_{\sigma\tau}+\Sigma_{\tau\sigma}\right)^2 \ ,
\end{equation}
which stays away from zero even when the bare gap closes, and the pair
energies are real for every $N>1$. For the near-degenerate
configuration \Kin{2}, whose bare gap $0.12$ destroyed the Taylor
approximants, the dressed gap is $3.3$. Accordingly, the telescoped energies of all physical flows are close to
the exact ones for all three configurations, whereas the second-order
energies of Figure~\ref{fig:levelspectrum} fail for \Kin{2} and \Kin{3}.
In particular, the approximate evolution develops no spurious long-lived
mode, so that the deviation from the exact evolution does not grow
exponentially with $t$ on any relevant time scale. The approximation could be extended to higher orders by solving larger subsystems exactly and telescoping out the lower-order approximants.

\begin{figure}[tp]
  \centering
  \includegraphics[width=\textwidth]{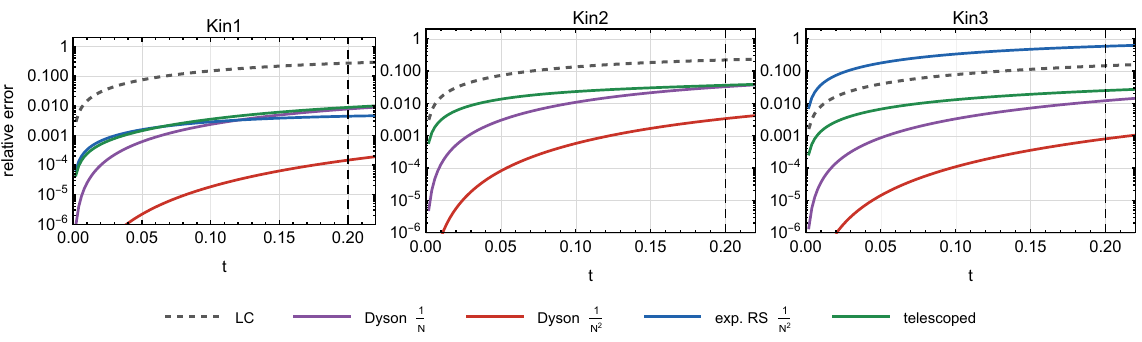}
  \caption{Relative deviation from the exact evolution operator in the
    phenomenologically relevant window, at $N=3$, for the three
    configurations \Kin{1}, \Kin{2} and \Kin{3}: the leading-colour
    exponential (grey dashed), the first-order Dyson expansion
    (violet; identical to the first-order exponentiated approximant),
    the strict Dyson expansion through ${\cal O}(1/N^2)$ (red), the
    exponentiated RS approximant through ${\cal O}(1/N^2)$ (blue), and
    the channel-telescoped scheme of Eq.~\eqref{eq:telescopescheme}
    (green), built entirely from exactly solved two-level problems. As
    in all figures after Figure~\ref{fig:resumvsdyson}, $\rho$ is
    exponentiated.  The telescoped scheme is accurate for all three
    configurations; the exponentiated RS approximant fails for
    \Kin{2}, where its curve leaves the frame. The dashed line marks
    the upper end of the window, $t=0.2$, as in
    Figure~\ref{fig:resumvsdyson}.}
  \label{fig:schemeBpheno}
\end{figure}

Figure~\ref{fig:schemeBpheno} repeats the comparison of the previous
figures in the phenomenologically relevant window, $t \le 0.2$, at
$N=3$ for the three configurations \Kin{1}, \Kin{2} and \Kin{3}: the
relative deviation \eqref{eq:physdeviation} from the exact evolution operator of
the leading-colour exponential, the first-order Dyson expansion
(identical to the first-order exponentiated approximant), the strict
Dyson expansion and the exponentiated RS approximant through ${\cal
  O}(1/N^2)$, and the telescoped scheme
\eqref{eq:telescopescheme}, all with $\rho$ exponentiated. At the upper end of the window, $t=0.2$,
the leading-colour exponential deviates by $15$--$27\%$ and the
first-order Dyson expansion by a few per cent, while the strict Dyson
expansion through ${\cal O}(1/N^2)$ stays well below $1\%$. The telescoped
scheme works for all three kinematic configurations, with deviations of a
few per cent. Being of first-order accuracy with dressed energies, it lies
above the first-order Dyson curve throughout the window, and it
overtakes the second-order Dyson expansion only far outside of it, where
the dressed energies resum the secular growth. The exponentiated RS
approximant instead ranges from excellent for \Kin{1} to useless for
\Kin{2}, where the perturbative basis rotation is meaningless already at
infinitesimal $t$. To check that the three configurations are representative, we have evaluated the approximations for 4000 configurations with isotropically distributed leg directions at $N=3$ and $\lambda_c=0.1$. At $t=0.2$, the second-order Dyson expansion with $\rho$ exponentiated deviates from the exact evolution by $3\times10^{-4}$ in the median and by at most $2.6\%$. The telescoped scheme deviates by $1.6\%$ in the median and at most $10\%$, while the exponentiated second-order RS approximation exceeds $100\%$ in a third of the configurations. In the phenomenologically relevant window, the strict Dyson expansion with exponentiated $\rho$ is therefore the most accurate of the approximations considered. The telescoped scheme provides a resummation of the $N$-towers which is robust against (near-)degeneracies and accurate at the per-cent level in this window, and which pays off at larger $t$.

\section{Conclusions and outlook}
\label{sec:conclusions}

In the present work we have analysed the $N$-dependence of cross
sections which require soft-gluon evolution at the amplitude level,
analytically and, for several examples, also numerically. Further
numerical investigations will follow, using the \texttt{CVolver}
framework to study the $N$-structure and different approximations for
more complicated configurations. Understanding the $N$-structure is
paramount to decide which approximations to the complicated colour
evolution are meaningful and reliable within a counting that involves
both large logarithmic and large colour enhancements, essentially
allowing us to consider a double expansion of cross sections and
anomalous dimensions.

With the underlying power counting we can cast the evolution into
different forms, depending on the expansion. An additional interesting
aspect is the structure of the colour states themselves, for which a
Rayleigh--Schr\"odinger-type approach is a natural candidate, as one
particular realisation of ``taking the square root'' of the scalar
product matrix of the colour states in a perturbative expansion. Using
the perturbed eigenstates as a basis for the evolution moves
contributions from the virtual to the real-emission terms, leaving a
virtual part that is diagonal. This structure hints at new algorithms
for organising the strictly $1/N$-expanded shower evolution of
\texttt{CVolver} with particularly simple Sudakov factors, which will
be interesting to explore in the future.

The simple structure of the virtual part of the evolution equation also
makes it tempting to exponentiate the corrections to the eigenvalues.
This gives an alternative organisation of the large-$N$ perturbation
theory, in which the secular terms, powers of $t/N^2$, are resummed to
all orders, leading to a solution that retains its formal accuracy even
at $t\sim N^2$. While this approach works well when the leading-colour energies are well separated, it is limited by branch points of the spectrum in $1/N$, at which eigenvalues coalesce. They arise from (near-)degeneracies of the leading-colour energies, and for $q\bar q gg$ the nearest branch point lies inside $|1/N|=1/3$ for about $60\%$ of isotropically distributed configurations. The perturbative expansion of the spectral data then does not converge at $N=3$, which makes this alternative approach unsuitable for practical QCD applications. A Dyson-type approach based on the colour flow basis,
which only expands the time-evolution operator, does not suffer from this
problem. With the colour-diagonal term $\rho$ exponentiated, it is the most
accurate of the approximations we have studied in the phenomenologically
relevant range, $t\lesssim0.2$. The Dyson construction underlies the
\texttt{CVolver} approach, which we additionally outline in analytic
form.

As a first step beyond these two expansions, we have constructed an
approximation which treats the mixing of pairs of colour flows exactly. It
is robust against degeneracies and reproduces the full evolution of
$q\bar qgg$ to within a few per cent in this range. Exact
orthogonalisation might also be possible within larger subsystems of
coloured partons and could aid the design of shower algorithms if they
are used as proposal densities for importance sampling of the full
colour correlations. We also propose using our new insight into the
analytic structure of subleading-$N$ corrections to the resummed cross
section to set up a framework for benchmarks of subleading-$N$ improved
parton showers and resummations, complementing the
analytic insight which has been gained so far in the context of
coherence-violating logarithms. In particular, we propose to perform
scans in both large logarithms and large $N$, while keeping $\as$
small, such that the resulting simulation accuracy could be compared
to dedicated simulations using some of the expansions we have
performed, which allow the comparison to be restricted to the
phenomenologically relevant regions.

\acknowledgments

We are grateful for support from the Erwin Schrödinger International Institute for Mathematics and Physics at the University of Vienna during the Programme \emph{New Paradigms for Harnessing Quantum Field Theory at Colliders}. The work of JH has received funding from the Swiss National Science Foundation (SNSF) under grant 200021\_219377. SP acknowledges support by the Deutsche
Forschungsgemeinschaft (DFG, German Research Foundation) under Germany’s Excellence Strategy -- EXC3107–Project-ID533766364.

\appendix

\section{Swap-graded evolution equations}
\label{app:swapgrading}

In this appendix we make the combined counting of swaps and explicit
powers of $1/N$ of Section~\ref{sec:Nstructure} precise. For a pair of
colour flows $(\tau,\sigma)$ with $n$ lines, we call the cycles of
$\tau^{-1}\sigma$, including its fixed points, the \emph{colour loops} of
the pair. They are the closed index loops formed when contracting
$\bra{\tau_n}$ with $\ket{\sigma_n}$, such that
$\#(\tau,\sigma)=n-(\text{number of loops})$. Since $\tilde S_{n,\tau\sigma} =
N^{-\#(\tau,\sigma)}$, the expansion coefficients of the scalar product
matrix are indicator matrices,
\begin{equation}
  \tilde S_n = \sum_{k=0}^{n-1}\frac{1}{N^k}\,\tilde S^{(k)}_n \ ,
  \qquad
  \tilde S^{(k)}_{n,\tau\sigma} = \delta_{\#(\tau,\sigma),k} \ .
\end{equation}
The $k$-th subdiagonal part of the density matrix is the entrywise
product $\tilde A_{n,\tau\sigma}\tilde S^{(k)}_{n,\tau\sigma}$, and we
expand it in explicit powers of $1/N$,
\begin{equation}
  \tilde A_{n,\tau\sigma}\,\tilde S^{(k)}_{n,\tau\sigma} = \sum_{\ell\geq0}\frac{1}{N^\ell}\,\tilde A^{(k,\ell)}_{n,\tau\sigma} \ ,
  \qquad
  {\rm Tr}\,{\mathbf A}_n = \sum_{k,\ell}\frac{1}{N^{k+\ell}}\sum_{\tau,\sigma}\tilde A^{(k,\ell)}_{n,\tau\sigma} \ ,
\end{equation}
which makes the $\tilde A^{(k,\ell)}_n$ of Eq.~\eqref{eq:Aklexpansion}
and the subsequent discussion explicit. Only the total order $m=k+\ell$
matters for the cross section.

Each ingredient of Eq.~\eqref{eq:Atildeevolution} obeys a selection rule
in $(k,\ell)$. These rules follow from counting colour loops, and they
are collected in Table~\ref{tab:selectionrules}. For the real-emission
terms, the loops are those of the pair of $(n-1)$-line flows, and
$\alpha$ ($\beta$) denotes the colour line into which the gluon is
inserted in the amplitude (conjugate amplitude). For a virtual
reconnection of anticolour lines, the loops are the cycles of
$\sigma\tau^{-1}$ acting on anticolour labels.
\begin{table}[!h]
  \begin{center}
  \begin{tabular}{lccl}
    \hline
    term & $\Delta k$ & $\Delta\ell$ & condition \\
    \hline
    $\gamma_\tau+\gamma_\sigma$ & $0$ & $0$ & -- \\
    $\Sigma$ (one reconnection of $\tau$ or $\sigma$) & $-1$ & $+1$ & reconnected lines in the same loop \\
                                                & $+1$ & $+1$ & reconnected lines in different loops \\
    $\rho+\rho^*$ & $0$ & $+2$ & -- \\
    $T^\mu\otimes T^*_\mu$ & $0$ & $0$ & $\alpha,\beta$ in the same loop (incl.\ $\alpha=\beta$) \\
                          & $+2$ & $0$ & $\alpha,\beta$ in different loops \\
    $T^\mu\otimes Q^*_\mu$, $Q^\mu\otimes T^*_\mu$ & $+1$ & $+1$ & -- \\
    $Q^\mu\otimes Q^*_\mu$ & $0$ & $+2$ & -- \\
    \hline
  \end{tabular}
  \end{center}
  \caption{\label{tab:selectionrules}Change of the number of swaps $k$
    and of the explicit order $\ell$ in $1/N$ induced by the
    ingredients of Eq.~\eqref{eq:Atildeevolution}, with $T^\mu$ the
    colour-line insertion and $Q^\mu$ the singlet emission.}
\end{table}

Projecting Eq.~\eqref{eq:Atildeevolution} onto $(k,\ell)$, we obtain
\begin{equation}
  \label{eq:gradedevolution}
  \frac{\partial}{\partial t}\tilde A^{(k,\ell)}_{n,\tau\sigma}
  = \mathcal{L}^{(k,\ell)}_{0,\tau\sigma} + \mathcal{L}^{(k,\ell)}_{2,\tau\sigma} \ ,
\end{equation}
where the order-preserving part, $m\to m$, reads
\begin{equation}
  \begin{aligned}
  \mathcal{L}^{(k,\ell)}_{0,\tau\sigma} ={}& (\gamma_\tau+\gamma_\sigma)\,\tilde A^{(k,\ell)}_{n,\tau\sigma}
  \\
  &+ \tilde S^{(k)}_{n,\tau\sigma}\Big(\Sigma_{\tau\tau'}\tilde A^{(k+1,\ell-1)}_{n,\tau'\sigma}
  + \tilde A^{(k+1,\ell-1)}_{n,\tau\sigma'}\Sigma^*_{\sigma\sigma'}
  - T^\mu_{\tau\tau'}\tilde A^{(k,\ell)}_{n-1,\tau'\sigma'}T^*_{\mu,\sigma\sigma'}\Big) \ ,
  \end{aligned}
\end{equation}
and the part which raises the total order by two, $m-2\to m$, reads
\begin{equation}
  \begin{aligned}
  \mathcal{L}^{(k,\ell)}_{2,\tau\sigma} ={}&
  \tilde S^{(k)}_{n,\tau\sigma}\Big(\Sigma_{\tau\tau'}\tilde A^{(k-1,\ell-1)}_{n,\tau'\sigma}
  + \tilde A^{(k-1,\ell-1)}_{n,\tau\sigma'}\Sigma^*_{\sigma\sigma'}
  - T^\mu_{\tau\tau'}\tilde A^{(k-2,\ell)}_{n-1,\tau'\sigma'}T^*_{\mu,\sigma\sigma'}\Big)
  \\
  &+ (\rho+\rho^*)\,\tilde A^{(k,\ell-2)}_{n,\tau\sigma}
  \\
  &- T^\mu_{\tau\tau'}\tilde A^{(k-1,\ell-1)}_{n-1,\tau'\sigma'}Q^*_{\mu,\sigma\sigma'}
  - Q^\mu_{\tau\tau'}\tilde A^{(k-1,\ell-1)}_{n-1,\tau'\sigma'}T^*_{\mu,\sigma\sigma'}
  - Q^\mu_{\tau\tau'}\tilde A^{(k,\ell-2)}_{n-1,\tau'\sigma'}Q^*_{\mu,\sigma\sigma'} \ .
  \end{aligned}
\end{equation}
Here summation over the repeated primed indices is implied, while the
factor $\tilde S^{(k)}_{n,\tau\sigma}$ multiplies entrywise, without a sum
over $\tau$ and $\sigma$, and projects onto pairs which differ by $k$
transpositions. We set $\tilde A^{(k,\ell)}_n\equiv0$ for $k<0$ or $\ell<0$. In
$\mathcal{L}_0$, the projection selects the same-loop reconnections of
$\Sigma$ and the same-loop insertions of $T\otimes T^*$, while in
$\mathcal{L}_2$ it selects the different-loop ones. The terms
$T\otimes Q^*$, $Q\otimes T^*$ and $Q\otimes Q^*$ need no projection. The total order $m$ thus changes only by $0$
or $2$. For the purely leading-colour diagonal hard functions considered
here, all odd powers of $1/N$ in the cross section therefore vanish,
in line with Appendix~\ref{app:oddparity}. Odd powers of $1/N$ can only
arise from hard initial conditions with components of odd total order
$m$, such as off-diagonal entries between colour flows which differ by
an odd number of transpositions and come without a compensating
explicit power of $1/N$. At fixed $m$, the system is
triangular in $k$, and at $m=0$ only the same-dipole insertions
$\alpha=\beta$ survive, which reproduces the dipole shower.

\section{Vanishing of all odd-order eigenvalue corrections}
\label{app:oddparity}

In this appendix we prove that all odd-order corrections to the
eigenvalues of the virtual anomalous dimension vanish,
$E^{(2k+1)}_{\sigma}=0$ for all $k\ge 0$; the familiar first-order
statement $E^{(1)}_{\sigma}=0$ is the special case $k=0$. To this
end we regard $\tilde{\mathbf \Gamma}_n$ as a function of the formal
parameter $\xi = 1/N$,
\begin{equation}
  \tilde{\mathbf \Gamma}_n(\xi) = \gamma + \xi\, \Sigma + \xi^2 \rho\, {\mathbf 1} \ ,
\end{equation}
where $\gamma = {\rm diag}(\gamma_{\sigma})$. The only structural
input we require is that $\Sigma$ connects colour flows which
differ by exactly one transposition, $\Sigma_{\tau\sigma} \neq 0$
only if $\#(\tau,\sigma) = 1$, where $\#(\tau,\sigma)$ denotes the
minimal number of transpositions relating the permutations $\tau$ and
$\sigma$. The coupling graph of $\Sigma$ is therefore the
transposition Cayley graph of the symmetric group, which is
\emph{bipartite}, graded by the sign of the permutation,
${\rm sgn}\,\sigma = (-1)^{\#\sigma}$, with $\#\sigma$ the minimal
number of transpositions composing $\sigma$: a single transposition
always changes the sign of the permutation.

Define the parity operator
\begin{equation}
  P\,\ket{\sigma_n} = {\rm sgn}(\sigma)\, \ket{\sigma_n} \qquad P^2 = {\mathbf 1} \ .
\end{equation}
The diagonal operators $\gamma$ and $\rho {\mathbf 1}$ commute
with $P$, while the bipartite grading implies $P\,\Sigma\,P =
-\Sigma$, since $\Sigma$ only connects states of opposite
sign. Hence
\begin{equation}
  \label{eq:paritysim}
  P\, \tilde{\mathbf \Gamma}_n(\xi)\, P
  = \gamma - \xi\, \Sigma + \xi^2 \rho\, {\mathbf 1}
  = \tilde{\mathbf \Gamma}_n(-\xi) \ ,
\end{equation}
which is a similarity transformation: $\tilde{\mathbf
  \Gamma}_n(\xi)$ and $\tilde{\mathbf \Gamma}_n(-\xi)$ are
isospectral for every $\xi$.

For generic kinematics, and apart from the kinematically protected
degeneracies of Section~\ref{sec:ptorders}, to which we return at the
end of this appendix, the zeroth-order eigenvalues $\gamma_{\sigma}$
are non-degenerate, so that each of them defines a unique eigenvalue
branch $E_{\sigma}(\xi)$, analytic at $\xi=0$, with
$E_{\sigma}(0)=\gamma_{\sigma}$. By Eq.~\eqref{eq:paritysim},
$E_{\sigma}(-\xi)$ is an eigenvalue of $P\,\tilde{\mathbf
  \Gamma}_n(\xi)\,P$ and hence of $\tilde{\mathbf \Gamma}_n(\xi)$
itself, i.e.\ $\xi \mapsto E_{\sigma}(-\xi)$ is also an eigenvalue
branch of $\tilde{\mathbf \Gamma}_n(\xi)$ which reduces to
$\gamma_{\sigma}$ at $\xi=0$. Uniqueness of the branch through a
simple eigenvalue then forces
\begin{equation}
  E_{\sigma}(-\xi) = E_{\sigma}(\xi) \ ,
\end{equation}
so every eigenvalue branch is an \emph{even} function of $\xi=1/N$,
and all odd-order coefficients vanish identically,
$E^{(2k+1)}_{\sigma} = 0$. At first order this reduces to the
familiar vanishing of the diagonal elements of $\Sigma$, which also
follows directly from bipartiteness: a single transposition cannot
return a permutation to itself.

The same argument constrains the eigenvectors. Writing the perturbed
states in intermediate normalisation,
\begin{equation}
  \ket{e_{n,\sigma}(\xi)} = \left(\ket{\sigma_n}
  + \sum_{\tau\neq\sigma} c_{\tau\sigma}(\xi)\, \ket{\tau_n}\right) \ ,
\end{equation}
the state ${\rm sgn}(\sigma)\, P\, \ket{e_{n,\sigma}(\xi)}$ is an
eigenvector of $\tilde{\mathbf \Gamma}_n(-\xi)$ with the same
normalisation, and uniqueness implies
\begin{equation}
  c_{\tau\sigma}(-\xi) = (-1)^{\#(\tau,\sigma)}\, c_{\tau\sigma}(\xi) \ ,
\end{equation}
i.e.\ the coefficients on colour flows an odd (even) number of
transpositions away from $\sigma$ are odd (even) functions of
$1/N$. This is consistent with the explicit perturbative results: the
first-order correction populates only single-transposition states,
while the second order populates the diagonal as well as states two
transpositions away.

Finally, we remark on the degenerate case: whenever some of the
$\gamma_{\sigma}$ coincide exactly (as happens for the reversal of
pure gluon cycles), the similarity \eqref{eq:paritysim} still forces
the \emph{set} of eigenvalue branches to be invariant under $\xi \to
-\xi$; individual branches are even functions whenever they are
uniquely identified by their zeroth-order eigenvalue. This is no
longer guaranteed if degenerate flows have opposite sign, since $P$
can then exchange their branches. In particular, for two degenerate
flows $\sigma$ and $\tau$ one transposition apart, $\Sigma$ couples
them at first order and the two branches start as
$\gamma_{\sigma}\pm\xi\sqrt{\Sigma_{\sigma\tau}\Sigma_{\tau\sigma}}$,
so that $E^{(1)}\neq0$. The reversal partners of pure gluon cycles
differ by an even number of transpositions and have the same
sign. Since their degeneracy is moreover lifted at order $\xi^2$, each
of their branches is uniquely identified by its zeroth- and
second-order coefficients, which are invariant under
$\xi\to-\xi$. These branches are therefore even functions as well, and
the eigenvector relation above holds for them unchanged.

\section{More quantities through order $1/N^2$}
\label{app:oneovernsquared}

In this appendix we collect the second-order coefficients of the
real-emission decomposition \eqref{eq:Dpertdecomp}. All $R$-functions
carrying the index $g$ are evaluated on multiplicity-$(n+1)$ flows;
$R_{\sigma;ijk}$ denotes the three-cycle coefficient of
Eq.~\eqref{eq:R3cycle}, and $R^{(2)}_{\sigma\sigma}$ the diagonal
second-order coefficient of the perturbed states, i.e.\
$R^{(2)}_{\sigma\sigma} = -\frac{1}{2}\sum_{(ij)}(2R_{\sigma;ij} +
R^2_{\sigma;ij})$. The second-order correction to the diagonal-type
emission coefficients reads
\begin{eqnarray}
  \label{eq:D2i}
  \nonumber
  D^{\mu(2)}_{\sigma;i} &=&
  \sqrt{2}\left(R^{(2)}_{\sigma\sigma} - R^{(2)}_{\tilde\sigma_i\tilde\sigma_i}\right) {\cal E}^\mu_{\sigma;i}
  + \sqrt{2}\sum_{j\neq i}\Biggl[\,
    {\cal E}^\mu_{\sigma;i}\left(
      R_{\tilde\sigma_i;gj}\, R_{\tilde\sigma_{ji};gj}
      - R_{\sigma;ij}\, R_{\tilde\sigma_{ji};gj}
      + R_{\tilde\sigma_i;ij}\, R_{\tilde\sigma_{ij};ij} \right)
  \\\nonumber
  &+& {\cal E}^\mu_{\sigma;j}\left(
      R_{\tilde\sigma_j;ij}\, R_{\tilde\sigma_{ji};gj}
      + R_{\tilde\sigma_{ij};ij}\, R_{\tilde\sigma_j;gi}
      - R_{\tilde\sigma_j;gij}
      - R_{\sigma;ij}\, R_{\tilde\sigma_{ij};ij} \right)
  \\
  &+& \left(J^\mu_{\overline{\sigma(i)}} - J^\mu_{\overline{\sigma(j)}}\right)
    \left( R_{\sigma;ij}\, R_{\tilde\sigma_{ij};ij}
      - R_{\sigma;ij}\, R_{\tilde\sigma_{ji};gj} \right)
  \Biggr] \ ,
\end{eqnarray}
and the three-cycle emission coefficient is
\begin{eqnarray}
  \label{eq:D2ijk}
  \nonumber
  D^{\mu(2)}_{\sigma;ijk} &=&
  \sqrt{2}\,{\cal E}^\mu_{\sigma;i}\left(
    - R_{\sigma;jk}\, R_{\tilde\sigma\chi_{jk}\chi_{gi};ik}
    + R_{\sigma;jk}\, R_{\tilde\sigma_i\chi_{jk};ik}
    + R_{\tilde\sigma_i;ik}\, R_{\tilde\sigma_{ik};ij}
    + R_{\tilde\sigma_i;ij}\, R_{\tilde\sigma_j;jk}
    - R_{\tilde\sigma_i;ijk} \right)
  \\\nonumber
  &+& \sqrt{2}\,{\cal E}^\mu_{\sigma;j}\left(
    R_{\tilde\sigma_j;jk}\, R_{\tilde\sigma_j;gi}
    - R_{\sigma;ij}\, R_{\tilde\sigma_j;jk} \right)
  \\\nonumber
  &+& \sqrt{2}\,{\cal E}^\mu_{\sigma;k}\left(
    R_{\sigma;ij}\, R_{\tilde\sigma_k\chi_{ij};gj}
    - R_{\sigma;ij}\, R_{\tilde\sigma\chi_{ij}\chi_{gk};gj}
    + R_{\tilde\sigma_j;gi}\, R_{\tilde\sigma_k;gj}
    + R_{\tilde\sigma_k;gi}\, R_{\tilde\sigma_{ik};ij}\right.\\\nonumber
    &-& \left. R_{\tilde\sigma_k;gij}
    - R_{\sigma;jk}\, R_{\tilde\sigma_j;gi}
    - R_{\sigma;ik}\, R_{\tilde\sigma_{ik};ij}
    + R_{\sigma;kij} \right)
  \\\nonumber
  &+& \sqrt{2}\left(J^\mu_{\overline{\sigma(i)}} - J^\mu_{\overline{\sigma(k)}}\right)
    \left( R_{\sigma;ik}\, R_{\tilde\sigma_{ik};ij}
      + R_{\sigma;ij}\, R_{\tilde\sigma_j;jk}
      - R_{\sigma;kij} \right)
  \\
  &+& \sqrt{2}\left(J^\mu_{\overline{\sigma(j)}} - J^\mu_{\overline{\sigma(k)}}\right)
    \left( R_{\sigma;jk}\, R_{\tilde\sigma_j;gi}
      - R_{\sigma;ij}\, R_{\tilde\sigma_j;jk} \right) \ .
\end{eqnarray}
Both expressions have been verified numerically against the exact
eigensystems of the two multiplicities.

\section{Exp-polynomial structure of the shower trace}
\label{app:exppoly}

In this appendix we derive the exp-polynomial form
\eqref{eq:cnkstructure} of the coefficients $c_{n,k}(t)$ by solving the
evolution equation symbolically. We write the evolution equation
\eqref{eq:Atildeevolution} in the compact form
\begin{equation}
  \label{eq:Aevolcompact}
  \frac{\partial}{\partial t}\tilde{A}_{n} = \mathcal{V}_n \tilde{A}_{n}
  + \mathcal{E}_n \tilde{A}_{n-1} \ ,
\end{equation}
where the superoperator $\mathcal{V}_n$ collects the virtual terms,
which act on $\tilde{A}_n$, and $\mathcal{E}_n$ the real-emission
terms, which act on $\tilde{A}_{n-1}$ and include the integration over
the direction of the emitted gluon. Since the couplings have been
absorbed into the evolution time, both are independent of $t$. They are
expanded in $1/N$, $\mathcal{V}_n = \mathcal{V}^{(0)}_n +
\mathcal{V}^{(1)}_n/N + \mathcal{V}^{(2)}_n/N^2$, and the leading term
is diagonal in the pair of colour flows,
\begin{equation}
  \left(\mathcal{V}^{(0)}_n \tilde{A}_n\right)_{\tau\sigma} =
  \Omega_{n,\tau\sigma}\, \tilde{A}_{n,\tau\sigma} \ ,
  \qquad
  \Omega_{n,\tau\sigma} = \gamma_{n,\tau} + \gamma_{n,\sigma} \ ,
\end{equation}
where the first label of $\gamma_{n,\sigma}$ denotes the multiplicity,
as in Eq.~\eqref{eq:cnkstructure}. The hard process provides $\tilde{A}_{n_0}(0)$, and $\tilde{A}_n(0)=0$
for $n>n_0$. Iterating the solution
\begin{equation*}
  \tilde{A}_n(t) = \int_0^t {\rm d}t_n\, e^{(t-t_n)\mathcal{V}_n}\,
  \mathcal{E}_n \tilde{A}_{n-1}(t_n)
\end{equation*}
down to the hard process gives
\begin{equation}
  \label{eq:Aiterated}
  \tilde{A}_n(t) = \!\!\int\limits_{0<t_{n_0+1}<\dots<t_n<t}\!\!\!\!\!\!\!\!
  {\rm d}t_{n_0+1}\cdots{\rm d}t_n\;
  e^{(t-t_n)\mathcal{V}_n}\,\mathcal{E}_n\,
  e^{(t_n-t_{n-1})\mathcal{V}_{n-1}}\,\mathcal{E}_{n-1}\cdots
  \mathcal{E}_{n_0+1}\, e^{t_{n_0+1}\mathcal{V}_{n_0}}\,
  \tilde{A}_{n_0}(0) \ ,
\end{equation}
with one ordered emission time per emission. The exponentials are
expanded in $1/N$ by the Dyson series
\begin{equation}
  e^{t\mathcal{V}_n} = e^{t\mathcal{V}^{(0)}_n} + \int_0^t{\rm d}t'\,
  e^{(t-t')\mathcal{V}^{(0)}_n}\,\delta\mathcal{V}_n\,
  e^{t'\mathcal{V}^{(0)}_n} + \dots \ ,
  \qquad \delta\mathcal{V}_n = \mathcal{V}_n - \mathcal{V}^{(0)}_n \ ,
\end{equation}
which introduces a further ordered time for every insertion of
$\delta\mathcal{V}_n$. Each term is thus an integral over ordered times
of a product of leading-order exponentials $e^{\Omega(t_{a+1}-t_a)}$,
i.e.\ a multiple convolution. Convolutions become products under the
Laplace transform $\hat{A}_n(s) = \int_0^\infty {\rm d}t\, e^{-st}
\tilde{A}_n(t)$, and Eq.~\eqref{eq:Aevolcompact} turns into an
algebraic recursion with the solution
\begin{equation}
  \label{eq:Alaplace}
  \hat{A}_n(s) = \mathcal{G}_n(s)\, \mathcal{E}_n\, \mathcal{G}_{n-1}(s)\,
  \mathcal{E}_{n-1} \cdots \mathcal{E}_{n_0+1}\, \mathcal{G}_{n_0}(s)\,
  \tilde{A}_{n_0}(0) \ ,
  \qquad
  \mathcal{G}_n(s) = \left(s-\mathcal{V}_n\right)^{-1} \ .
\end{equation}
Each resolvent is expanded in $1/N$ around the leading one,
\begin{equation}
  \label{eq:resolventexp}
  \mathcal{G}_n = \mathcal{G}^{(0)}_n + \mathcal{G}^{(0)}_n\, \delta\mathcal{V}_n\,
  \mathcal{G}^{(0)}_n + \mathcal{G}^{(0)}_n\, \delta\mathcal{V}_n\,
  \mathcal{G}^{(0)}_n\, \delta\mathcal{V}_n\, \mathcal{G}^{(0)}_n + \dots \ ,
  \qquad
  \left(\mathcal{G}^{(0)}_n\right)_{\tau\sigma} = \frac{1}{s-\Omega_{n,\tau\sigma}} \ ,
\end{equation}
which is the Laplace transform of the Dyson series. Every
contribution to the trace \eqref{eq:crosssection} at order $1/N^k$ is
therefore the product of a $t$-independent coefficient and a rational
function
\begin{equation}
  \label{eq:polechain}
  \prod_{j=0}^{r} \frac{1}{s-\Omega_j} \ .
\end{equation}
The coefficient is built from the matrix elements of $\Sigma$, $\rho$,
$T$, $Q$ and $\tilde{S}_n$, integrated over the emission directions.
The $\Omega_j$ are the pair sums of the colour flows that the evolution
visits, in sequence, at the multiplicities $n_0,\dots,n$. Since there
are at least $n-n_0+1$ factors, the function falls off at least as
$s^{-(n-n_0+1)}$, in accordance with $c_{n,k}(t) = {\cal
  O}(t^{\,n-n_0})$. The inverse transform is the sum of the residues of
$e^{st}$ times Eq.~\eqref{eq:polechain}. If all $\Omega_j$ are
different, the poles are simple, and the result
\begin{equation}
  \sum_{j=0}^{r} \frac{e^{\Omega_j t}}{\prod_{l\neq j}\left(\Omega_j-\Omega_l\right)}
\end{equation}
is the divided difference of $e^{\Omega t}$ at the points
$\Omega_0,\dots,\Omega_r$, as already encountered in
Eq.~\eqref{eq:firstorderdyson}. If a value $\Omega$ occurs $p$ times
in the sequence, the residue at the pole of order $p$,
\begin{equation}
  \label{eq:higherpole}
  \begin{aligned}
  &\frac{1}{(p-1)!}\,\frac{{\rm d}^{p-1}}{{\rm d}s^{p-1}}
  \left[ e^{st} \prod_{l:\,\Omega_l\neq\Omega} \frac{1}{s-\Omega_l}\right]_{s=\Omega}
  \\
  &\qquad = e^{\Omega t}\, \sum_{q=0}^{p-1} \frac{t^q}{q!}\,
  \frac{1}{(p-1-q)!}\,\frac{{\rm d}^{p-1-q}}{{\rm d}s^{p-1-q}}
  \prod_{l:\,\Omega_l\neq\Omega} \frac{1}{s-\Omega_l}\bigg|_{s=\Omega} \ ,
  \end{aligned}
\end{equation}
is $e^{\Omega t}$ times a polynomial of degree $p-1$ in $t$. Within a
single amplitude this reproduces Eq.~\eqref{eq:firstsecular}: the
second-order diagonal entry is the inverse transform of
$\big[\rho + \sum_{\tau\neq\sigma}\Sigma_{\sigma\tau}\Sigma_{\tau\sigma}/(s-\gamma_\tau)\big]/(s-\gamma_\sigma)^2$,
whose double pole at $\gamma_\sigma$ yields the secular term
$t\,e^{t\gamma_\sigma}E^{(2)}_\sigma$.

Collecting all contributions gives Eq.~\eqref{eq:cnkstructure}. The
exponents are pair sums at a single multiplicity, since these are the
only poles of the resolvents in Eq.~\eqref{eq:Alaplace}. By
Eq.~\eqref{eq:higherpole}, a power of $t$ only arises when the same
exponent appears more than once in the sequence \eqref{eq:polechain},
i.e.\ when the evolution returns to the same pair of leading energies.
Since emissions only increase the multiplicity, and pair sums at
different multiplicities do not coincide for generic kinematics, this
can only happen within a single multiplicity. Returning to the same
pair of flows costs a factor $1/N^2$, either through $\rho$ or through
an even number of $\Sigma$ insertions, so that at order $1/N^k$ a pole
has at most order $\lfloor k/2\rfloor+1$, and the degree of the
polynomials is at most $\lfloor k/2\rfloor$. This bound is
saturated. We have verified the structure \eqref{eq:cnkstructure}
symbolically for $q\bar{q}$ and $q\bar{q}q\bar{q}$ systems with up to
two emissions and through order $1/N^6$.

If the corrected energies are kept in the exponent, the trace takes the
form \eqref{eq:cnkstructureRS} instead. Re-expanding
$e^{t(\Omega_j + \delta\Omega_j)}$ with $\delta\Omega_j =
(E^{(2)}_{m,\tau}+E^{(2)}_{m,\sigma})/N^2 + \dots$ reproduces the towers
of Eq.~\eqref{eq:cnkstructure} term by term.

\section{Branch points for $q\bar q gg$}
\label{app:qqggbranch}
The eigenvalues and eigenprojectors of $\tilde{\mathbf\Gamma}_n$ can only develop branch points where two or more eigenvalues coalesce. Writing $\lambda=1/N$, the eigenvalues $E_1(\lambda),\dots,E_m(\lambda)$ in the $m$-dimensional physical subspace are the roots of the characteristic polynomial
\begin{equation}
  P(E,\lambda)=\det\left(\tilde{\mathbf\Gamma}_n(\lambda)-E\,{\mathbf 1}\right)=(-1)^m\prod_{i=1}^m\left(E-E_i(\lambda)\right) .
\end{equation}
A convenient tool to locate their coalescences is the discriminant
\begin{equation}
  \label{eq:discdef}
  D(\lambda)=\prod_{i<j}\left(E_i(\lambda)-E_j(\lambda)\right)^2 \, .
\end{equation}
Although $D$ is written in terms of the roots $E_i$, which are in general not polynomial in $\lambda$, it is symmetric under any permutation of the roots. By the fundamental theorem of symmetric polynomials it is therefore a polynomial in the coefficients of $P$, and hence a polynomial in $\lambda$; it can be computed without solving for the eigenvalues. $D$ vanishes exactly where two or more eigenvalues coalesce. Simple zeros of $D$ always correspond to square-root branch points of the eigenvalues: near a simple zero $\lambda_0$, $D\simeq D'(\lambda_0)(\lambda-\lambda_0)$, so the two coalescing eigenvalues differ by $E_1-E_2\propto\sqrt{\lambda-\lambda_0}$ and are exchanged when $\lambda$ encircles $\lambda_0$. Higher-order zeros may or may not correspond to branch points.

For the $q\bar q gg$ system we only have to consider the physical subspace, which is spanned by the three states
\begin{align}
  \ket{s} &= {\mathbf P}_{\rm phys}\ket{132} \ , \nonumber\\
  \ket{f} &= {\mathbf P}_{\rm phys}\big(\ket{231}-\ket{312}\big) \ , \nonumber\\
  \ket{d} &= {\mathbf P}_{\rm phys}\big(\ket{231}+\ket{312}\big)-\frac{2}{N}\,{\mathbf P}_{\rm phys}\ket{132} \ .
\end{align}
Performing the action of ${\mathbf P}_{\rm phys}$, Eq.~\eqref{eq:U1projector}, they read in the full colour flow basis
\begin{align}
  \ket{s} &= \ket{132}-\frac{1}{N}\ket{123} \ , \nonumber\\
  \ket{f} &= \ket{231}-\ket{312} \ , \nonumber\\
  \ket{d} &= \ket{231}+\ket{312}-\frac{2}{N}\big(\ket{132}+\ket{213}+\ket{321}\big)+\frac{4}{N^2}\ket{123} \ .
\end{align}
In this basis the anomalous dimension matrix restricted to the physical subspace takes the form
\begin{equation}
  {\mathbf P}_{\rm phys}\,\tilde{\mathbf\Gamma}_n\,{\mathbf P}_{\rm phys} =
  \begin{pmatrix}
    a & -4\lambda A & 0\\
    -2\lambda A & b & -(1-4\lambda^2)\,A\\
    0 & -A & b
  \end{pmatrix} ,
\end{equation}
where we have set $\rho=0$, since it only shifts all eigenvalues by the same amount, and defined
\begin{equation}
  \begin{aligned}
    a &= -2V_{q\bar q}-4V_{g_2g_3} &&= \gamma_{132} \ , \\
    b &= -\left(V_{qg_2}+V_{qg_3}+V_{\bar qg_2}+V_{\bar qg_3}\right)-2V_{g_2g_3} &&= \tfrac12\left(\gamma_{231}+\gamma_{312}\right) \ , \\
    A &= V_{qg_2}-V_{qg_3}-V_{\bar qg_2}+V_{\bar qg_3} &&= \tfrac12\left(\gamma_{312}-\gamma_{231}\right) \ .
  \end{aligned}
\end{equation}
Since we are only interested in the branch points, we can furthermore remove an overall shift and rescaling of the eigenvalues, which leave the eigenvectors unchanged, by writing
\begin{equation}
  {\mathbf P}_{\rm phys}\,\tilde{\mathbf\Gamma}_n\,{\mathbf P}_{\rm phys} = b\,{\mathbf 1}+A\,K \ , \qquad
  K=
  \begin{pmatrix}
    \kappa & -4\lambda & 0\\
    -2\lambda & 0 & -(1-4\lambda^2)\\
    0 & -1 & 0
  \end{pmatrix} , \qquad
  \kappa=\frac{a-b}{A} \ ,
\end{equation}
so that the branch points depend on the kinematics only through the single parameter $\kappa$, which quantifies which gap dominates: the one between the two three-cycle states, or the one between the $q\bar{q}$-singlet state and the three-cycle states. We point out that $\kappa$ is well behaved in the limit of vanishing collinear cut-off, $\lambda_c\to0$: with Eq.~\eqref{eq:Vsmallcut}, the dependence on $\lambda_c$ cancels in both $a-b$ and $A$, and $\kappa$ becomes a ratio of logarithms of the two conformal cross ratios of the four leg directions,
\begin{equation}
  \kappa \;\xrightarrow{\;\lambda_c\to0\;}\; \frac{\log\left(r_2\, r_3\right)}{\log\left(r_2/r_3\right)} \ , \qquad
  r_2=\frac{(n_q\cdot n_{g_2})\,(n_{\bar q}\cdot n_{g_3})}{(n_q\cdot n_{\bar q})\,(n_{g_2}\cdot n_{g_3})} \ , \qquad
  r_3=\frac{(n_q\cdot n_{g_3})\,(n_{\bar q}\cdot n_{g_2})}{(n_q\cdot n_{\bar q})\,(n_{g_2}\cdot n_{g_3})} \ .
\end{equation}
 Since the characteristic polynomial depends on $\lambda$ only through $\lambda^2$, we write $u=\lambda^2=1/N^2$. The characteristic polynomial of $K$ then reads
\begin{equation}
  \det\left(K-x\,{\mathbf 1}\right) = -x^3+\kappa x^2+\left(1+4u\right)x-\kappa\left(1-4u\right) \ ,
\end{equation}
and its discriminant is
\begin{equation}
  D(u) = 4\left(\kappa^2-1\right)^2-16\left(\kappa^4-14\kappa^2-3\right)u-64\left(11\kappa^2-3\right)u^2+256\,u^3 \ ,
\end{equation}
which is easily obtained with Mathematica's \texttt{Discriminant} function. The candidate branch points are thus given by the zeros of $D(u)$. To study them, it is useful to consider the discriminant of the cubic $D(u)$ itself, which determines the nature of its roots. We find
\begin{equation}
  \mathrm{Disc}_u\, D = 2^{20}\,\kappa^4\left(\kappa^2-1\right)\left(5\kappa^2+27\right)^3 \ .
\end{equation}
For real $\kappa$ it vanishes only at the special points $\kappa=0$ and $\kappa=\pm1$, where $D(u)$ has multiple roots: $D=4(1+4u)^3$ for $\kappa=0$, and $D=256\,u\,(1-u)^2$ for $\kappa=\pm1$. Away from the special points all zeros of $D(u)$ are simple and non-zero. The corresponding zeros in $\lambda=\pm\sqrt{u}$ are then simple as well, and thus correspond to square-root branch points. For $|\kappa|>1$ the discriminant is positive, and $D(u)$ has three distinct real roots; for $0<|\kappa|<1$ it is negative, and $D(u)$ has one real root and a pair of complex-conjugate roots.
At $\lambda=0$ the eigenvalues of $K$ are $x=\kappa$ for $\ket{132}$, $x=-1$ for $\ket{231}$ and $x=+1$ for $\ket{312}$.

For $|\kappa|>1$ the three real roots are
\begin{align}
  u_j &= \frac{11\kappa^2-3}{12}+\frac{|\kappa|}{3}\sqrt{31\kappa^2-27}\,
  \cos\left(\frac13\arccos C(\kappa)-\frac{2\pi j}{3}\right) , \nonumber\\
  C(\kappa) &= \frac{2761\kappa^4-3618\kappa^2+729}{16\,|\kappa|\left(31\kappa^2-27\right)^{3/2}} \ ,
\end{align}
with $j=0,1,2$ and $u_0>u_1>\tfrac14>0>u_2$. The negative root $u_2$ gives a pair of branch points on the imaginary axis, $\lambda=\pm i\sqrt{-u_2}$, at which the branch of the $q\bar q$-singlet state $\ket{132}$ coalesces with the branch of the three-cycle state whose leading-order energy is closer to it, $\ket{312}$ for $\kappa>0$ and $\ket{231}$ for $\kappa<0$. The root $u_1$ gives a pair on the real axis, $\lambda=\pm\sqrt{u_1}$ with $|\lambda|>\tfrac12$, at which the branches of the two three-cycle states $\ket{231}$ and $\ket{312}$ coalesce. The imaginary pair is the nearest one for $1<|\kappa|<\kappa_*$, the real pair for $|\kappa|>\kappa_*$, where $\kappa_*\approx3.780$ is the largest positive solution of $11\kappa_*^6-158\kappa_*^4+11\kappa_*^2+8=0$. At $|\kappa|=\kappa_*$ both pairs have modulus $0.5173$, which is the largest possible radius of convergence.

\begin{figure}[t]
  \centering
  \includegraphics[width=0.72\textwidth]{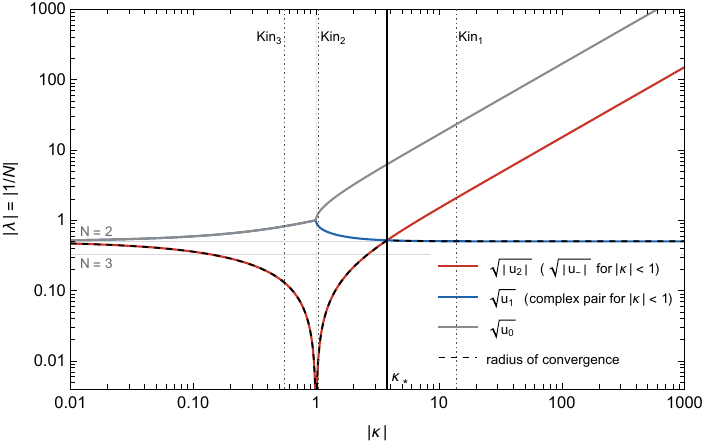}
  \caption{Moduli $|\lambda|=|1/N|$ of the branch points of the $q\bar q gg$ spectrum as functions of $|\kappa|$: $\sqrt{|u_2|}$ (imaginary pair; $\sqrt{|u_-|}$ for $|\kappa|<1$), $\sqrt{u_1}$ (real pair; for $|\kappa|<1$ the complex-conjugate pair, which then coincides with the grey curve) and $\sqrt{u_0}$. The dashed curve is the radius of convergence, which is largest, $0.5173$, at $|\kappa|=\kappa_*\approx3.780$ (solid vertical line) and tends to $\tfrac12$ for $|\kappa|\to\infty$. The dotted vertical lines mark \Kin{1}, \Kin{2} and \Kin{3}, and the horizontal lines $N=2$ and $N=3$.}
  \label{fig:branchradiuskappa}
\end{figure}

For $0<|\kappa|<1$ the real root is
\begin{align}
  u_- &= \frac{11\kappa^2-3}{12}+\sqrt[3]{Q+R}+\sqrt[3]{Q-R} \ , \nonumber\\
  Q &= \frac{\kappa^2\left(2761\kappa^4-3618\kappa^2+729\right)}{3456} \ , \qquad
  R=\frac{\kappa^2\left(5\kappa^2+27\right)^{3/2}\sqrt{1-\kappa^2}}{384\sqrt3} \ ,
\end{align}
with real cube roots. It is negative and gives the nearest branch points, $\lambda=\pm i\sqrt{-u_-}$ on the imaginary axis, while the complex-conjugate pair of roots lies further out. As for $1<|\kappa|<\kappa_*$, the branch of the $q\bar q$-singlet state $\ket{132}$ coalesces there with the branch of the closer three-cycle state, $\ket{312}$ for $\kappa>0$ and $\ket{231}$ for $\kappa<0$. The resulting branch points and the radius of convergence are shown as functions of $|\kappa|$ in Figure~\ref{fig:branchradiuskappa}.

\bibliography{refs}

\end{document}